\pdfoutput=1
\documentclass[lettersize,journal]{IEEEtran}
\usepackage{amsmath,amsfonts}
\usepackage{algorithmic}
\usepackage{algorithm}
\usepackage{array}
\usepackage[caption=false,font=small,labelfont=sf,textfont=sf,labelformat=simple]{subfig}

\usepackage{textcomp}
\usepackage{stfloats}
\usepackage{url}
\usepackage{verbatim}
\usepackage{graphicx}
\usepackage{cite}
\usepackage{xcolor}
\usepackage{lipsum}
\usepackage{mathrsfs}
\usepackage{booktabs}
\usepackage{multirow}
\usepackage{trimclip}
\usepackage{tikz}
\usetikzlibrary{arrows.meta}
\usepackage[normalem]{ulem}
\usepackage{steinmetz}
\usepackage{caption}
\usepackage{enumerate}
\usepackage{pdfpages}

\usepackage{xr} 
\newtheorem{assumption}{Assumption}

\newtheorem{remark}{Remark}

\begin{document}

\title{Non-Invasive Identification and Fault Diagnosis of Analog Circuits via Dynamic Influence Models}

\author{Mohammed Tuhin Rana,~\IEEEmembership{Graduate Student Member,~IEEE}, Mishfad Shaikh Veedu, Degang Chen,~\IEEEmembership{Fellow,~IEEE,} Murti V. Salapaka,~\IEEEmembership{Fellow,~IEEE}
\thanks{M. T. Rana and M. V. Salapaka are with the Department of Electrical and Computer Engineering, University of Minnesota, Minneapolis, $55455$ MN, USA.~ e-mail: rana$0082$@umn.edu, murtis@umn.edu. M. S. Veedu is with Google LLC. e-mail: mishfad@google.com. Degang Chen is with the Department of Electrical and Computer Engineering, Iowa State University, Ames, IA 50011 USA.~ e-mail: djchen@iastate.edu.}
\thanks{This work was supported by National Science Foundation via grant number ECCS 2412435.}
\thanks{This work has been submitted to the IEEE for possible publication. Copyright may be transferred without notice, after which this version may no longer be accessible.}
}



\maketitle

\begin{abstract}
Characterizing and diagnosing analog circuits typically requires invasive tests using external signal injection, which are often challenging in practical applications. This article presents a non-invasive framework that infers both the structural connectivity and the internal transfer characteristics of analog circuits directly from voltage measurement data, using only the circuit's intrinsic device noise as the excitation source. We show, through small-signal circuit analysis, that a broad class of transistor amplifiers admits a Linear Dynamic Influence Model (LDIM) representation, in which inter-stage couplings are described by linear dynamic relations. The LDIM representation enables data-driven reconstruction of the circuit's interconnection structure via causal-discovery techniques. Moreover, by exploiting the intrinsic noise as a built-in excitation, the framework enables non-invasive identification of the individual stage transfer functions without any injected stimulus. Rather than recovering only an aggregate input–output response, the framework leverages the underlying network structure to disentangle transfer function of each internal stage, including stages embedded within feedback loops which are challenging to be isolated by conventional methods. Building on these capabilities, we develop hard and soft-fault diagnosis methods that localize faulty elements and estimate parameter deviations from the same passive measurements. The framework is validated through extensive Cadence Spectre transient-noise simulations across multiple circuit topologies and further verified on a physical hardware prototype. The results establish the proposed non-invasive framework as a practical route to structural connectivity inference, parameter estimation, and fault diagnosis in analog circuits.
\end{abstract}


\section{Introduction}\label{sec:introduction}
\par \IEEEPARstart{C}{haracterizing}, identifying, and diagnosing analog transistor amplifiers are central tasks in the design, test, and maintenance of electronic systems that underpin cellular communication \cite{Lee_cellular_application}, satellite communication \cite{Liufu_satellite_application}, medical devices \cite{Um_medical_application}, and consumer electronics \cite{adawy_consumer_electronics_application}. Conventionally, these tasks rely on external test-signal injection or invasive experiments; an approach that requires specialized test equipment and is frequently precluded by physical constraints in practical settings. This work develops a measurement framework that infers both the interconnection structure and the internal transfer characteristics of analog amplifiers directly from node-voltage time series, using only the circuit's intrinsic device noise as the excitation, requiring no injected stimulus.

\par The framework rests on the observation that transistor amplifiers are typically built in a modular fashion, with individual stages interconnected through couplings that are dynamic in nature. We show, through small-signal circuit analysis, that a broad class of transistor amplifiers can be characterized as \emph{Linear Dynamic Influence Models (LDIMs)} \cite{materassi_Signal_selection}, in which the interactions between stages are described by linear dynamic relations. The LDIM representation underpins the proposed identification and fault-diagnosis capabilities, which are non-invasive, i.e., the methods require no injected test stimulus and do not perturb the operation of the circuit under test, relying solely on passive, high-impedance voltage measurements at a subset of accessible nodes. The modeling renders the circuit amenable to data-driven reconstruction and identification tools that, while established in other domains \cite{lu_biology,perez_geoscience,huang_CD_NOD_finance}, have remained unexploited for the measurement and testing of electronic circuits. In a preliminary study \cite{rana_causal_discovery_in_electronics}, we showed that the static operating-point equations of BJT circuits possess structural properties that induce a graphical model, enabling topology reconstruction and fault localization from DC measurements. The present article differs in scope and capability. It moves from the static operating-point regime to the \emph{dynamic}, frequency-domain behavior of the circuit, modeling the inter-stage couplings as linear dynamic relations and thereby accommodating a substantially broader class of circuits containing dynamic elements and feedback. The dynamic formulation further enables capabilities absent from the preliminary study, namely non-invasive identification of individual stage transfer functions from intrinsic noise, and quantitative soft-fault parameter estimation.

\par The first application enabled by the LDIM framework is network reconstruction directly from node-voltage measurements. Because the LDIM influence-flow structure formalizes the signal-flow paths and circuit connectivity, this article establishes that causal-discovery algorithms can recover the interconnection structure from measured data alone, yielding a diagnostic representation that supports downstream tasks such as fault diagnosis and design verification.

\par System identification, a task critical to the design, optimization, and debugging of amplifier circuits is also enabled by the framework developed in this article. Existing methods rely heavily on specialized parametric estimation: adaptive control and parameter-estimation techniques have been deployed in electromechanical and piezoelectric systems \cite{fang_SYS_ID_ILC, wang_SYS_ID_Piezoelectric_beam}, while Kalman filtering, wavelet transforms, and optimization routines are widely used to extract equivalent-circuit parameters for batteries, memristors, and RLC networks \cite{balasingam_SYS_ID_battery, li_SYS_ID_battery, Liu_SYS_ID_memristor, hannigan_SYS_ID_RLC_ladder}. In the reported applications, these methods rely on a known, externally applied, persistently exciting input, and none demonstrates identification when the only excitation is intrinsic device noise, which is neither controlled nor measured. By exploiting the intrinsic device noise as a built-in, persistently exciting source, we develop a non-invasive identification methodology that estimates the individual stage transfer functions without any injected stimulus.

\par The synergy between network reconstruction and non-invasive identification culminates in a framework for analog fault diagnosis, a challenging task \cite{BINU_fault_diag_review, liu_fault_coverage_analog_circuits}. State-of-the-art paradigms fall into two restrictive categories: data-intensive machine-learning methods, such as deep forests, contrastive learning, support vector machines, and autoencoders \cite{huang_FAULT_bit, jia_FAULT_NPI, zhou_FAULT_contrastive, gao_FAULT_SVM, gao_FAULT_autoencoder}, which require computationally prohibitive Monte Carlo fault dictionaries, and model-based optimization strategies, such as genetic-algorithm-based simulation-after-test \cite{yang_FAULT_GA}, which demand physical test-signal injection. Our framework bypasses both bottlenecks: relying solely on measurements under intrinsic-noise conditions, it eliminates the need for external stimulus and for exhaustive pre-simulation. We leverage these advantages to devise diagnostic methods capable of isolating both hard (structural) and soft (parametric) faults purely from voltage measurements.

\par The key contributions of this article are as follows\footnote{The code, datasets, circuit netlists, and hardware design files are provided in \url{https://github.com/SalapakaLab/noninvasive-id-and-diagnosis}}:
\begin{itemize}
    \item A purely non-invasive system identification framework that infers the structure and internal transfer characteristics of analog amplifiers from node-voltage time series alone, using intrinsic device noise as the sole excitation, eliminating external signal injection.

    \item A modeling result characterizing a class of multi-stage transistor amplifiers as LDIMs.

    \item Fault-diagnosis algorithms for both hard and soft faults, built on the proposed reconstruction and identification methods.

    \item Validation through high-fidelity Cadence Spectre transient-noise simulations (45-nm PDK) across multiple amplifier topologies, and experimental verification on a physical hardware prototype.
\end{itemize}

\par The remainder of this article is organized as follows. Section~\ref{sec:LDIM_of_Transistor_Amplifiers} establishes the generalized framework characterizing a class of transistor amplifiers as LDIMs. Section~\ref{sec:sysID_and_FLTdiag} presents the proposed influence flow structure reconstruction, non-invasive identification, and fault diagnosis methods. Section~\ref{sec:circuits_under_study_and_LDIM_validation} introduces the circuit topologies under study alongside their LDIM formulations and validation results. Section~\ref{sec:network_reconstruction} presents results on reconstructing LDIM network structures using causal-discovery algorithms, and Section~\ref{sec:non_invasive_sysID} demonstrates the non-invasive system-identification methodology using transient noise simulations of the circuits under study. Section~\ref{sec:fault_diagnosis} presents the fault-diagnosis results using the proposed diagnosis techniques in simulated circuits. Section~\ref{sec:Experimental_Results} reports experimental validation on a hardware prototype, and Section~\ref{sec:Conclusion} concludes the article.

\section{Influence Flow Model of Transistor Amplifiers}\label{sec:LDIM_of_Transistor_Amplifiers}
\par In this section, we present a general approach to quantify influence flow in a class of circuits that comprises amplifiers where individual stages are in common-source (CS) or source-follower/common-drain (CD) configuration. We first motivate the influence flow model and its advantages through an illustrative example and then present the general results.
\subsection{Motivating Example}\label{subsec:motivativating_example}
\begin{figure}[!t]
    \centering
    \subfloat[]{\includegraphics[scale=1]{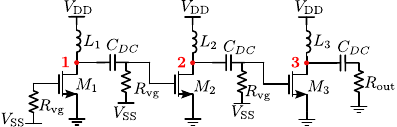}\label{fig:LDIM_Example_Circuit}}
    \hfill
    \subfloat[]{\includegraphics[scale=1]{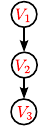}\label{fig:Graphical_represasentation_of_example_circuit}}
    \hfill
    \subfloat[]{\includegraphics[scale=1]{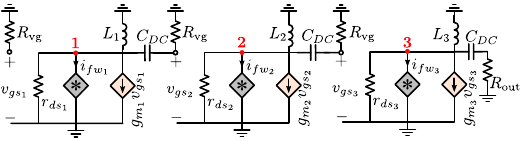}\label{fig:example_circuit_small_signal_model}}
    \caption{(a) An example circuit to illustrate modeling approach, (b) generative graph associated with the circuit, and (c) small signal noise equivalent model of the circuit.}
    \label{fig:LDIM_Example_Circuit_and_its_graph}
\end{figure}
\par Consider the three-stage amplifier circuit in Fig.~\ref{fig:LDIM_Example_Circuit}, with its simplified small-signal noise equivalent model shown in Fig.~\ref{fig:example_circuit_small_signal_model}, where the terms $i_{fw_j}$ represent the combined thermal and flicker noise of the $j^\mathrm{th}$ transistor channel. Node $\mathbf{1}$ drives the gate of $M_2$ through the RLC sub-network connected between $M_1$ and $M_2$, thus the voltage $V_1$ at node $\mathbf{1}$ influences the voltage $V_2$ at the drain of $M_2$. Because there is no return path from node $\mathbf{2}$ to node $\mathbf{1}$, the influence is one-way: $V_2$ does not affect $V_1$. Such influence structure can be captured in a mathematical model. Using the small-signal model of Fig.~\ref{fig:example_circuit_small_signal_model}, the voltages at nodes $\mathbf{1}$, $\mathbf{2}$, and $\mathbf{3}$, driven by the device noise sources, are expressed in the frequency domain as,
\begin{align}
    \begin{bmatrix}
         \hat{V}_1(\omega)\\
         \hat{V}_2(\omega)\\
         \hat{V}_3(\omega)
    \end{bmatrix}=\begin{bmatrix}
        0 & 0 & 0 \\
        \hat{\mathcal{H}}_{21}(\omega) & 0 & 0 \\
        0 & \hat{\mathcal{H}}_{32}(\omega) & 0
    \end{bmatrix}&\begin{bmatrix}
         \hat{V}_1(\omega)\\
         \hat{V}_2(\omega)\\
         \hat{V}_3(\omega)
    \end{bmatrix}+\begin{bmatrix}
         \hat{\varepsilon}_1(\omega)\\
         \hat{\varepsilon}_2(\omega)\\
         \hat{\varepsilon}_3(\omega)
    \end{bmatrix},\label{eqn:example_circuit_LDIM}
\end{align}
where $\hat{\mathcal{H}}_{21}(\omega)$ and $\hat{\mathcal{H}}_{32}(\omega)$ are transfer functions and $\hat{\varepsilon}_1(\omega)$, $\hat{\varepsilon}_2(\omega)$, and $\hat{\varepsilon}_3(\omega)$ are noise terms formed from the device noise of $M_1$, $M_2$, and $M_3$, respectively. Since these are distinct devices with independent noise, the three noise terms are mutually independent. Note that $V_1$ is determined by its device noise alone, whereas $V_2$ and $V_3$ are determined by their device noise together with the voltage of the immediately preceding stage. The model \eqref{eqn:example_circuit_LDIM} therefore captures the influence flow structure of the circuit, which is represented graphically in Fig.~\ref{fig:Graphical_represasentation_of_example_circuit}: $V_1$ is influenced by neither $V_2$ nor $V_3$, $V_2$ is directly influenced by $V_1$ alone, and $V_3$ is directly influenced by $V_2$ and indirectly by $V_1$ through $V_2$. The graph $\vec{\mathcal{G}}=(\mathcal{V},\vec{\mathcal{E}})$ is read off the transfer matrix in \eqref{eqn:example_circuit_LDIM}, with the vertex set $\mathcal{V}$ corresponding to the three node voltages and the edge set $\vec{\mathcal{E}}$ comprising the directed edges $V_1\rightarrow V_2$ and $V_2\rightarrow V_3$.

\par The model \eqref{eqn:example_circuit_LDIM} offers substantial leverage for system identification, in terms of both excitation and identifiability. $\mathrm{i})$ Each of $V_1$, $V_2$, and $V_3$ is excited by the noise of its own devices; the individual transfer functions $\hat{\mathcal{H}}_{ij}(\omega)$ can be identified non-invasively, with no external excitation. $\mathrm{ii})$ The graph captures a signal flow structure determined by the circuit connectivity. As a result, reconstructing it from measured voltages recovers its connectivity. $\mathrm{iii})$ The graph further aids transfer-function estimation in the presence of parallel and feedback paths, again purely from voltage measurements. $\mathrm{iv})$ Non-invasive identification enabled by intrinsic excitation and graphical tools can be leveraged to diagnose faults in the circuit.
\subsection{Influence Flow Model of Circuits}
\par Similar to the illustrative simple example outlined in the earlier section (Section~\ref{subsec:motivativating_example}), under the structural restrictions and approximations given below, a large class of multistage amplifiers built from common-source and source-follower stages admits a model of the form
\begin{align}
    \hat{V}(\omega)=\hat{\mathcal{H}}(\omega)\hat{V}(\omega)+\hat{\varepsilon}(\omega),\label{eqn:voltage_LDIM}
\end{align}
where $\hat{V}(\omega)$ is the $n\times1$ vector of Fourier transforms of the measured voltages, $\hat{\mathcal{H}}(\omega)$ is an $n\times n$ transfer matrix, and $\hat{\varepsilon}(\omega)$ is an $n\times1$ vector of unmeasured noise whose power spectral density (PSD) matrix $\Phi_{\varepsilon\varepsilon}(\omega)$ is diagonal. We refer to \eqref{eqn:voltage_LDIM} as a linear dynamic influence model (LDIM) of the circuit~\cite{materassi_Signal_selection}. As in the example illustrated in Fig~\ref{fig:LDIM_Example_Circuit_and_its_graph}, the influence flow is represented by a directed graph, the generative graph $\vec{\mathcal{G}}=(\mathcal{V},\vec{\mathcal{E}})$, with $\mathcal{V}=\{V_1,~V_2,\cdots,V_n\}$ and $\vec{\mathcal{E}}=\{(V_i,V_j)\mid \hat{\mathcal{H}}_{ji}(\omega)\neq0\}$, where $(V_i,V_j)$ denotes the edge $V_i\rightarrow V_j$. The remainder of this section states the structural restrictions and approximations under which \eqref{eqn:voltage_LDIM} holds and gives an intuitive account of why it does; a detailed derivation is provided in Section~\ref{subsec:struct_properties}~and~\ref{subsec:LDIM_model_derivation} of supplementary materials.
\subsubsection{Biasing and Circuit Model for Analysis}
\begin{figure}[!t]
    \centering
    \subfloat[]{\includegraphics[trim={0in 0in 0in 0in}, clip]{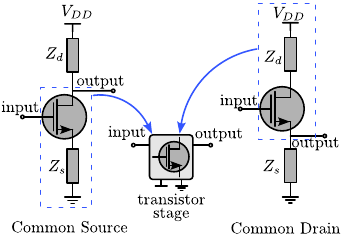}\label{fig:amplifier_stage}}
    \hfill
    \subfloat[]{\includegraphics[trim={0in 0in 0in 0in}, clip]{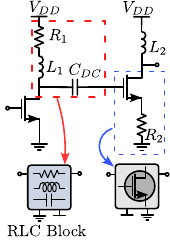}\label{fig:RLC_block}}
    \caption{(a) MOSFET-based amplifier stages in common-source and common-drain mode and its representative symbol, (b) an example showing RLC block.}
    \label{fig:amplifier_stage_RLC_block}
\end{figure}
\par To facilitate the structural analysis of such amplifiers, each amplifier stage is represented by the consolidated symbol with \emph{input} and \emph{output ports} shown in Fig.~\ref{fig:amplifier_stage}. Passive elements whose \emph{only} connections are to a transistor terminal and to ground or the supply, namely $Z_s$ for CS stages and $Z_d$ for CD stages, are subsumed within the stage symbol. In contrast, the passive sub-circuits that carry signal from the output port of one stage to the input ports of others are treated as multi-port RLC networks, referred to as \emph{RLC blocks}, an example of which is shown in Fig.~\ref{fig:RLC_block}. An electrical path consisting solely of resistors, inductors, and capacitors is called a \emph{direct RLC path} if it contains neither ground nor a power supply node as an intermediate node.
\subsubsection{Structural Restrictions and Approximations}\label{subsec:Assumptions}
\par The following structural restrictions are imposed on the circuits.
\begin{assumption}\label{assump:no_rlc_between_outputs}
    There is no \emph{direct RLC path} between output ports of two amplifier stages.
\end{assumption}
\begin{assumption}\label{assump:no_rlc_between_same_transistor_terminals}
    There is no \emph{direct RLC path} between the gate and drain or gate and source of the same transistor.
\end{assumption}
\par Together, these restrictions rule out reverse coupling between stages, so that signals propagate in one direction through the amplifier. Many practical circuits, including multistage radio frequency amplifiers, tuned amplifiers, and trans-impedance amplifiers, satisfy Assumption~\ref{assump:no_rlc_between_outputs} and Assumption~\ref{assump:no_rlc_between_same_transistor_terminals} \cite{motchenbacher1993low,THjang8Stage,hasanCMOSbandpass}. 
\begin{remark}
It is possible that circuits that violate these assumptions can still be modeled within the LDIM framework on a case-by-case basis, as demonstrated in later sections.
\end{remark}

\par The circuits under the influence of their intrinsic noise can be modeled via a small perturbation about a fixed bias point wherein a small-signal treatment applies. Three further approximations are made. First, the parasitic capacitances of the transistors are neglected which is reasonable at frequencies well below the parasitic poles of the circuit under test. Here the modeling accuracy is expected to degrade toward higher frequencies, a trend confirmed by the validation results in Section~\ref{sec:circuits_under_study_and_LDIM_validation}. Second, the gate noise and the thermal noise of the passive components are neglected, as both are small compared to the channel thermal and flicker noise of the transistors~\cite{grayAnalogICDesign}. In addition, the gate current of each transistor is taken to be negligible owing to the high input impedance of the MOSFET; thus a stage loads the preceding one only weakly.
\begin{remark}
    Although the thermal noise of the passive components is neglected here for analytical tractability, all passive components include such noise in every simulation reported in this article, and such noise is unavoidable in the hardware prototype. The proposed framework remains effective across all these cases, confirming that the assumption does not compromise the results in practice.
\end{remark}
\subsubsection{Intuition Behind the Influence Flow Model}
\begin{figure}[!t]
    \centering
    \includegraphics[scale=1, trim={0in 0in 0in 0in}, clip]{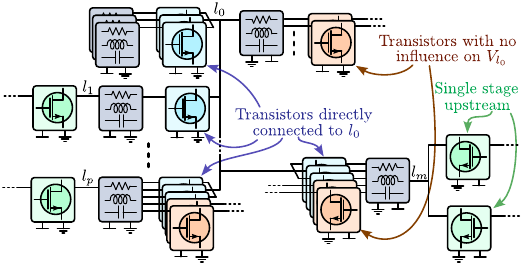}
    \caption{Circuit layout around a measured node $l_0$ resulting from the structural assumptions. Each of the nodes $l_1,~l_2,\cdots,l_p$ drives the input of an amplifier stage through an RLC block, and the output of that stage is connected to $l_0$.}
    \label{fig:transistor_network_l_0_node_structure_large_signal}
\end{figure}
\par The \emph{measured nodes} are those at which the output ports of one or more amplifier stages are connected. As shown in Section~\ref{subsec:struct_properties} of supplementary material, Assumptions~\ref{assump:no_rlc_between_outputs}~and~\ref{assump:no_rlc_between_same_transistor_terminals} constrain the connectivity around each such node, yielding the layout of Fig.~\ref{fig:transistor_network_l_0_node_structure_large_signal}. Let $l_0$ be an arbitrary measured node. Its voltage is determined by two contributions: the voltages at the nodes $l_1,~l_2,\cdots,l_p$ lying one stage upstream, each of which drives, through an RLC block, the input of an amplifier stage whose output is connected to $l_0$; and the noise of the transistors whose drain or source connects directly to $l_0$. The influence of any other measured node on $l_0$ is only via the nodes $l_1,~l_2\cdots l_p$.

\par Two structural properties of the model follow. First, the transfer matrix $\hat{\mathcal{H}}(\omega)$ has a sparsity pattern whose only nonzero entries correspond to nodes one stage upstream of a given node. Second, each transistor's output connects to a single measured node, which implies that its noise contributes to that node alone; distinct noise components $\hat{\varepsilon}_l(\omega)$ and $\hat{\varepsilon}_m(\omega)$ therefore draw on disjoint and mutually independent transistor noise sources, and the power spectral density matrix of $\hat{\varepsilon}(\omega)$ is diagonal.

\section{Non-Invasive Identification and Fault Diagnosis}\label{sec:sysID_and_FLTdiag}
\par In this section, we present proposed non-invasive system identification and fault diagnosis methods. We demonstrate that intrinsic excitation at every measured node enables recovery of two quantities from passive voltage measurements alone: a graphical representation of the influence flow structure, which encodes the circuit connectivity, and the frequency responses of the individual transfer functions in $\hat{\mathcal{H}}(\omega)$. We first describe the reconstruction of the graphical representation, then the estimation of the transfer function frequency responses, and finally how both capabilities support the diagnosis of hard and soft faults. The formal preliminaries and theoretical results underlying these methods appear in Section~\ref{sec:SUPP_net_recons_sys_ID_prelims} of the supplementary material.
\subsection{Determining Influence Flow Structure}\label{subsec:net_recons_algorithmic}
\par The LDIM of a circuit encodes a graphical structure describing the flow of influence among the measured node voltages. The objective of network reconstruction is to recover a representation of the influence structure from measured voltages alone. Consider a measurement horizon of $T$ samples and let $\mathrm{v}_i:=\{v_i(0),~v_i(1),\cdots,v_i(T)\}$ denote the voltage samples measured at the node corresponding to $V_i$ of a circuit, and let $\mathcal{D}=\{\mathrm{v}_i\mid i\in\{1,~2,\cdots,n\}\}$ collect these samples over all nodes associated with the LDIM. The task is then to recover a representation of the graphical structure from $\mathcal{D}$.

\par
\begin{figure}[!t]
    \centering
    \subfloat[]{\includegraphics[trim={0in 0in 0in 0in}, clip]{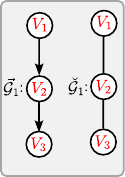}\label{fig:essential_graph_example1}}
    \hfill
    \subfloat[]{\includegraphics[trim={0in 0in 0in 0in}, clip]{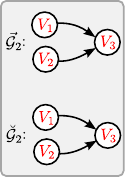}\label{fig:essential_graph_example2}}
    \hfill
    \subfloat[]{\includegraphics[trim={0in 0in 0in 0in}, clip]{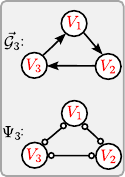}\label{fig:PAG_example1}}
    \hfill
    \subfloat[]{\includegraphics[trim={0in 0in 0in 0in}, clip]{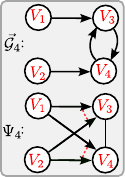}\label{fig:PAG_example2}}
    \caption{(a)--(b) Examples of generative DAGs and their corresponding essential graphs; $\vec{\mathcal{G}}_k$ denotes the generative graph and $\breve{\mathcal{G}}_k$ the corresponding essential graph. (c)--(d) Examples of generative graphs with cycles and their corresponding PAGs; $\Psi_k$ denotes the PAG corresponding to generative graph $\vec{\mathcal{G}}_k$.}
    \label{fig:essential_graph_and_PAG_examples}
\end{figure}

 The true generative graph is generally not identifiable from observational data alone without additional assumptions or intervention experiments. The objective therefore shifts to recovering the most informative representation the data permit. It is established in prior-art that when the generative graph is acyclic, the \emph{essential graph} can be recovered from data alone~\cite{Peter_clark_book}; it recovers the skeleton, and hence the same connectivity as the true generative graph, together with some of the edge directions which include the v-structures, i.e., edges of the form $V_i \rightarrow V_k \leftarrow V_j$ with no edge between $V_i$ and $V_j$. Section~\ref{sec:SUPP_net_recons_sys_ID_prelims} in the supplementary material provides more details on essential graph and recoverable edges. Depending on the nature of the generative graph, the essential graph can be undirected, partially directed, or fully directed. Examples in Fig.~\ref{fig:essential_graph_example1} and Fig.~\ref{fig:essential_graph_example2} depict generative graphs and their associated essential graphs. 

\par When the true generative graph contains feedback, the recoverable object is a \emph{partial ancestral graph} (PAG)~\cite{richardson_CCD}, where each edge endpoint between two nodes is marked with a tail, an arrowhead, or a circle, indicating whether one node is an ancestor of the other, or that the relation is undetermined. Examples of PAGs are shown in Fig.~\ref{fig:PAG_example1} and Fig.~\ref{fig:PAG_example2}. Section~\ref{sec:SUPP_net_recons_sys_ID_prelims} provides details on PAG and its reconstruction. Below we describe the recovery of essential graphs and PAGs from voltage measurements.
\par Algorithms such as Peter--Clark (PC) and Cyclic Causal Discovery (CCD) produce essential graphs and PAGs using conditional independence (CI) tests on data. Both algorithms require such a test, which we describe below. 

\par In this article, we use the frequency-domain Wiener-filter-based CI test of~\cite{rana_wiener_PC}, which proceeds in two stages: estimation of the Wiener filters from data, followed by comparison of specific entries of the estimated filter against a threshold. As a first step, at each frequency we compute the best linear estimate of the Fourier coefficient of the voltage at a node $x$ from the Fourier coefficients, at the same frequency, of the voltages at a set of other nodes comprising $\mathrm{i})$ a second node $y$ and $\mathrm{ii})$ a conditioning set $Z$. We then examine the contribution of the node $y$  on the multivariate estimate of $x$ from $y$ and $Z$ and compare the contribution against a threshold. If the threshold is larger than the estimated contribution, we declare $x$ and $y$ to be conditionally independent given $Z$. The multivariate Wiener filter estimates, which are used for the conditional independence test, are computed using Fast Fourier Transform (FFT) as follows. Let $N=2^a$, $a\in\mathbb{N}$, and $\Omega_N:=\{\omega_0,~\omega_1,\cdots,\omega_{N-1}\}$, where $\omega_k:=\frac{2\pi k}{N}$. Each voltage time series is partitioned into $R$ segments of length $N$, which are used to compute the FFT. The Fourier coefficient obtained from the $r^{\mathrm{th}}$ segment of $\mathrm{v}_i$ is
\begin{equation}
    \hat{\mathbf{v}}_i^r(\omega_k)=\frac{1}{\sqrt{N}}\sum_{m=0}^{N-1}\mathrm{v}_i^r(m)e^{-\hat{j}\omega_km},\nonumber
\end{equation}
where $\mathrm{v}_i^r(m)=v_i((r-1)N+m)$ and $\hat{j}=\sqrt{-1}$. Let $x,y\in\mathcal{V}$ and $Z\subset \mathcal{V}$ with $x,y\notin Z$, and define the set $C:=\{y\}\cup Z=\{c_1,\cdots,c_q\}$. Let $\hat{\mathbf{v}}_C^r(\omega_k):=[\hat{\mathbf{v}}_{c_1}^r(\omega_k)~\hat{\mathbf{v}}_{c_2}^r(\omega_k)~\cdots~\hat{\mathbf{v}}_{c_q}^r(\omega_k)]^\top$ be the vector obtained by stacking the Fourier coefficients from the $r^\mathrm{th}$ segment of the time series corresponding to the nodes in $C$.

\par Define the vector $\chi_x(\omega_k):=[\hat{\mathbf{v}}_x^1(\omega_k)~\cdots~\hat{\mathbf{v}}_x^R(\omega_k)]^\top\in\mathbb{C}^{R}$ and the matrix $\chi_C(\omega_k)\in\mathbb{C}^{R\times q}$ whose $r^{\mathrm{th}}$ row is $\left(\hat{\mathbf{v}}_C^r(\omega_k)\right)^\top$. The Wiener filter at frequency $\omega_k$ required for the CI test of $x$ and $y$ given $Z$ is then obtained by solving the least-squares problem
\begin{equation}
    W_{x|(y,Z)}(\omega_k):=\arg\!\min_{\beta\in\mathbb{C}^q}\left|\left|\chi_x(\omega_k)-\chi_C(\omega_k)\beta\right|\right|_2^2.\label{eqn:wiener_filter_estimation}
\end{equation}
The minimizer $W_{x|(y,Z)}(\omega_k)$ holds the coefficients of the best linear estimate of the Fourier coefficient of the voltage at node $x$ formed from the Fourier coefficients at $\omega_k$ of the voltages at the nodes in $C$, and each of its entries measures the contribution of the corresponding node to that estimate. Let the component of the estimated filter $W_{x|(y,Z)}(\omega_k)$ that operates on $y$ be denoted by $W_{x,[y]|(y,Z)}(\omega_k)$. For a threshold $\tau$ and a chosen set of frequencies $\breve{\Omega}\subseteq\Omega_N$, if
\begin{equation}
    \frac{1}{|\breve{\Omega}|}\sum_{\omega_k\in\breve{\Omega}}\left|W_{x,[y]|(y,Z)}(\omega_k)\right|<\tau,
\end{equation}
then $x$ and $y$ are declared conditionally independent given $Z$, and we say that $wsep(x,Z,y)$ holds. The threshold $\tau$ is selected using the sparsity-based rule of~\cite{rana_wiener_PC}.

\par The PC algorithm uses the above described CI test to recover the essential graph from voltage measurement data in three sequential stages, as given in Algorithm~\ref{alg:PC_Pseudocode}. The algorithm starts from a fully connected undirected graph. In the first stage it performs CI tests on each node pair in ascending order of conditioning-set size. If two nodes are found to be conditionally independent given $Z$, the edge between them is removed and $Z$ is recorded as their separating set. In the second stage, the algorithm examines each triple of nodes $a,b,c$ in which $a$ and $c$ are adjacent, $b$ and $c$ are adjacent, but $a$ and $b$ are not, and uses the separating set of $a$ and $b$ to determine whether $c$ is a collider, that is, whether both edges are directed into $c$ $(a\rightarrow c\leftarrow b)$. In the third stage it orients as many of the remaining edges as possible by applying rules that avoid creating new colliders or directed cycles.
\begin{algorithm}[tbp]
  \caption{Wiener-PC}\label{alg:PC_Pseudocode}
  \begin{algorithmic}
    \STATE \textbf{Input:} Voltage samples $\mathcal{D}$ from the circuit, frequency set $\breve{\Omega}$, threshold $\tau$, largest conditioning-set size $\eta_\mathrm{max}$.
    \STATE \textbf{Output:} Essential graph $\breve{\mathcal{G}}$.
    \vspace{0.1cm}
    \STATE Form the complete undirected graph $\mathcal{G}=(\mathcal{V},\mathcal{E})$.
    \STATE \textbf{Stage 1 (skeleton):} For every pair $x,y\in\mathcal{V}$, test $wsep(x,Z,y)$ over the conditioning sets $Z\subseteq\mathcal{V}\setminus\{x,y\}$ in increasing order of $|Z|$, up to $|Z|=\eta_\mathrm{max}$. If separation holds for some $Z$, remove the edge $x-y$ and store $Sepset(x,y)=Z$.
    \STATE \textbf{Stage 2 (colliders):} For every triple $a,b,c$ where $a$ and $c$ are adjacent, $b$ and $c$ are adjacent but $a$ and $b$ are not adjacent, orient $c$ as a collider if $c\notin Sepset(a,b)$.
    \STATE \textbf{Stage 3 (propagation):} Apply the orientation rules of~\cite{Peter_clark_book} repeatedly until no further edge can be oriented.
  \end{algorithmic}
\end{algorithm}
\par The CCD algorithm uses the same Wiener-filter-based CI test to recover PAGs from voltage measurement data, as given in Algorithm~\ref{alg:CCD_Pseudocode}. Starting from a complete graph, it prunes edges by CI testing in its first stage; here $\mathit{Adjacent}(\Psi,x)$ denotes the set of nodes adjacent to $x$ in the graph $\Psi$. In the second stage it iterates over node triples $a,b,c$ in which $a$ and $c$ are adjacent, $b$ and $c$ are adjacent, but $a$ and $b$ are not, and uses the separating set of $a$ and $b$ to determine whether $c$ is a collider or a non-collider. In the subsequent stages it refines these collider marks using CI tests over larger conditioning sets, and orients the remaining edge endpoints accordingly.
\begin{algorithm}[tbp]
  \caption{Wiener-CCD}\label{alg:CCD_Pseudocode}
  \begin{algorithmic}
    \STATE \textbf{Input:} Voltage samples $\mathcal{D}$ from the circuit, frequency set $\breve{\Omega}$, threshold $\tau$.
    \STATE \textbf{Output:} PAG $\Psi$.
    \vspace{0.1cm}
    \STATE Form $\Psi$ with an edge $x\circ\mbox{--}\circ y$ between every pair of nodes in $\mathcal{V}$.
    \STATE \textbf{Stage 1 (skeleton):} For increasing $\eta=0,1,2,\cdots$, and for every adjacent pair $x,y$ with $|\mathit{Adjacent}(\Psi,x)\setminus\{y\}|\geq \eta$, test $wsep(x,Z,y)$ over all $Z\subseteq \mathit{Adjacent}(\Psi,x)\setminus\{y\}$ with $|Z|=\eta$. If separation holds, remove the edge and store $Sepset(x,y)=Z$.
    \STATE \textbf{Stage 2 (colliders and non-colliders):} For every triple $a,b,c$ with $a,c$ and $b,c$ adjacent but $a,b$ non-adjacent, orient $c$ as a collider if $c\notin Sepset(a,b)$ and as a non-collider otherwise.
    \STATE \textbf{Stage 3 (further orientation):} Using CI tests conditioned on supersets of the separating sets, identify additional orientation constraints and orient the remaining endpoints following~\cite{richardson_CCD}.
  \end{algorithmic}
\end{algorithm}
\subsection{Non-Invasive Identification of Transfer Functions}\label{subsec:sysID_algorithmic}
\par Here, we present the proposed non-invasive system identification method. Let $\mathcal{D}$ denote the measured voltage samples from the circuit driven by its intrinsic noise as mentioned before. The objective is to estimate the transfer functions $\hat{\mathcal{H}}_{ji}(\omega)$ from these samples using the generative graph $\vec{\mathcal{G}}$. Algorithm~\ref{alg:noninvasive_ID} produces these estimates, assuming the generative graph $\vec{\mathcal{G}}$ is available. The graph $\vec{\mathcal{G}}$ may be obtained from the LDIM of the circuit or, whenever possible, reconstructed from measurement data. For each nonzero entry of $\hat{\mathcal{H}}(\omega)$, the estimation proceeds in two steps. First, $\vec{\mathcal{G}}$ is used to determine whether a special estimation criterion, such as the revolving-door criterion~\cite{materassi_Signal_selection}, is required. This graph based requirement checking step matters because parallel signal paths or feedback cycles render a naive spectral estimate (for example, by using only data at the input and output, which are $v_i$ and $v_j$ respectively for $\hat{\mathcal{H}}_{ji}$, to obtain the PSD) inaccurate, as demonstrated later in the article. Second, the frequency response is estimated from the sampled voltages, either through the identified criterion or, where none is needed, directly from the estimated power spectral densities.
\begin{algorithm}[tbp]
      \caption{Non-Invasive System Identification}\label{alg:noninvasive_ID}
      \begin{algorithmic}
        \STATE \textbf{Input:} Voltage samples $\mathcal{D}$ from the circuit, generative graph of underlying LDIM $\vec{\mathcal{G}}=(\mathcal{V},\vec{\mathcal{E}})$.
        \STATE \textbf{Output:} Estimate $\tilde{\mathcal{H}}_{ji}(\omega)$ of transfer functions $\hat{\mathcal{H}}_{ji}(\omega)$.
        \vspace{0.1cm}
        \REPEAT
            \STATE Choose edge $(V_i, V_j)\in \vec{\mathcal{E}}$.
            \STATE Using $\vec{\mathcal{G}}$, determine whether a special criterion (e.g., revolving-door) is required to estimate $\hat{\mathcal{H}}_{ji}(\omega)$.
            \IF{a special estimation criterion is required}
                \STATE Apply the criterion to obtain $\tilde{\mathcal{H}}_{ji}(\omega)$ from $\mathcal{D}$.
            \ELSE
                \STATE Obtain $\tilde{\mathcal{H}}_{ji}(\omega)$ directly from the power spectral densities estimated from $\mathcal{D}$.
            \ENDIF
        \UNTIL{all edges have been considered.}
      \end{algorithmic}
\end{algorithm}
\par If no special criterion is required for the identification of a transfer function, the estimate is obtained directly from the estimated power spectral densities as:
\begin{equation}
    \tilde{\mathcal{H}}_{ji}(\omega)=\frac{\tilde{\Phi}_{\mathrm{v}_j\mathrm{v}_i}(\omega)}{\tilde{\Phi}_{\mathrm{v}_i\mathrm{v}_i}(\omega)},\label{eqn:PSD_based_tf_estimate}
\end{equation}
where $\tilde{\Phi}_{\mathrm{v}_j\mathrm{v}_i}(\omega)$ is the estimated cross power spectral density (CPSD) of $\mathrm{v}_j$ and $\mathrm{v}_i$, and $\tilde{\Phi}_{\mathrm{v}_i\mathrm{v}_i}(\omega)$ is the estimated power spectral density of $\mathrm{v}_i$. In this article, Welch's method with a Hann window is used to estimate the PSDs and CPSDs \cite{Welch_method}.

\par In this article, we use the revolving-door criterion to demonstrate non-invasive identification of transfer functions in a circuit containing cycles, where conventional input--output PSD-based estimation fails. The revolving-door criterion, adapted from \cite{materassi_Signal_selection}, is described briefly in the following. Consider an LDIM whose generative graph is a three-node cycle of the form shown in Fig.~\ref{fig:PAG_example1}, with the nodes relabeled $V_i,~V_j,$ and $V_k$. Consider in such a cycle estimating the direct influence of $V_i$ on $V_j$, given by $\hat{\mathcal{H}}_{ji}(\omega)$. However, the direct influence is confounded by the feedback path through which $V_j$ influences $V_i$, namely $V_j\rightarrow V_k\rightarrow V_i$. It can be established (see \cite{materassi_Signal_selection}), accounting for the feedback path, that $\hat{\mathcal{H}}_{ji}(\omega)$ satisfies the implicit relation
\begin{align}
    \hat{\mathcal{H}}_{ji}(\omega) &= \Bigg\{ 1 - W_{V_j,[V_k]|(V_i,V_k)}(\omega)W_{V_k,[V_j]|(V_j,V_i)}(\omega)\nonumber\\
    &- W_{V_j,[V_k]|(V_i,V_k)}(\omega)W_{V_k,[V_i]|(V_j,V_i)}(\omega) \bigg( 1\nonumber\\
    &- W_{V_i,[V_j]| (V_k,V_j)}(\omega)\hat{\mathcal{H}}_{ji}(\omega)
    - W_{V_i,[V_k]|(V_k,V_j)}(\omega)\nonumber\\
    &\cdot W_{V_k,[V_i]|(V_j,V_i)}(\omega) \bigg)^{-1}  W_{V_i,[V_k]|(V_k,V_j)}(\omega) \nonumber\\
    &\cdot W_{V_k,[V_j]|(V_j,V_i)}(\omega) \Bigg\}^{-1} W_{V_j,[V_i]|(V_i,V_k)}(\omega).\label{eqn:revolving_door}
\end{align}

\par The transfer function is obtained by solving the implicit relation of \eqref{eqn:revolving_door}, which is quadratic in $\hat{\mathcal{H}}_{ji}(\omega)$ and therefore yields two solutions at each frequency $\omega_k\in\Omega_L\subseteq\Omega_N$, where $\Omega_L$ is the set of chosen frequencies over which the frequency response is obtained. Only one of these corresponds to the true transfer function. We resolve such ambiguity in two steps, summarized in Algorithm~\ref{alg:root_selection}. Because the two solutions at each frequency appear in no particular order, we first sort them across frequency into two candidate frequency responses, each varying smoothly with $\omega$, and then select the candidate with the larger average gain, as described next.

\par \emph{Root tracking:} Let $\gamma_1(\omega_k)$ and $\gamma_2(\omega_k)$ denote the two solutions of \eqref{eqn:revolving_door} at $\omega_k$, and let $\Gamma_{ji}^{(a)}$ and $\Gamma_{ji}^{(b)}$ denote the two candidate frequency responses being assembled. Proceeding in increasing order of $k$, and given a window length $\mu$, we compute the distance metrics:
\begin{align}
    d_1(\omega_k,\mu):=&\left|\gamma_1(\omega_k)-\frac{1}{\mu}\sum_{l=1}^{\mu}\Gamma_{ji}^{(a)}(\omega_{k-l})\right|\nonumber\\
    &+ \left|\gamma_2(\omega_k)-\frac{1}{\mu}\sum_{l=1}^{\mu}\Gamma_{ji}^{(b)}(\omega_{k-l})\right|,\label{eqn:root_track_dist_metric_1}
\end{align}
\begin{align}
    d_2(\omega_k,\mu):=&\left|\gamma_2(\omega_k)-\frac{1}{\mu}\sum_{l=1}^{\mu}\Gamma_{ji}^{(a)}(\omega_{k-l})\right|\nonumber\\
    &+ \left|\gamma_1(\omega_k)-\frac{1}{\mu}\sum_{l=1}^{\mu}\Gamma_{ji}^{(b)}(\omega_{k-l})\right|.\label{eqn:root_track_dist_metric_2}
\end{align}
If $d_1(\omega_k,\mu)\le d_2(\omega_k,\mu)$ we set $\Gamma_{ji}^{(a)}(\omega_{k}):=\gamma_1(\omega_k)$ and $\Gamma_{ji}^{(b)}(\omega_{k}):=\gamma_2(\omega_k)$; otherwise the assignment is swapped. Where fewer than $\mu$ samples are available, the entire candidate frequency response accumulated so far is used. This assignment relies on both solutions of \eqref{eqn:revolving_door} varying smoothly with frequency, so that each solution lies closer to the recent history of its own candidate than to that of the other.

\par \emph{Root selection:} The two candidate frequency responses differ in magnitude, and we select between them by comparing their average gains over $\Omega_L$,
\begin{equation}
    \Delta_{ji}^{(a)}=\frac{1}{|\Omega_L|}\sum_{\omega_k\in\Omega_L}\left|\Gamma_{ji}^{(a)}(\omega_{k})\right|,\nonumber
\end{equation}
and likewise $\Delta_{ji}^{(b)}$. Each stage of the circuit under study, the MSTA-TIA described in Section~\ref{sec:circuits_under_study_and_LDIM_validation}, is designed to amplify, and for this circuit one candidate frequency response obtained from the revolving-door criterion has an average gain above unity while the other attenuates. We therefore take the amplifying response as the estimate, setting $\tilde{\mathcal{H}}_{ji}(\omega_k):=\Gamma_{ji}^{(a)}(\omega_k)$ for all $\omega_k\in\Omega_L$ if $\Delta_{ji}^{(a)}>\Delta_{ji}^{(b)}$, and $\tilde{\mathcal{H}}_{ji}(\omega_k):=\Gamma_{ji}^{(b)}(\omega_k)$ otherwise.
\begin{algorithm}[tbp]
  \caption{Root Selection for Revolving-Door Criterion}\label{alg:root_selection}
  \begin{algorithmic}
    \STATE \textbf{Input:} Solution pairs $\gamma_1(\omega_k),~\gamma_2(\omega_k)$ of \eqref{eqn:revolving_door} for $\omega_k\in\Omega_L$; window length $\mu$.
    \STATE \textbf{Output:} Estimate $\tilde{\mathcal{H}}_{ji}(\omega_k)$.
    \vspace{0.1cm}
    \STATE \textbf{Stage 1 (root tracking):} For increasing $k$, assign $\gamma_1(\omega_k)$ and $\gamma_2(\omega_k)$ to the candidate frequency responses $\Gamma_{ji}^{(a)}$ and $\Gamma_{ji}^{(b)}$ so as to minimize the total distance to the $\mu$-sample moving averages of the two candidate frequency responses given by \eqref{eqn:root_track_dist_metric_1} and \eqref{eqn:root_track_dist_metric_2}.
    \STATE \textbf{Stage 2 (average gain):} Compute the average gains $\Delta_{ji}^{(a)}$ and $\Delta_{ji}^{(b)}$ of the candidate frequency responses.
    \STATE \textbf{Stage 3 (selection):} Select the candidate frequency response with the larger average gain as the estimated frequency response $\tilde{\mathcal{H}}_{ji}(\omega_k)$.
  \end{algorithmic}
\end{algorithm}
\par Two properties distinguish the proposed approach from traditional system identification in circuits. The excitation being exploited is intrinsic and spatially distributed: every node is driven by the noise of its own devices, and because the channel noise is broadband, it provides persistent excitation over a wide frequency range without any external injected signal. In addition, the generative graph enables graph-based estimation tools, such as the revolving-door criteria, that remain valid in the presence of parallel paths and feedback, where methods lacking such structural information would fail. In the supplementary material we also provide a means of determining the direct influence of a node $i$ on another node $j$  when multiple other paths, from node $i$ passing through other nodes influence node $j$.
\subsection{Fault Diagnosis Methods}\label{subsec:FLTdiag_algorithmic}
\par Here, we leverage the influence flow models to devise fault diagnosis methods. The graphical representation of the influence flow model captures the connectivity structure of the circuit, and the transfer functions of the model depend on the circuit parameters. Consequently, reconstruction of the graphical structure enables the diagnosis of structural (hard) faults, and non-invasive identification of the transfer functions enables the diagnosis of parametric (soft) faults.
\subsubsection{Hard-Fault Diagnosis}\label{subsubsec:hard_FLTdiag_algorithmic}
\begin{algorithm}[tbp]
      \caption{Hard-Fault Diagnosis}\label{alg:hard_fault_diagnosis}
      \begin{algorithmic}
        \STATE \textbf{Input:} Voltage samples $\mathcal{D}$ from the circuit under test, generative graph $\vec{\mathcal{G}}=(\mathcal{V},\vec{\mathcal{E}})$ of the LDIM of the nominal circuit.
        \STATE \textbf{Output:} Faulty region of the circuit.
        \vspace{0.1cm}
        \IF{$\vec{\mathcal{G}}$ is acyclic}
            \STATE Reconstruct the essential graph $\breve{\mathcal{G}}_\mathrm{est}$ from $\mathcal{D}$ using Algorithm~\ref{alg:PC_Pseudocode}.
            \STATE Compare $\breve{\mathcal{G}}_\mathrm{est}$ with the nominal essential graph $\breve{\mathcal{G}}_\mathrm{nom}$ to identify discrepancies and locate the fault.
        \ELSE
            \STATE Reconstruct the PAG $\Psi_\mathrm{est}$ from $\mathcal{D}$ using Algorithm~\ref{alg:CCD_Pseudocode}.
            \STATE Compare $\Psi_\mathrm{est}$ with the nominal PAG $\Psi_\mathrm{nom}$ to identify discrepancies and locate the fault.
        \ENDIF
      \end{algorithmic}
\end{algorithm}
\par Section~\ref{subsec:net_recons_algorithmic} shows that sampled voltage measurements alone suffice to reconstruct a representation of the influence flow structure. Hard faults, such as open or short circuits, can alter flow structure. Algorithm~\ref{alg:hard_fault_diagnosis} therefore localizes hard faults by comparing the reconstructed graph with its nominal counterpart. If the nominal generative graph $\vec{\mathcal{G}}$ is acyclic, the algorithm reconstructs the essential graph using the PC algorithm; otherwise, it reconstructs the PAG using the CCD algorithm. The nominal essential graph $\breve{\mathcal{G}}_\mathrm{nom}$ and the nominal PAG $\Psi_\mathrm{nom}$ follow either from the nominal generative graph or from reconstruction on a known fault-free instance of the circuit. Either approach suffices; in this article, we obtain $\breve{\mathcal{G}}_\mathrm{nom}$ and $\Psi_\mathrm{nom}$ from $\vec{\mathcal{G}}$.
\subsubsection{Soft-Fault Diagnosis}\label{subsubsec:soft_FLTdiag_algorithmic}
\begin{algorithm}[tbp]
      \caption{Soft-Fault Diagnosis}\label{alg:soft_fault_diagnosis}
      \begin{algorithmic}
        \STATE \textbf{Input:} Voltage samples $\mathcal{D}$ from the circuit under test, generative graph $\vec{\mathcal{G}}=(\mathcal{V},\vec{\mathcal{E}})$ of the LDIM of the nominal circuit, frequency set $\mathcal{W}$, nominal frequency response $P(\omega_k)~\forall \omega_k\in\mathcal{W}$, analytical model $\hat{\mathcal{H}}(\omega;\theta)$ with parameter index set $\mathcal{P}$, nominal values $\theta^{\mathrm{nom}}$, and search intervals $[\underline{\theta}_p,\overline{\theta}_p]$ for $p\in\mathcal{P}$.
        \STATE \textbf{Output:} Faulty edge $(V_{i^\star},V_{j^\star})$, faulty parameter $p^\star$, estimated value $\theta^\star_{p^\star}$.
        \vspace{0.1cm}
        \STATE $M(\omega_k)\leftarrow \tilde{\mathcal{H}}(\omega_k)$ for all $\omega_k\in\mathcal{W}$, using Algorithm~\ref{alg:noninvasive_ID} on $\mathcal{D}$
        \STATE $\delta\leftarrow0$
        \REPEAT
            \STATE Choose edge $(V_i, V_j)\in \vec{\mathcal{E}}$
            \STATE $\delta^\prime\leftarrow \left(\sum_{\omega_k\in\mathcal{W}}\left||P_{ji}(\omega_k)|-|M_{ji}(\omega_k)|\right|\right)/|\mathcal{W}|$
            \IF{$\delta^\prime>\delta$}
                \STATE $\delta\leftarrow\delta^\prime$, $~(V_{i^\star},V_{j^\star})\leftarrow(V_i, V_j)$
                \STATE $\hat{\mathcal{H}}^{(f)}(\omega;\theta)\leftarrow\hat{\mathcal{H}}_{ji}(\omega;\theta)$, $~M^{(f)}(\omega)\leftarrow M_{ji}(\omega)$
                \STATE $\mathcal{P}^{(f)}\leftarrow \{p\in\mathcal{P}\mid \hat{\mathcal{H}}^{(f)}$ depends on $\theta_p\}$
            \ENDIF
        \UNTIL{all edges have been considered.}
        \vspace{0.1cm}
        \STATE $\sigma\leftarrow\infty$
        \REPEAT
            \STATE Choose a parameter index $p\in\mathcal{P}^{(f)}$
            \STATE $\theta_p^{\star}\leftarrow \arg\!\min_{\theta_p\in[\underline{\theta}_p,\overline{\theta}_p]} J_p(\theta_p)$ \hfill (see \eqref{eqn:fit_objective})
            \IF{$J_p(\theta_p^{\star})<\sigma$}
                \STATE $\sigma\leftarrow J_p(\theta_p^{\star})$, $~p^\star\leftarrow p$
            \ENDIF
        \UNTIL{all $p\in\mathcal{P}^{(f)}$ have been considered.}
      \end{algorithmic}
\end{algorithm}
\par Soft faults change component values without altering the circuit topology. Consequently, the generative graph of the faulty circuit coincides with the nominal generative graph $\vec{\mathcal{G}}$, and the fault manifests only in the transfer functions of the LDIM. Algorithm~\ref{alg:soft_fault_diagnosis} exploits the deviation of the transfer functions in two stages.

\par In the first stage, the algorithm applies the non-invasive identification method of Algorithm~\ref{alg:noninvasive_ID} to the dataset $\mathcal{D}$ collected from the faulty circuit and obtains the frequency response $M(\omega_k)$ for all $\omega_k\in\mathcal{W}$. The frequency set $\mathcal{W}$ is a hyperparameter; its choice depends on the sampling frequency, the number of samples in $\mathcal{D}$, and the operating frequency range of the circuit. The algorithm then iterates over all edges of $\vec{\mathcal{G}}$ and, for each edge $(V_i,V_j)$, computes the average absolute difference between the magnitudes of the nominal frequency response $P_{ji}(\omega_k)$ and the faulty frequency response $M_{ji}(\omega_k)$. The edge with the largest difference is designated as the faulty edge $(V_{i^\star},V_{j^\star})$. The nominal frequency response $P(\omega_k)$ follows either from evaluating the analytical transfer functions of the LDIM at the nominal parameter values or from measurements of a known fault-free instance of the circuit. Either approach suffices; in this article, we estimate $P(\omega_k)$ from data collected on a fault-free instance. At the conclusion of the first stage, the algorithm returns the faulty edge $(V_{i^\star},V_{j^\star})$, the estimated frequency response $M^{(f)}(\omega)$ of the faulty edge, the associated parametrized analytical transfer function $\hat{\mathcal{H}}^{(f)}(\omega;\theta)$, and the set $\mathcal{P}^{(f)}\subseteq\mathcal{P}$ of indices of the parameters on which $\hat{\mathcal{H}}^{(f)}(\omega;\theta)$ depends. Here, $\mathcal{P}$ indexes all parameters of the circuit.

\par In the second stage, the algorithm uses $\hat{\mathcal{H}}^{(f)}(\omega;\theta)$, $M^{(f)}(\omega)$, and $\mathcal{P}^{(f)}$ to identify the faulty parameter and estimate its value. For each $p\in\mathcal{P}^{(f)}$, the algorithm computes the optimal value $\theta_p^\star$ by minimizing the cost function
\begin{equation}
    J_p(\theta_p):=\frac{1}{|\mathcal{W}|}\sum_{\omega_k\in\mathcal{W}}\left|\hat{\mathcal{H}}^{(f)}\!\left(\omega_k;\,\theta_p,\theta^{\mathrm{nom}}_{-p}\right)-M^{(f)}(\omega_k)\right|,
    \label{eqn:fit_objective}
\end{equation}
where $\theta^{\mathrm{nom}}_{-p}$ denotes the nominal values of all parameters other than $\theta_p$. Since $\hat{\mathcal{H}}^{(f)}$ depends only on the parameters indexed by $\mathcal{P}^{(f)}$, this choice is equivalent to fixing the parameters indexed by $\mathcal{P}^{(f)}\setminus\{p\}$ at their nominal values. We solve each minimization by a grid search over $[\underline{\theta}_p,\overline{\theta}_p]$. The algorithm designates the parameter that attains the smallest cost $J_p(\theta_p^\star)$ as the faulty parameter $p^\star$ and takes $\theta^\star_{p^\star}$ as the estimate of its value.
\par \emph{Discussion:} Algorithm~\ref{alg:hard_fault_diagnosis} localizes a faulty region of the circuit but typically does not isolate the exact faulty component in the case of an open or short circuit. A natural extension applies the parametric approach of Algorithm~\ref{alg:soft_fault_diagnosis} within the localized region, with search intervals that extend toward extreme component values. Such an extension must account for the mismatch between the nominal generative graph and the structure of the faulty circuit, and we leave its development to future work. Moreover, Algorithm~\ref{alg:soft_fault_diagnosis} operates on a circuit presumed to contain a single parametric fault and identifies the faulty component and its value. The non-invasive identification in principle supports algorithms that also detect faults and that localize and estimate multiple simultaneous faults; such algorithms remain open for future study. This article instead focuses on the non-invasive reconstruction and identification methods and on demonstrating their utility for fault diagnosis.

\section{Circuits Under Test and Influence Flow Model Verification}\label{sec:circuits_under_study_and_LDIM_validation}
\par Building on the framework of the previous sections, we corroborate the efficacy of the presented framework using commercially relevant circuits. We also consider circuits where the structural assumptions are relaxed yet the LDIM interpretation remains valid illustrating the scope of the results go beyond the assumptions needed to ascertain provable guarantees. For each circuit under test (CUT), we give the LDIM equations and validate the accuracy of the resulting transfer functions against AC simulation. All simulations use Cadence Spectre with the $45$-nm open-source process design kit of North Carolina State University~\cite{NCSU_PDK45}. Section~\ref{sec:SUPP_sim_details} of the supplementary material reports the setup for each simulation, and Section~\ref{sec:SUPP_LDIM_of_CUTs} gives the detailed expressions of the LDIM transfer functions.
\subsection{Eight-stage Amplifier}\label{subsec:CUT_eight_stage_amplifier}
\begin{figure}[t]
\centering
    \subfloat[]{\includegraphics[trim={0in 0in 0in 0in}, clip]{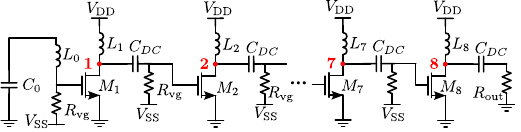}%
    \label{fig:eight_stage_stagger_circuit}}
    \hfill
    \subfloat[]{\includegraphics[trim={0in 0in 0in 0in}, clip]{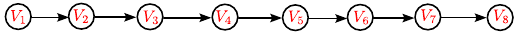}%
    \label{fig:eight_stage_stagger_generative_graph}}
    \hfill
    \subfloat[]{\includegraphics[trim={0in 0in 0in 0in}, clip]{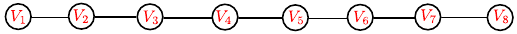}%
    \label{fig:eight_stage_stagger_essential_graph}}
    \caption{(a) Eight-stage amplifier, (b) generative graph, (c) essential graph}
\label{fig:eight_stage_stagger_CUT_graph}
\end{figure}
\begin{figure}
    \centering
    \includegraphics[scale=1.2, trim={0.1in 0.1in 0.1in 0.1in}, clip]{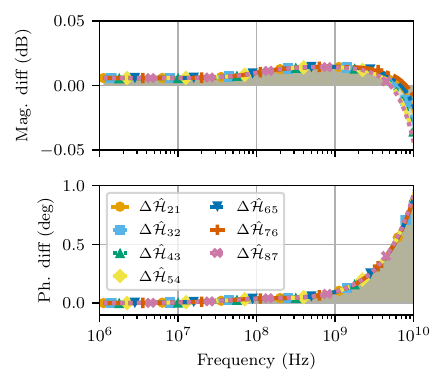}
    \caption{Error between frequency response of LDIM transfer function and AC simulation of the eight stage amplifier.}
    \label{fig:eight_stag_amp_LDIM_vs_AC_Diff_Combined}
\end{figure}
\par The first CUT is an eight-stage stagger-tuned radio frequency (RF) amplifier taken from \cite{THjang8Stage}. A schematic of the circuit is shown in Fig.~\ref{fig:eight_stage_stagger_circuit} with parameter values given in Table~\ref{Table:SUPP_eight_stage_circuit_params} of the supplementary material. As the name suggests, the circuit contains eight amplifier stages connected in a cascaded fashion. The authors of \cite{THjang8Stage} proposed the eight-stage amplifier topology to be used in millimeter-wave communications where multi-stage amplifiers are commonly used. Here, we study the circuit in the context of its LDIM interpretation and the leverage such interpretation provides for design and diagnosis. The eight-stage amplifier satisfies the Assumptions~\ref{assump:no_rlc_between_outputs}~and~\ref{assump:no_rlc_between_same_transistor_terminals}. Thus, using the modeling framework developed in Section~\ref{sec:LDIM_of_Transistor_Amplifiers}, the LDIM for the circuit can be obtained as
\begin{align}
    \hat{V}(\omega)=\hat{\mathcal{H}}(\omega)\hat{V}(\omega)+\hat{\varepsilon}(\omega),\label{eqn:eight_stage_stagger_LDIM}
\end{align}
where $\hat{V}(\omega) := [\hat{V}_1~\hat{V}_2~\hat{V}_3~\hat{V}_4~\hat{V}_5~\hat{V}_6~\hat{V}_7~\hat{V}_8]^\top$ is the voltage vector with $\hat{V}_i$ being the voltage at node $i$ in Fig.~\ref{fig:eight_stage_stagger_circuit}, $\hat{\mathcal{H}}(\omega)$ is the transfer matrix of the form
\begin{align}
    \hat{\mathcal{H}}(\omega) := \begin{bmatrix}
        0 & 0 & 0 & 0 & 0 & 0 & 0 & 0 \\
        \hat{\mathcal{H}}_{21} & 0 & 0 & 0 & 0 & 0 & 0 & 0 \\
        0 & \hat{\mathcal{H}}_{32} & 0 & 0 & 0 & 0 & 0 & 0 \\
        0 & 0 & \hat{\mathcal{H}}_{43} & 0 & 0 & 0 & 0 & 0 \\
        0 & 0 & 0 & \hat{\mathcal{H}}_{54} & 0 & 0 & 0 & 0 \\
        0 & 0 & 0 & 0 & \hat{\mathcal{H}}_{65} & 0 & 0 & 0 \\
        0 & 0 & 0 & 0 & 0 & \hat{\mathcal{H}}_{76} & 0 & 0 \\
        0 & 0 & 0 & 0 & 0 & 0 & \hat{\mathcal{H}}_{87} & 0 
    \end{bmatrix},\nonumber
\end{align}
and $\hat{\varepsilon}(\omega) := [\hat{\varepsilon}_1~\hat{\varepsilon}_2~\hat{\varepsilon}_3~\hat{\varepsilon}_4~\hat{\varepsilon}_5~\hat{\varepsilon}_6~\hat{\varepsilon}_7~\hat{\varepsilon}_8]^\top$ is the vector of unmeasured noise. The LDIM transfer function expressions are given in Section~\ref{sec:SUPP_LDIM_of_CUTs} of supplementary material.

\par Subsequently, we obtain the frequency response of the simulated circuit stages using AC simulation in Cadence Spectre; this constitutes the ground truth for the frequency responses. The difference between the results of the AC simulation and the one derived via the proposed modeling at each frequency provides the modeling error; Fig.~\ref{fig:eight_stag_amp_LDIM_vs_AC_Diff_Combined} shows the resulting modeling errors. The region between each error curve and the zero-error line shaded for clarity. The magnitude error remains within 0.05~dB and the phase error within 1$^\circ$ across the band, indicating high modeling accuracy. The error grows toward higher frequencies, as expected, since our circuit analysis based derivation neglects the device parasitic capacitances, whose influence becomes appreciable as frequency increases. Thus the LDIM framework is validated for the circuit
\subsection{Multi-stage Stagger-tuned Transimpedance Amplifier}\label{subsec:CUT_MSTA_TIA}
\begin{figure}[t]
    \centering
    \begin{minipage}[c]{0.8\linewidth}
        \centering
        \subfloat[]{\includegraphics[width=\linewidth, trim={0in 0in 0in 0in}, clip]{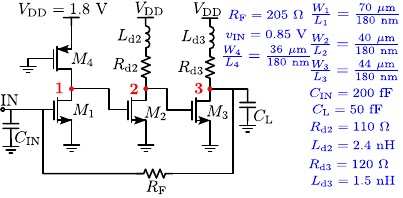}%
        \label{fig:MSTA_TIA_circuit}}
    \end{minipage}
    \hfill
    \begin{minipage}[c]{0.18\linewidth}
        \centering
        \subfloat[]{\includegraphics[width=\linewidth, trim={0in 0in 0in 0in}, clip]{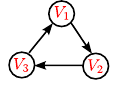}%
        \label{fig:MSTA_TIA_generative_graph}}
        \hfill
        \subfloat[]{\includegraphics[width=\linewidth, trim={0in 0in 0in 0in}, clip]{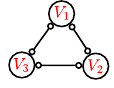}%
        \label{fig:MSTA_TIA_PAG}}
    \end{minipage}
    \caption{(a) MSTA-TIA circuit, (b) generative graph, and (c) partial ancestral graph (PAG).}
    \label{fig:MSTA_TIA_CUT_graph}
\end{figure}
\par The second CUT is a broadband transimpedance amplifier called multi-stage stagger-tuned transimpedance amplifier (MSTA-TIA), taken from \cite{li3STIA}. The circuit schematic and its associated parameters are shown in Fig.~\ref{fig:MSTA_TIA_circuit}. Although the circuit contains resistive feedback from the third stage back to the first, the fundamental assumptions outlined in Section~\ref{subsec:Assumptions} remain satisfied. Moreover, the MOS load of the first stage ($M_4$) operates in the linear region, acting as a resistor, making it possible to view the first stage as a common-source stage with resistive load.  Thus, using the modeling framework of Section~\ref{sec:LDIM_of_Transistor_Amplifiers}, the LDIM of the MSTA-TIA can be obtained as
\begin{align}
    \begin{bmatrix}
        \hat{V}_1\\
        \hat{V}_2\\
        \hat{V}_3
    \end{bmatrix}=\begin{bmatrix}
        0 & 0 & \hat{\mathcal{H}}_{13}\\
        \hat{\mathcal{H}}_{21} & 0 & 0\\
        0 & \hat{\mathcal{H}}_{32} & 0
    \end{bmatrix}\begin{bmatrix}
        \hat{V}_1\\
        \hat{V}_2\\
        \hat{V}_3
    \end{bmatrix}+\begin{bmatrix}
        \hat{\varepsilon}_1\\
        \hat{\varepsilon}_2\\
        \hat{\varepsilon}_3
    \end{bmatrix},\label{eqn:MSTA_TIA_LDIM}
\end{align}
where $\hat{V}_i$ is the voltage at node $i$ in Fig.~\ref{fig:MSTA_TIA_circuit}.
\begin{figure}[t]
    \centering
    \includegraphics[scale=1, trim={0.1in 0.11in 0.1in 0.1in}, clip]{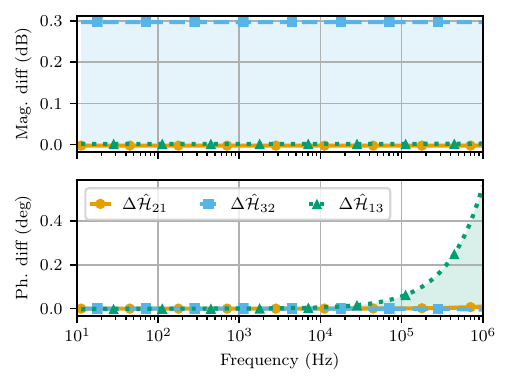}
    \caption{Error between frequency response of LDIM transfer function and AC simulation of the MSTA-TIA.}
    \label{fig:three_MSTA_TIA_LDIM_vs_AC_Diff_Combined}
\end{figure}
\par Comparison of the AC simulation response with frequency response obtained using the model of \eqref{eqn:MSTA_TIA_LDIM} validates the accuracy of the LDIM as shown in Fig.~\ref{fig:three_MSTA_TIA_LDIM_vs_AC_Diff_Combined}. Observe that the magnitude and phase errors remain within 0.3~dB and 1$^\circ$.
\subsection{Three-stage Transimpedance Amplifier}\label{subsec:CUT_three_STIA}
\begin{figure}[t]
\centering
    \subfloat[]{\includegraphics[trim={0in 0in 0in 0in}, clip]{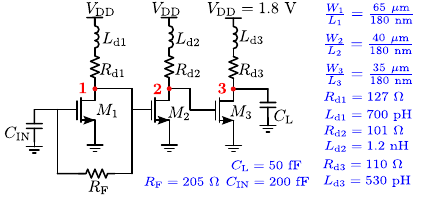}%
    \label{fig:three_STIA_circuit}}
    \hfill
    \subfloat[]{\includegraphics[trim={0in 0in 0in 0in}, clip]{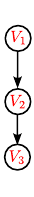}%
    \label{fig:three_STIA_generative_graph}}
    \hfill
    \subfloat[]{\includegraphics[trim={0in 0in 0in 0in}, clip]{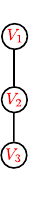}%
    \label{fig:three_STIA_essential_graph}}
    \caption{(a) S-TIA circuit, (b) generative graph, (c) essential graph}
\label{fig:three_STIA_CUT_graph_and_recons_err}
\end{figure}
\par Next, a circuit that violates the structural assumptions in Section~\ref{subsec:Assumptions} is considered. The three-stage transimpedance amplifier from \cite{li3STIA} which the authors refer to as S-TIA is given in Fig.~\ref{fig:three_STIA_circuit} with its associated parameters. Local resistive feedback in the first amplifier stage violates Assumption~\ref{assump:no_rlc_between_same_transistor_terminals}. However, the S-TIA circuit can still be considered as a special case in the modeling approach of Section~\ref{sec:LDIM_of_Transistor_Amplifiers} to model $V_2$ and $V_3$ using the presented modeling approach, but derive the expression for $V_1$ using small signal noise analysis and first principles, which leads to an LDIM of the form 
\begin{align}
    \begin{bmatrix}
        \hat{V}_1\\
        \hat{V}_2\\
        \hat{V}_3
    \end{bmatrix}=\begin{bmatrix}
        0 & 0 & 0\\
        \hat{\mathcal{H}}_{21} & 0 & 0\\
        0 & \hat{\mathcal{H}}_{32} & 0
    \end{bmatrix}\begin{bmatrix}
        \hat{V}_1\\
        \hat{V}_2\\
        \hat{V}_3
    \end{bmatrix}+\begin{bmatrix}
        \hat{\varepsilon}_1\\
        \hat{\varepsilon}_2\\
        \hat{\varepsilon}_3
    \end{bmatrix},\label{eqn:three_STIA_LDIM}
\end{align}
where $\hat{V}_i$ is the voltage at node $i$ in the S-TIA circuit shown in Fig.~\ref{fig:three_STIA_circuit}.
\begin{figure}[t]
    \centering
    \includegraphics[scale=1, trim={0.1in 0.1in 0.1in 0.08in}, clip]{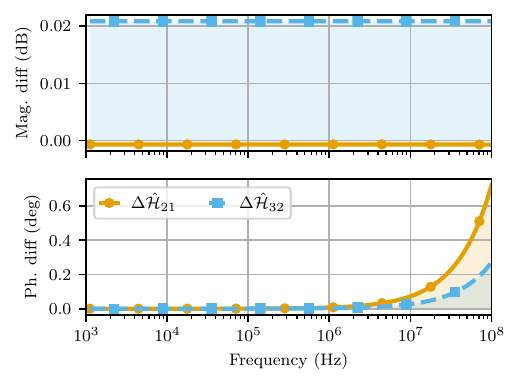}
    \caption{Error between frequency response of LDIM transfer function and AC simulation of the S-TIA.}
    \label{fig:three_STIA_LDIM_vs_AC_Diff_Combined}
\end{figure}
\par To validate the accuracy of the LDIM, we follow the comparison approach described for the eight stage amplifier; the comparison with the AC simulation results is shown in Fig.~\ref{fig:three_STIA_LDIM_vs_AC_Diff_Combined}.  Observe that the magnitude and phase errors remain within 0.025~dB and 1$^\circ$.
\subsection{Five-transistor OTA}\label{subsec:CUT_five_tran_OTA}
\begin{figure}[t]
\centering
    \subfloat[]{\includegraphics[trim={0in 0in 0in 0in}, clip]{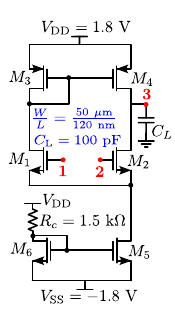}%
    \label{fig:five_tran_OTA_circuit}}
    \hfill
    \subfloat[]{\includegraphics[trim={0in 0in 0in 0in}, clip]{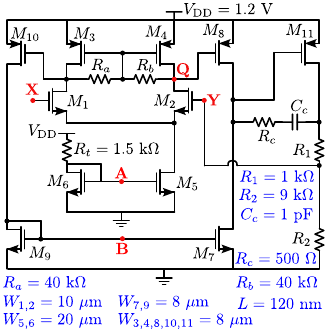}%
    \label{fig:LDO_Circuit}}
    \hfill
    \subfloat[]{\includegraphics[trim={0in 0in 0in 0in}, clip]{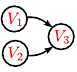}%
    \label{fig:five_tran_OTA_generative_graph}}
    \hfill
    \subfloat[]{\includegraphics[trim={0in 0in 0in 0in}, clip]{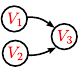}%
    \label{fig:five_tran_OTA_essential_graph}}
    \hfill
    \subfloat[]{\includegraphics[trim={0in 0in 0in 0in}, clip]{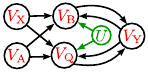}%
    \label{fig:LDO_GenerativeGraph}}
    \hfill
    \subfloat[]{\includegraphics[trim={0in 0in 0in 0in}, clip]{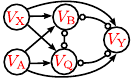}%
    \label{fig:LDO_PAG_like_structure}}
    \caption{(a) Five-transistor OTA circuit, (b) LDO circuit, (c) generative graph of five-transistor OTA, (d) essential graph of five-transistor OTA, (e) graphical representation of influence flow in LDO, (f) reconstructible PAG-like graph of LDO over observed nodes}\label{fig:five_tran_OTA_and_LDO_CUT_graph}
\end{figure}
\par
\begin{figure}[t]
    \centering
    \includegraphics[scale=1, trim={0.1in 0.1in 0.1in 0.08in}, clip]{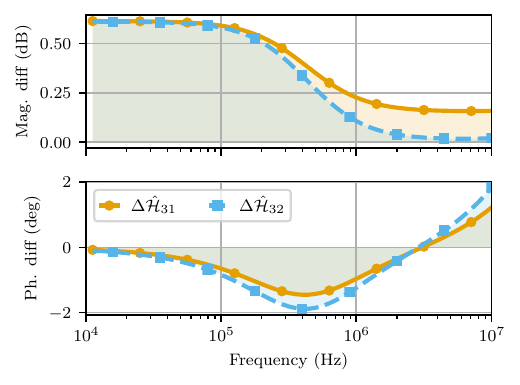}
    \caption{Error between frequency response of LDIM transfer function and AC simulation of the OTA.}
    \label{fig:five_tran_OTA_LDIM_vs_AC_Diff_Combined}
\end{figure}

 Next, we consider a five-transistor OTA as a CUT. The five-transistor OTA is widely used in many analog and digital systems \cite{razaviCMOSIC}. The circuit schematic of the OTA is shown in Fig.~\ref{fig:five_tran_OTA_circuit}. The OTA violates Assumption~\ref{assump:no_rlc_between_same_transistor_terminals}; the diode-connected transistors $M_3$ and $M_6$ each have the gate tied directly to the drain, a zero-impedance direct RLC path between the gate and drain of the same transistor. In addition, the source-coupled pair $M_1$ and $M_2$ carries signal at both drain and source, so neither transistor forms a CS or CD stage, and the circuit cannot be decomposed into the stages as described in Section~\ref{sec:LDIM_of_Transistor_Amplifiers}. The OTA therefore lies outside the class of circuits considered in Section~\ref{sec:LDIM_of_Transistor_Amplifiers}. However, using small signal model analysis it can still be modeled as an LDIM of the form
\begin{align}
    \begin{bmatrix}
        \hat{V}_1\\
        \hat{V}_2\\
        \hat{V}_3
    \end{bmatrix}=\begin{bmatrix}
        0 & 0 & 0\\
        0 & 0 & 0\\
        \hat{\mathcal{H}}_{31} & \hat{\mathcal{H}}_{32} & 0\\
    \end{bmatrix}\begin{bmatrix}
        \hat{V}_1\\
        \hat{V}_2\\
        \hat{V}_3
    \end{bmatrix}+\begin{bmatrix}
        \hat{\varepsilon}_1\\
        \hat{\varepsilon}_2\\
        \hat{\varepsilon}_3
    \end{bmatrix},\label{eqn:five_tran_OTA_LDIM}
\end{align}
where $\hat{V}_1,~\hat{V}_2,$ and $\hat{V}_3$ are the voltage at nodes $1,~2,$ and $3$ as highlighted in Fig.~\ref{fig:five_tran_OTA_circuit}. As shown in Fig.~\ref{fig:five_tran_OTA_LDIM_vs_AC_Diff_Combined}, the maximum magnitude and phase error between frequency responses of the mathematical transfer functions of the LDIM and the AC simulation are around 0.6~dB and 2$^\circ$, which demonstrates that the model derived using first order small signal approximation captures the individual transfer functions with high accuracy.
\subsection{Double Differential EMG Measurement Circuit}\label{subsec:CUT_DDEMG_measurement}
\begin{figure}[!t]
\centering
\begin{minipage}[c]{0.50\linewidth}
  \centering
  \subfloat[]{%
    \includegraphics[scale=0.97,trim={0in 0in 0in 0in},clip]{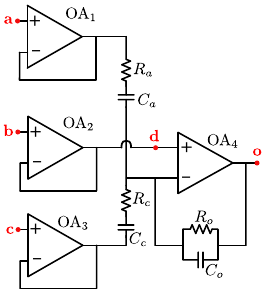}%
    \label{fig:bioPot_sens_macro_diaagram}}
\end{minipage}\hfill
\begin{minipage}[c]{0.5\linewidth}
  \centering
  \subfloat[]{%
    \includegraphics[scale=1,trim={0in 0in 0in 0in},clip]{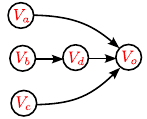}%
    \label{fig:bioPot_sens_generative_graph}}\\[2ex]
  \subfloat[]{%
    \includegraphics[scale=1,trim={0in 0in 0in 0in},clip]{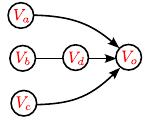}%
    \label{fig:bioPot_sens_essential_graph}}
\end{minipage}
\caption{(a) Double differential EMG measurement circuit, (b) generative graph of DDEMG, (c) essential graph of DDEMG.}
\label{fig:bioPot_sens_CUT_graph}
\end{figure}
\par
\begin{figure}[t]
\centering
    \includegraphics[scale=0.98, trim={0in 0in 0in 0in}, clip]{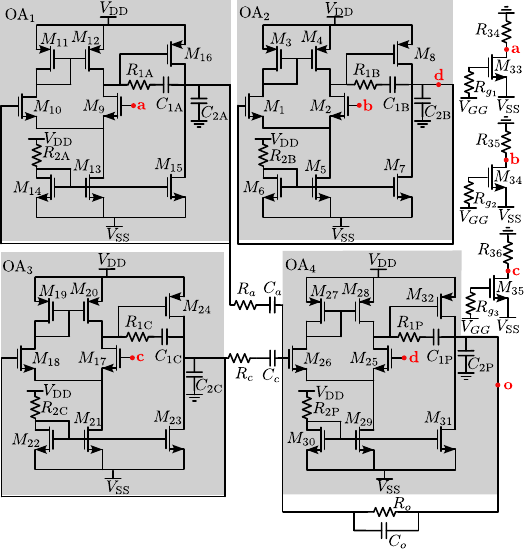}
    \caption{Transistor level implementation schematic of the DDEMG Circuit.} \label{fig:bioPot_sens_cmos_diaagram}
\end{figure}

 Here, we consider another larger and practically relevant circuit used for surface electromyography measurements \cite{guerrero_diff_emg}. The circuit named as the double differential EMG (DDEMG) measurement circuit is shown in Fig. \ref{fig:bioPot_sens_macro_diaagram}. The transistor level schematic of the implemented circuit used for the demonstrations in this article is shown in Fig. \ref{fig:bioPot_sens_cmos_diaagram}. The device sizes and circuit component values are given in Table \ref{Table:SUPP_DDEMG_circuit_params}.
\par
\begin{figure}
    \centering
    \includegraphics[scale=1, trim={0.1in 0.1in 0.1in 0.08in}, clip]{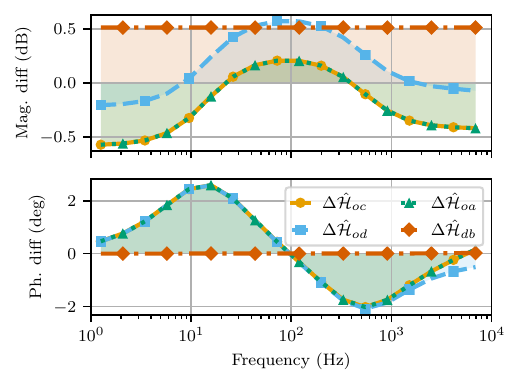}
    \caption{Error between frequency response of LDIM transfer function and AC simulation of the DDEMG.}
    \label{fig:diffEMG_LDIM_vs_AC_Diff_Combined}
\end{figure}

  Like the OTA, the DDEMG also violates Assumption~\ref{assump:no_rlc_between_same_transistor_terminals} since it has direct connections between drain and gate of the diode connected transistors (see Fig.~\ref{fig:bioPot_sens_cmos_diaagram}). Therefore, the DDEMG lies outside the class of circuits considered in Section~\ref{sec:LDIM_of_Transistor_Amplifiers}; nonetheless, small-signal analysis yields an LDIM of the form
\begin{align}
    \hat{V}(\omega)=\hat{\mathcal{H}}(\omega)\hat{V}(\omega)+\hat{\varepsilon}(\omega),\label{eqn:DDEMG_LDIM}
\end{align}
where $\hat{V}(\omega) := [\hat{V}_\mathrm{a}~\hat{V}_\mathrm{b}~\hat{V}_\mathrm{c}~\hat{V}_\mathrm{d}~\hat{V}_\mathrm{o}]^\top$ is the vector of voltages at the nodes $a,~b,~c,~d$ and $o$ shown in Fig.~\ref{fig:bioPot_sens_cmos_diaagram}, $\hat{\mathcal{H}}(\omega)$ is a transfer matrix of the form
\begin{align}
    \hat{\mathcal{H}}(\omega) := \begin{bmatrix}
        0 & 0 & 0 & 0 & 0 \\
        0 & 0 & 0 & 0 & 0 \\
        0 & 0 & 0 & 0 & 0 \\
        0 & \hat{\mathcal{H}}_\mathrm{db} & 0 & 0 & 0 \\
        \hat{\mathcal{H}}_\mathrm{oa} & 0 & \hat{\mathcal{H}}_\mathrm{oc} & \hat{\mathcal{H}}_\mathrm{od} & 0
    \end{bmatrix},\nonumber
\end{align}
and $\hat{\varepsilon}(\omega) := [\hat{\varepsilon}_\mathrm{a}~\hat{\varepsilon}_\mathrm{b}~\hat{\varepsilon}_\mathrm{c}~\hat{\varepsilon}_\mathrm{d}~\hat{\varepsilon}_\mathrm{o}]^\top$ is the vector of unmeasured noise. To validate the modeling accuracy we follow the frequency response comparison approach described earlier for the eight stage amplifier. The error plots of the frequency response of LDIM transfer functions and AC simulation shown in Fig.~\ref{fig:diffEMG_LDIM_vs_AC_Diff_Combined} validate the accuracy of the models. The maximum magnitude error is approximately $\pm0.5$~dB and maximum phase error is within $\pm3^\circ$.
\subsection{LDO Regulator: A Corner Case}\label{subsec:CUT_LDO_regulator}
\par The circuits considered so far satisfy, or gently relax, the structural assumptions of Section~\ref{sec:LDIM_of_Transistor_Amplifiers}. We now deliberately consider a circuit that stresses those assumptions, in order to delineate the operating regime of the proposed framework. To this end, we study a low-dropout (LDO) regulator \cite{razavi_LDO}, whose schematic is shown in Fig.~\ref{fig:LDO_Circuit}. The LDO does not belong to the class of amplifiers considered in Section~\ref{sec:LDIM_of_Transistor_Amplifiers}; nonetheless, small-signal analysis of the circuit yields an influence flow model of the form
\begin{align}
    \hat{V}(\omega)=\hat{\mathcal{H}}(\omega)\hat{V}(\omega)+\hat{\varepsilon}(\omega),\label{eqn:LDO_influence_flow_model}
\end{align}
where $\hat{V}(\omega) := [\hat{V}_\mathrm{X}~\hat{V}_\mathrm{A}~\hat{V}_\mathrm{B}~\hat{V}_\mathrm{Q}~\hat{V}_\mathrm{Y}~\hat{U}^\top]^\top$ with $\hat{V}_\mathrm{X},~\hat{V}_\mathrm{A},~\hat{V}_\mathrm{B},~\hat{V}_\mathrm{Q},~\hat{V}_\mathrm{Y}$ being the voltage at nodes $X,~A,~B,~Q,~Y$ of the circuit shown in Fig.~\ref{fig:LDO_Circuit}, $\hat{U}:=[\hat{i}_{w_1}~\hat{i}_{f_1}~\cdots~\hat{i}_{w_5}~\hat{i}_{f_5}]^\top$ is a vector of device noise, $\hat{\mathcal{H}}(\omega)$ is a block transfer matrix of the form
\begin{align}
    \hat{\mathcal{H}}(\omega) := \begin{bmatrix}
        0 & 0 & 0 & 0 & 0 & 0 \\
        0 & 0 & 0 & 0 & 0 & 0 \\
        \hat{\mathcal{H}}_\mathrm{BX} & \hat{\mathcal{H}}_\mathrm{BA} & 0 & 0 & \hat{\mathcal{H}}_\mathrm{BY} & \hat{\mathcal{H}}_\mathrm{BU} \\
        \hat{\mathcal{H}}_\mathrm{QX} & \hat{\mathcal{H}}_\mathrm{QA} & 0 & 0 & \hat{\mathcal{H}}_\mathrm{QY} & \hat{\mathcal{H}}_\mathrm{QU} \\
        0 & 0 & \hat{\mathcal{H}}_\mathrm{YB} & \hat{\mathcal{H}}_\mathrm{YQ} & 0 & 0 \\
        0 & 0 & 0 & 0 & 0 & 0
    \end{bmatrix},\nonumber
\end{align}
and $\hat{\varepsilon}(\omega) := [\hat{\varepsilon}_\mathrm{X}~\hat{\varepsilon}_\mathrm{A}~\hat{\varepsilon}_\mathrm{B}~0~\hat{\varepsilon}_\mathrm{Y}~\hat{\varepsilon}_\mathrm{U}^\top]^\top$ is the vector of unmeasured noise, partitioned conformally with $\hat{V}(\omega)$.

\par The model of LDO in \eqref{eqn:LDO_influence_flow_model} departs from the base assumptions of Section~\ref{sec:LDIM_of_Transistor_Amplifiers} in three distinct ways, each of which stresses a different part of the reconstruction theory. First, the subvector $\hat{U}$ comprises device noise terms that act as \emph{unmeasured} nodes, which means that the network contains latent variables. Second, the influence structure contains directed \emph{cycles}, placing it outside the class for which acyclic reconstruction guarantees apply. Third, one of the nodes has \emph{zero exogenous excitation}, meaning it is not independently driven. Constraint-based reconstruction under such combination of latent confounding and cyclicity is, in general, an open problem; the recoverable object is not the full generative graph but a partial ancestral graph like structure over the observed nodes.

\par
\begin{figure}
    \centering
    \includegraphics[scale=1, trim={0.1in 0.1in 0.1in 0.08in}, clip]{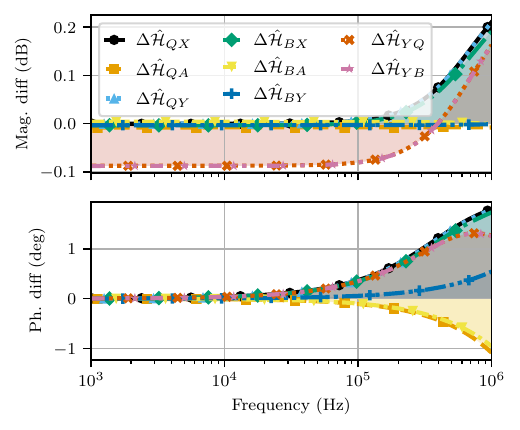}
    \caption{Error between frequency response of influence flow model transfer function and AC simulation of the LDO.}
    \label{fig:LDO_LDIM_vs_AC_Diff_Combined}
\end{figure}

 Crucially, the capabilities of the proposed framework degrade gracefully rather than fail at this boundary. The modeling of the transfer functions remains accurate. Fig.~\ref{fig:LDO_LDIM_vs_AC_Diff_Combined} shows that the frequency responses of the measurable set of transfer functions match the AC simulation to within 0.2~dB and 2$^\circ$, validating the model despite the latent, cyclic structure. Reconstruction likewise yields useful, if partial, information: a PAG like representation over the observed nodes remains recoverable, capturing the connectivity that the observational data can support as shown in the next section. The LDO therefore marks a corner of the operating regime where the reconstruction and estimation theory currently lags the modeling method, the transfer characteristics are still valid with high fidelity, and a meaningful partial structure is still obtained, even though full structural identifiability is unattainable from observational data alone. Extending constraint-based reconstruction to the regime of simultaneous latent confounding and feedback is a direction of ongoing work.

\section{Reconstruction of Influence Flow Structure from Measurement}\label{sec:network_reconstruction}
\begin{figure}[t]
\centering
    \subfloat[]{\includegraphics[scale=0.95,trim={0.07in 0.07in 0.1in 0.07in}, clip]{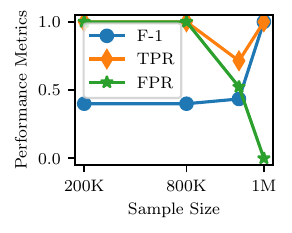}%
    \label{fig:eight_stage_stagger_recons_error}}
    \hfill
    \subfloat[]{\includegraphics[scale=0.95,trim={0.07in 0.07in 0.09in 0.07in}, clip]{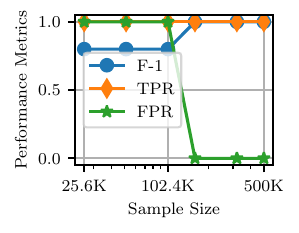}%
    \label{fig:three_STIA_recons_error}}
    \hfill
    \subfloat[]{\includegraphics[scale=0.95,trim={0.07in 0.07in 0.09in 0.07in}, clip]{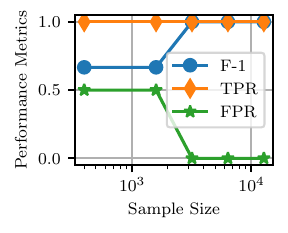}%
    \label{fig:five_tran_OTA_recons_error}}
    \hfill
    \subfloat[]{\includegraphics[scale=0.95,trim={0.07in 0.07in 0.04in 0.07in}, clip]{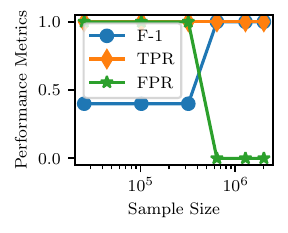}%
    \label{fig:diffEMG_recons_error}}
    \caption{Essential graph reconstruction metrics: (a) eight-stage amplifier, (b) S-TIA, (c) five-transistor OTA, and (d) DDEMG.}
\label{fig:essential_graph_reconstruction_results}
\end{figure}
\par In this section, we discuss reconstruction of the underlying influence flow structure of the LDIM of circuits using the methods described in Section~\ref{subsec:net_recons_algorithmic}. As described in Section~\ref{subsec:FLTdiag_algorithmic} and demonstrated in later sections, the reconstruction of the network structure from measurement data helps to diagnose faults without performing additional experiments on the circuit.

\par To generate the time-series datasets for the CUTs, we performed transient noise simulations in Cadence Spectre, enabling noise for all circuit components. Note that unlike Section~\ref{sec:LDIM_of_Transistor_Amplifiers} where we neglect the noise of the passive components to simplify the analysis, we consider all devices including the passive components to be noisy in the simulations. The voltage time-series collected from each simulation were then individually fed into the reconstruction algorithms. Fig.~\ref{fig:essential_graph_reconstruction_results} shows the accuracy metrics of the graph reconstructions for the different CUTs at different sizes of the datasets. We report the following metrics: True Positive Rate $TPR= \frac{TP}{TP+FN}$, False Positive Rate $FPR= \frac{FP}{FP+TN}$, and F-1 score $F_1 =\frac{2TP}{2TP+FP+FN}$, where $TP,~FP,~TN,\mbox{ and}~FN$ stand for $True~Positive,~False~Positive,~True~Negative$, and $False~Negative$ respectively. For circuits with acyclic generative graph, namely eight-stage amplifier, S-TIA, OTA, and DDEMG the true essential graph is shown in Fig.~\ref{fig:eight_stage_stagger_essential_graph}, Fig.~\ref{fig:three_STIA_essential_graph}, Fig.~\ref{fig:five_tran_OTA_essential_graph}, and Fig.~\ref{fig:bioPot_sens_essential_graph}, respectively. To reconstruct the essential graphs, we use Algorithm~\ref{alg:PC_Pseudocode}. The reconstruction accuracy metrics for them, shown in Fig.~\ref{fig:eight_stage_stagger_recons_error} -- \ref{fig:diffEMG_recons_error}, are calculated based on the true and estimated adjacency matrices of the respective essential graphs. As observed, given a sufficient sample count, the graph reconstructions achieve perfect accuracy. 
\begin{figure*}
\centering
    \subfloat[]{\includegraphics[scale=1,trim={0.07in 0.07in 0.1in 0.07in}, clip]{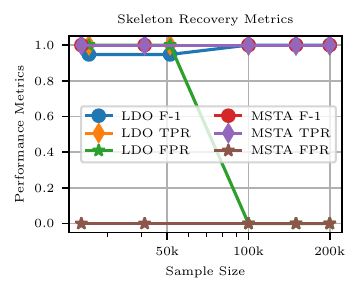}%
    \label{fig:combined_skel_recons_error}}
    \hfill
    \subfloat[]{\includegraphics[scale=1,trim={0.07in 0.07in 0.09in 0.07in}, clip]{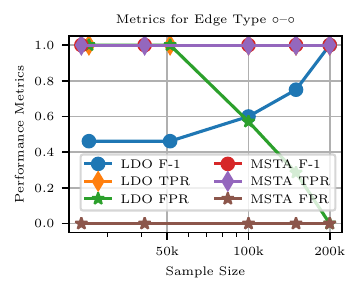}%
    \label{fig:combined_edgpt_recons_error_circle_circle}}
    \hfill
    \subfloat[]{\includegraphics[scale=1,trim={0.07in 0.07in 0.09in 0.07in}, clip]{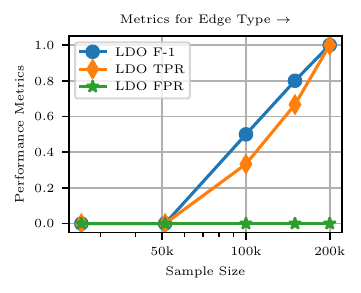}%
    \label{fig:combined_edgpt_recons_error_arrow_fwd}}
    \caption{Network reconstruction metrics for MSTA-TIA and LDO: (a) skeleton reconstruction metrics, (b) reconstruction metric for edge type $\circ\mbox{--}\circ$, and (c) reconstruction metric for edge type $\rightarrow$.}
\label{fig:PAG_reconstruction_results}
\end{figure*}
\par Similarly, we applied the CCD algorithm to reconstruct the PAG of the MSTA-TIA circuit, shown in Fig.~\ref{fig:MSTA_TIA_PAG}. The PAG skeleton reconstruction metrics and the edge-type reconstruction metrics at different sample sizes are shown in Fig.~\ref{fig:combined_skel_recons_error}--\ref{fig:combined_edgpt_recons_error_circle_circle}. The CCD algorithm recovers the correct PAG at all considered sample counts. The generative structure is a single directed loop in which every pair of nodes is adjacent. Recovering its PAG therefore reduces to correctly reconstructing the skeleton, which the CCD algorithm achieves at all considered sample sizes.
\par Note that the graphical representation of the influence model of the LDO contains unmeasured confounders along with cycles (see Fig.~\ref{fig:LDO_GenerativeGraph}), which makes the reconstruction challenging. However, given an accurate conditional independence test, the CCD algorithm can reconstruct a PAG-like structure for the circuit, as shown in Fig.~\ref{fig:LDO_PAG_like_structure}, over the measured voltages $\hat{V}_\mathrm{X}$, $\hat{V}_\mathrm{A}$, $\hat{V}_\mathrm{B}$, $\hat{V}_\mathrm{Q}$, and $\hat{V}_\mathrm{Y}$. To test the reconstruction, we collected voltage time-series data from a transient noise simulation of the circuit in Cadence Spectre and used the Wiener-filter-based conditional independence test. The skeleton reconstruction metrics and the edge-type reconstruction metrics at different sample sizes are shown in Fig.~\ref{fig:PAG_reconstruction_results}. The algorithm recovered the PAG-like structure exactly at a large enough sample size.

\par In addition to the above results, Section~\ref{subsec:recons_robustness_threshold} of the supplementary material tests the reconstruction of the DDEMG influence flow structure under added measurement noise, which provides practical insight into the effects of SNR on the reconstruction accuracy.

\section{Non-Invasive System Identification}\label{sec:non_invasive_sysID}
\begin{figure}
\centering
    \subfloat[]{\includegraphics[trim={0.07in 0.07in 0.1in 0.07in}, clip]{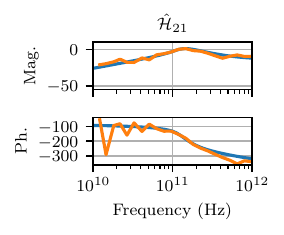}%
    \label{fig:eight_stag_amp_Est_vs_AC_H_21}}
    \hfill
    \subfloat[]{\includegraphics[trim={0.07in 0.07in 0.09in 0.07in}, clip]{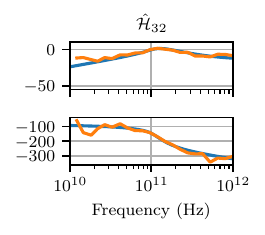}%
    \label{fig:eight_stag_amp_Est_vs_AC_H_32}}
    \hfill
    \subfloat[]{\includegraphics[trim={0.07in 0.07in 0.09in 0.07in}, clip]{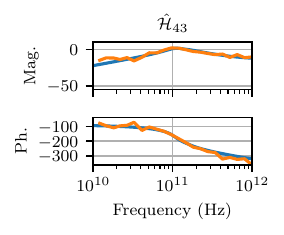}%
    \label{fig:eight_stag_amp_Est_vs_AC_H_43}}
    \hfill
    \subfloat[]{\includegraphics[trim={0.07in 0.07in 0.09in 0.07in}, clip]{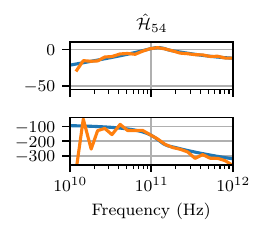}%
    \label{fig:eight_stag_amp_Est_vs_AC_H_54}}
    \hfill
    \subfloat[]{\includegraphics[trim={0.07in 0.07in 0.09in 0.07in}, clip]{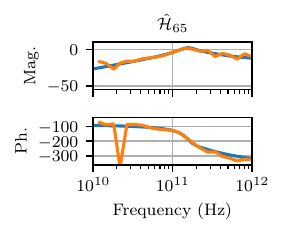}%
    \label{fig:eight_stag_amp_Est_vs_AC_H_65}}
    \hfill
    \subfloat[]{\includegraphics[trim={0.07in 0.07in 0.09in 0.07in}, clip]{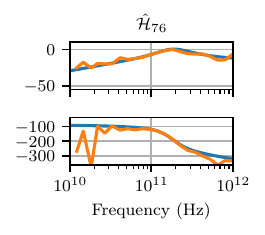}%
    \label{fig:eight_stag_amp_Est_vs_AC_H_76}}
    \hfill
    \subfloat[]{\includegraphics[trim={0.07in 0.07in 0.09in 0.07in}, clip]{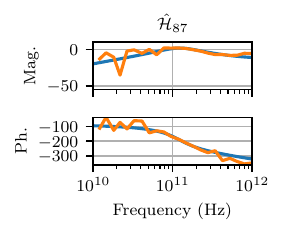}%
    \label{fig:eight_stag_amp_Est_vs_AC_H_87}}
    \hfill
    \subfloat[]{\includegraphics[trim={0.11in 0.07in 0.0in 0.08in}, clip]{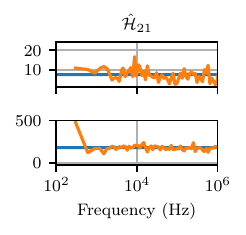}%
    \label{fig:three_MSTA_TIA_Est_vs_AC_H_21}}
    \hfill
    \subfloat[]{\includegraphics[trim={0.07in 0.07in 0.09in 0.08in}, clip]{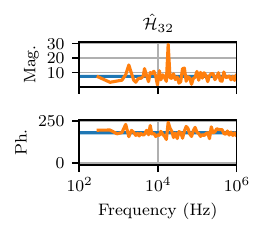}%
    \label{fig:three_MSTA_TIA_Est_vs_AC_H_32}}
    \hfill
    \subfloat[]{\includegraphics[trim={0.07in 0.07in 0.09in 0.08in}, clip]{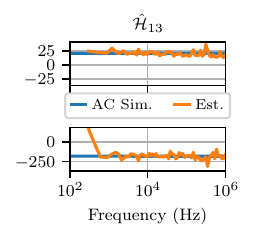}%
    \label{fig:three_MSTA_TIA_Est_vs_AC_H_13}}
    \caption{Comparison of estimated frequency response  from measurement data with AC simulation results of: (a)--(g) eight-stage amplifier, (h)--(j) MSTA-TIA circuit. Here magnitudes are in dB and phases are in degrees.}
\label{fig:eight_stag_amp_Est_vs_AC}
\end{figure}
\par In this section, we demonstrate the estimation of modular transfer functions within a circuit using the non-invasive methods presented in Section~\ref{subsec:sysID_algorithmic}. We demonstrate accurate estimation of various transfer functions from time-series voltage measurements in the CUTs. Similar to the reconstruction examples, we collected the time-series voltage measurements from transient noise simulations of the CUTs in Cadence Spectre to demonstrate the system identification.
\subsection{Estimation of Transfer Functions in CUTs}\label{subsec:estimation_demonstration}
\par We start with the eight-stage amplifier of Fig.~\ref{fig:eight_stage_stagger_circuit} with generative graph shown in Fig.~\ref{fig:eight_stage_stagger_generative_graph}. Because the generative graph in this case is a chain network, the transfer function of each stage can be estimated from the power spectral densities using \eqref{eqn:PSD_based_tf_estimate}. Comparison of the estimated frequency response with the AC simulation results of the circuit is shown in Fig.~\ref{fig:eight_stag_amp_Est_vs_AC_H_21}--\ref{fig:eight_stag_amp_Est_vs_AC_H_87}. The average trend of the estimated response fits the AC simulation results well, thus verifying the efficacy of the estimation approach.

\par The generative graph of the MSTA-TIA circuit of Fig.~\ref{fig:MSTA_TIA_circuit} is a cyclic graph as shown in Fig.~\ref{fig:MSTA_TIA_generative_graph}. Therefore, in this case, a simple power spectral density-based method results in an inaccurate estimate of transfer function. The revolving-door criterion provides an effective way to estimate transfer functions in such a network based on estimated multi-variate Wiener filter coefficients. We use the revolving-door criterion outlined in Section~\ref{subsec:sysID_algorithmic} to estimate the frequency responses as shown in Fig.~\ref{fig:three_MSTA_TIA_Est_vs_AC_H_21}--\ref{fig:three_MSTA_TIA_Est_vs_AC_H_13}. The comparison shows that the average of the estimated response fits the AC simulation response accurately.
\begin{figure}[t]
\centering
    \subfloat[]{\includegraphics[scale=0.98, trim={0.07in 0.07in 0.1in 0.07in}, clip]{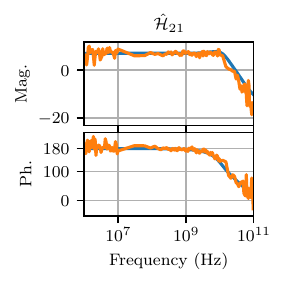}%
    \label{fig:three_STIA_Est_vs_AC_H_21}}
    \hfill
    \subfloat[]{\includegraphics[scale=0.98, trim={0.07in 0.07in 0.1in 0.07in}, clip]{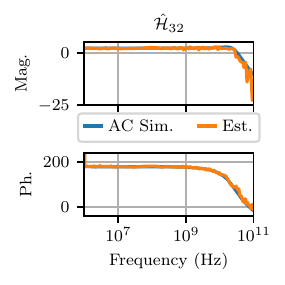}%
    \label{fig:three_STIA_Est_vs_AC_H_32}}
    \caption{Comparison of estimated frequency response  from measurement data with that obtained from AC simulation of the S-TIA. Here magnitudes are in dB and phases are in degrees.}
\label{fig:three_STIA_Est_vs_AC}
\end{figure}
\par
\begin{figure}[t]
\centering
    \subfloat[]{\includegraphics[scale=0.98, trim={0.07in 0.07in 0.1in 0.09in}, clip]{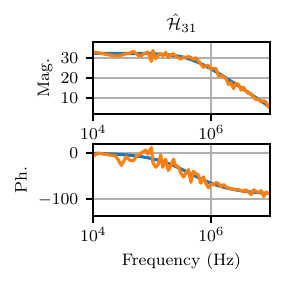}%
    \label{fig:five_tran_OTA_Est_vs_AC_H_31}}
    \hfill
    \subfloat[]{\includegraphics[scale=0.98, trim={0.07in 0.07in 0.09in 0.09in}, clip]{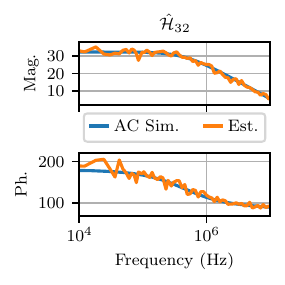}%
    \label{fig:five_tran_OTA_Est_vs_AC_H_32}}
    \caption{Comparison of estimated frequency response  from measurement data with that obtained from AC simulation of the five-transistor OTA. Here magnitudes are in dB and phases are in degrees.}
\label{fig:five_tran_OTA_Est_vs_AC}
\end{figure}

\begin{figure}[t]
\centering
    \subfloat[]{\includegraphics[scale=0.98, trim={0.07in 0.07in 0.1in 0.09in}, clip]{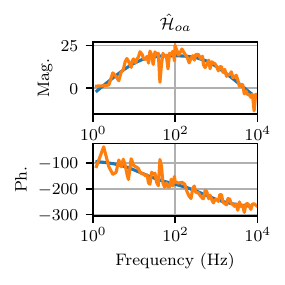}%
    \label{fig:diffEMG_Est_vs_AC_H_oa}}
    \hfill
    \subfloat[]{\includegraphics[scale=0.98, trim={0.07in 0.07in 0.09in 0.09in}, clip]{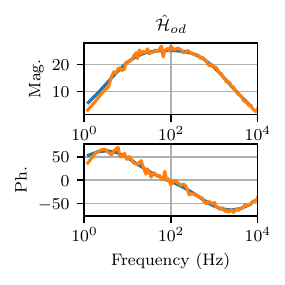}%
    \label{fig:diffEMG_Est_vs_AC_H_od}}
    \hfill
    \subfloat[]{\includegraphics[scale=0.98, trim={0.07in 0.07in 0.09in 0.09in}, clip]{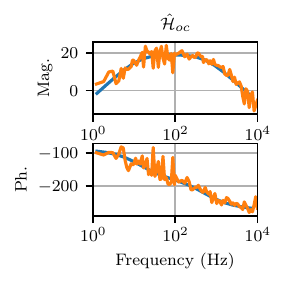}%
    \label{fig:diffEMG_Est_vs_AC_H_oc}}
    \hfill
    \subfloat[]{\includegraphics[scale=0.98, trim={0.07in 0.07in 0.09in 0.09in}, clip]{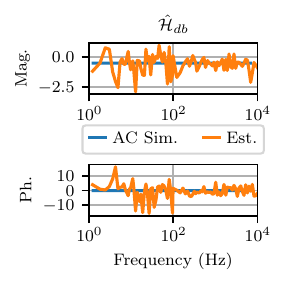}%
    \label{fig:diffEMG_Est_vs_AC_H_db}}
    \caption{Comparison of estimated frequency response  from measurement data with that obtained from AC simulation of the DDEMG. Here magnitudes are in dB and phases are in degrees.}
\label{fig:diffEMG_Est_vs_AC}
\end{figure}

 The PSD and CPSD-based estimate of the frequency responses for the transfer functions of the S-TIA, five-transistor OTA, and DDEMG are shown in Fig.~\ref{fig:three_STIA_Est_vs_AC}, Fig.~\ref{fig:five_tran_OTA_Est_vs_AC}, and Fig.~\ref{fig:diffEMG_Est_vs_AC} respectively. The average trend of the estimated response fits the AC simulation response well in all three cases. 

\par For the eight-stage amplifier and the S-TIA, the identification band extends beyond the band over which Section~\ref{sec:circuits_under_study_and_LDIM_validation} validates the LDIM transfer functions, into frequencies where device parasitics are no longer negligible. The estimates continue to track the AC simulation in this range, because the proposed approach recovers the actual response of the circuit, not that of the parasitic-free model; the agreement also indicates that reverse coupling through the parasitic capacitances remains weak across the band shown. For the eight-stage amplifier, the band begins at $10^{10}$~Hz because the gain of the stage transfer functions becomes too small at lower frequencies, beneath the resolution of the transient-noise simulation.
\par In addition to the above results, Section~\ref{subsec:estimation_robustness_to-noise} of the supplementary material reports how the estimation error on the DDEMG varies with sample count and SNR: the error variance decreases as the sample count grows and stays nearly constant for SNR between $15$ and $30$~dB, whereas both the variance and the bias grow at lower SNR.
\subsection{Importance of LDIM for Non-Invasive System Identification}\label{subsec:LDIM_importance_for_sysID}
\par
\begin{figure}[t]
\centering
    \includegraphics[scale=0.98, trim={0.07in 0.07in 0.1in 0.07in}, clip]{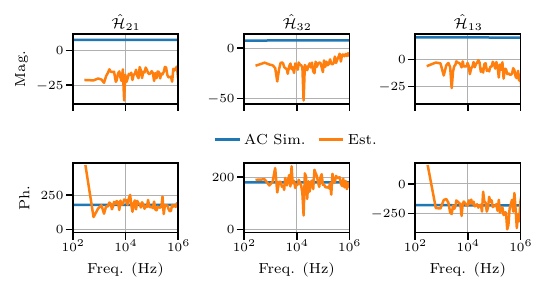}%
    \caption{Example showing inaccurate estimation of frequency response for transfer functions in the MSTA-TIA without using the revolving-door criterion. This shows the importance of LDIM and its graphical representation for identification.}
\label{fig:three_MSTA_TIA_Est_vs_AC_no_rev_door_all_combined}
\end{figure}

 As described in Section~\ref{subsec:sysID_algorithmic} the intrinsic excitation provided by the device noise of the LDIM enables system identification without external signal injection. In addition, the LDIM interpretation enables various graph-based estimation tools, such as the revolving-door criterion, that prove effective in identifying system parameters in scenarios where traditional methods fail. To further validate, we demonstrate a result for the MSTA-TIA. Earlier we showed the accurate estimation of the transfer functions using the revolving-door criterion. However, if one disregards the conditions provided by the revolving-door criterion and instead tries to estimate the transfer functions directly from the power spectral densities, i.e., using \eqref{eqn:PSD_based_tf_estimate}, the resulting estimates come out to be inaccurate as shown in Fig.~\ref{fig:three_MSTA_TIA_Est_vs_AC_no_rev_door_all_combined}.

\section{Fault Diagnosis using Influence Flow Model}\label{sec:fault_diagnosis}
\par The network reconstruction and transfer function estimation techniques have significant utility across various applications, most notably fault diagnosis. In this section, we demonstrate how the identification and estimation tools can be applied to localize and estimate faulty parameters. Because the reconstructed networks capture the connectivity of the circuits, they are particularly effective for isolating hard faults. Conversely, because the estimated transfer functions are determined by the underlying component values, they provide a robust mechanism for localizing and quantifying soft-faults. Through a series of case studies, we subsequently validate this purely observational approach to fault diagnosis, which requires no supplementary physical experiments on the circuits.   
\subsection{Hard Fault Diagnosis}\label{subsec:hard_fault_diagnosis}
\begin{figure}[t]
\centering
    \subfloat[]{\includegraphics[scale=0.98, trim={0.0in 0.0in 0.0in 0.0in}, clip]{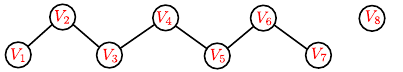}%
    \label{fig:eight_stage_stagger_rfEssentialGraph_open_ckt_flt}}
    \hfill
    \subfloat[]{\includegraphics[scale=0.98, trim={0.0in 0.0in 0.0in 0.0in}, clip]{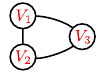}%
    \label{fig:fiveTranOTAEssentialGraph_short_ckt_flt}}
    \caption{Reconstructed graphs using the voltage data from faulty circuits for (a) open-circuit fault between stage $7$ and $8$ in the eight-stage amplifier, (b) short-circuit fault between node $1$ and $2$ in the five-transistor OTA.}
\label{fig:hard_faulr_diag_graphs}
\end{figure}
\par To validate the reconstruction-based hard fault diagnosis method, we use the eight-stage amplifier circuit of Fig.~\ref{fig:eight_stage_stagger_circuit} and the five-transistor OTA of Fig.~\ref{fig:five_tran_OTA_circuit}. We simulated open-circuit fault in the eight-stage amplifier circuit by disconnecting the capacitor $C_{DC}$ between stages $7$ and $8$. Similarly, we emulated a short-circuit fault by connecting nodes $1$ and $2$ of the OTA together. Data collected from the faulty circuit simulations were used in the PC algorithm for reconstruction. The reconstructed graphs are shown in Fig.~\ref{fig:hard_faulr_diag_graphs}. It can be observed that the connection between vertices $V_7$ and $V_8$ is broken in Fig.~\ref{fig:eight_stage_stagger_rfEssentialGraph_open_ckt_flt}, indicating that there is an open-circuit fault between their corresponding circuit nodes. Similarly, Fig.~\ref{fig:fiveTranOTAEssentialGraph_short_ckt_flt} shows an additional connection between vertices $V_1$ and $V_2$, indicating there is a short between them.
\subsection{Soft-Fault Diagnosis}\label{subsec:soft_fault_diagnosis}
\par
\begin{figure}[t]
\centering
    \subfloat[]{\includegraphics[scale=0.95,trim={0.05in 0.0in 0.05in 0.0in}, clip]{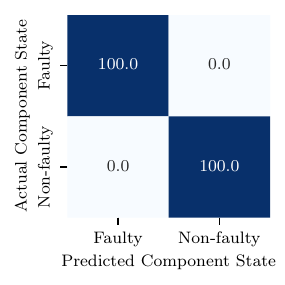}%
    \label{fig:bio_pot_sensor_fault_diag_confusion_matrix}}
    \hfill
    \subfloat[]{\includegraphics[scale=0.95,trim={0.05in 0.0in 0.05in 0.0in}, clip]{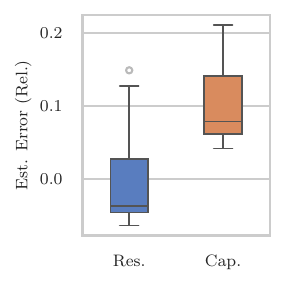}%
    \label{fig:bio_pot_sensor_fault_diag_estimation_error_boxplot}}
    \caption{Fault diagnosis results on the DDEMG circuit: (a) confusion matrix of faulty component localization, (b) estimation error $\left(=\frac{\mbox{estimated value} - \mbox{true value}}{\mbox{true value}}\right)$ statistics by element type.}
\label{fig:bio_pot_sensor_fault_diag_plots}
\end{figure}

 In this section, we evaluate the proposed non-invasive system identification based fault diagnosis method outlined in the Algorithm~\ref{alg:soft_fault_diagnosis} to localize and quantify soft-faults. We perform case studies on the DDEMG circuit to demonstrate the efficacy of the proposed method. A total of $60$ single element fault scenarios were generated across different circuit elements, where values of the faulty components vary in the range $\pm70\%$ of their nominal values. Note that we do not consider the individual op-amp gains in this study, because the negative feedback at each amplifier renders the transfer functions largely insensitive to gain drift, making gain-fault detection ill-posed. For each fault scenario, we performed transient-noise simulation in Cadence Spectre and collected the voltage time-series data, which were then used by Algorithm~\ref{alg:soft_fault_diagnosis}. Fig.~\ref{fig:bio_pot_sensor_fault_diag_confusion_matrix} summarizes the localization performance as a confusion matrix, in which each of the $60$ scenarios contributes one faulty/non-faulty decision per circuit component, and the entries are aggregated over all scenarios and normalized by actual class. The algorithm identifies the faulty component in all $60$ scenarios and, since it returns a single component per scenario, never flags a non-faulty component. The estimation error for the identified faulty components is shown separately for resistive and capacitive elements in Fig.~\ref{fig:bio_pot_sensor_fault_diag_estimation_error_boxplot}. Of the $60$ cases, $55$ ($\approx92\%$) yield an estimate within $\pm15\%$ relative error of the true faulty value and $44$ ($\approx73\%$) yield an estimate within $\pm10\%$. A case-by-case summary of the fault diagnosis results is provided in Section~\ref{sec:SUPP_fault_lib_DDEMG} of the supplementary material.
\par The fault diagnosis algorithm draws on the LDIM in two distinct ways. First, the graph of the LDIM identifies the individual transfer functions to examine, and their analytical expressions provide the parametric models and the parameter sets over which the search runs. Second, the intrinsic-noise-based estimation enabled by the LDIM interpretation allows candidate fault parameters to be tested against measurements from the faulty circuit without any injected stimulus. These two properties, combined with the absence of any fault library or pre-simulated database, distinguish the proposed method from existing approaches. To the best of the authors' knowledge, no algorithm in the current literature exhibits this combination of characteristics. Table~\ref{Table:comparison_of_fault_diag_algs} compares the proposed algorithm against representative methods from the recent literature.

\begin{table*}
    \caption{Comparison of Soft Fault Diagnosis Approaches}
    \label{Table:comparison_of_fault_diag_algs}
    \centering
    \begin{tabular}{l c c c c p{3.4cm}}
        \toprule
        \textbf{Approach} & \textbf{Fault Dict. /} & \textbf{External} & \textbf{Soft-Fault} & \textbf{Param.} & \textbf{Comments}\\
         & \textbf{Training Set} & \textbf{Stimulus} & \textbf{Localization} & \textbf{Estimation} & \\
        \midrule
        Learning-based classifiers \cite{huang_FAULT_bit, jia_FAULT_NPI, zhou_FAULT_contrastive, gao_FAULT_SVM, gao_FAULT_autoencoder} & Required & Required & Yes & No & Classification into predefined fault categories\\
        GA-based simulation-after-test \cite{yang_FAULT_GA} & Not Required & Required & Yes & Yes & Diagnosis using optimization over simulated responses\\
        Multibranch deep network \cite{multibranch_param_pred} & Required & Required & Yes & Yes & Joint fault classification and parameter-value regression\\
        \midrule
        \textbf{Proposed (Ours)} & Not Required & Not Required & Yes & Yes & Intrinsic device noise as sole excitation; graphical model guides the parameter search\\
        \bottomrule
    \end{tabular}
\end{table*}

\section{Hardware Demonstration}\label{sec:Experimental_Results}
\par
\begin{figure}[!t]
    \centering
    \includegraphics[scale=1, trim={0in 0in 0in 0in}, clip]{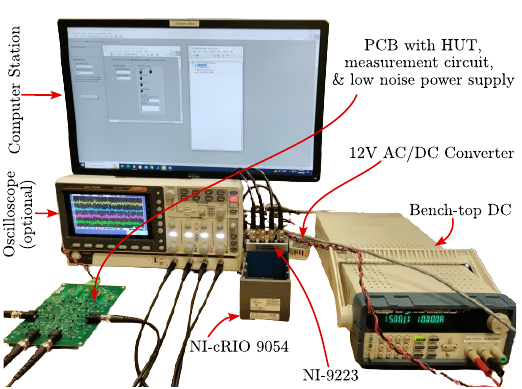}
    \caption{Experimental setup showing HUT, measurement and display equipment, and data acquisition system}
    \label{fig:Experimental_Setup}
\end{figure}

 To further demonstrate the efficacy of the methods presented in this article, we present results obtained for physical hardware prototypes developed in the laboratory. The experimental setup is shown in Fig.~\ref{fig:Experimental_Setup}.
\begin{figure}[!t]
    \centering
    \includegraphics[scale=0.98, trim={0in 0in 0in 0in}, clip]{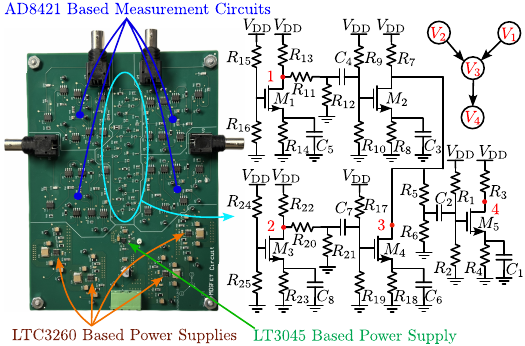}
    \caption{PCB implementation with HUT, low-noise power supply, and measurement circuit. Schematic of implemented circuit under study and its underlying graphical structure is shown.}
    \label{fig:PCB_Experimental_Setup}
\end{figure}
\par The required node voltages of the hardware under test (HUT) were measured using AD$8421$-based measurement circuits. The measured signals were acquired in the form of time-series measurements at $1$~MS/s using an NI-9223 module, NI-cRIO, and LabVIEW. An LRS-50-12 power supply was used to provide power to the NI-cRIO. The power for the AD$8421$-based measurement circuit was provided using an LTC$3260$-based $12$V low-noise charge pump circuit. An LT$3045$-based $12$~V low-noise power supply was designed for the HUT. The LT$3045$ and LTC$3260$-based power supplies were energized using a DC power supply from BK Precision. More details on the hardware components are provided in Section~\ref{sec:SUPP_hardware_setup} of supplementary material. A picture of the PCB implementing the HUT, the low-noise power supply, and the measurement circuits, along with schematic of implemented circuit, are shown in Fig.~\ref{fig:PCB_Experimental_Setup}.
\par The HUT is a multistage MOSFET amplifier as shown in Fig.~\ref{fig:PCB_Experimental_Setup} which was developed with $2$N$7002$E n-channel MOSFETs from onsemi and circuit components with values as shown in  Table~\ref{Table:SUPP_MOSFET_HUT_paramater}. The LDIM of the implemented circuit is given by
\begin{align}
    \begin{bmatrix}
        \hat{V}_1\\
        \hat{V}_2\\
        \hat{V}_3\\
        \hat{V}_4
    \end{bmatrix}=\begin{bmatrix}
        0 & 0 & 0 & 0\\
        0 & 0 & 0 & 0\\
        \hat{\mathcal{H}}_{31} & \hat{\mathcal{H}}_{32} & 0 & 0\\
        0 & 0 & \hat{\mathcal{H}}_{43} & 0
    \end{bmatrix}\begin{bmatrix}
        \hat{V}_1\\
        \hat{V}_2\\
        \hat{V}_3\\
        \hat{V}_4
    \end{bmatrix}+\begin{bmatrix}
        \hat{\varepsilon}_1\\
        \hat{\varepsilon}_2\\
        \hat{\varepsilon}_3\\
        \hat{\varepsilon}_4
    \end{bmatrix}.\label{eqn:hardware_ckt_LDIM}
\end{align}
\par
\begin{figure*}[t]
\centering
    \subfloat[]{\includegraphics[scale=1, trim={0.07in 0.1in 0.1in 0.07in}, clip]{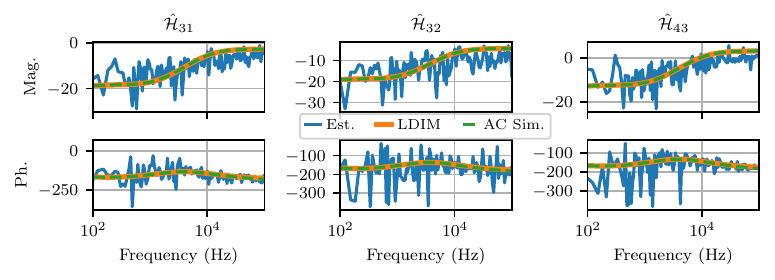}%
    \label{fig:hardware_circuit_TF_ac_est}}
    \hfill
    \subfloat[]{\includegraphics[scale=1, trim={0.07in 0.0in 0.09in 0.07in}, clip]{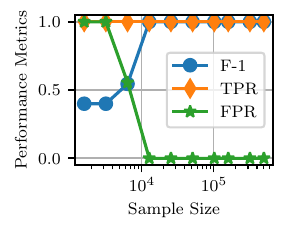}%
    \label{fig:hardware_circuit_recons_error}}
    \caption{(a) Comparison of estimated frequency response from measurement data, AC simulation, and LDIM of the hardware circuit. Here magnitudes are in dB and phases are in degrees. (b) Reconstruction accuracy metrics at different sample size for the hardware circuit}
\label{fig:hardware_circuit_recons_error_TF_ac_est}
\end{figure*}

 Time-series measurements for $v_1,\dots,v_4$ were recorded using the measurement and data acquisition setup described earlier. The dataset was used in the network reconstruction and frequency response estimation algorithms. Fig.~\ref{fig:hardware_circuit_TF_ac_est} shows that the estimated frequency response, AC simulation results, and the frequency response from LDIM transfer functions align well. The AC simulation results were obtained for the circuit using a Spectre simulation of the circuit where vendor-provided SPICE models of the devices were used. Again, observe that Fig.~\ref{fig:hardware_circuit_recons_error} shows the reconstruction is accurate at a sufficient sample count.
\par Next, we validate the fault diagnosis method of Algorithm~\ref{alg:soft_fault_diagnosis} using the hardware setup. To emulate a fault in the hardware, we replaced $C_1$ (nominal value $1~\mu$F) with a capacitor with value $150$~nF and collected data from the resulting hardware. Using the data from the faulty circuit, Algorithm~\ref{alg:soft_fault_diagnosis} accurately located the fault at $C_1$ with an estimated value of $135.5$~nF which is within a $9.7\%$ range of the actual value.

\section{Conclusion}\label{sec:Conclusion}
\par This article presents a non-invasive framework for analog circuits that infers circuit structure, identifies individual stage transfer functions, and diagnoses faults from node-voltage time series, using only the circuit's intrinsic device noise as excitation, without any injected stimulus. We showed that many analog circuits admit a linear dynamic influence model, and that this representation enables network reconstruction, non-invasive identification, and localization and parameter estimation of faults, validated across six circuit topologies and on a physical hardware prototype. By eliminating external excitation and pre-simulated fault dictionaries, the framework offers a practical non-invasive route to characterization and test of analog circuits. Future work will extend the approach to a broader device and topology range and toward automated circuit debugging.

\bibliographystyle{IEEEtran}
\bibliography{bibliography}
\vspace{11pt}

\clearpage


\section*{Supplementary material}

# Supplementary Materials for “Non-Invasive Identification and Fault Diagnosis of Analog Circuits via Dynamic Influence Models”

Mohammed Tuhin Rana, *Graduate Student Member, IEEE*, Mishfad Shaikh Veedu, Degang Chen, *Fellow, IEEE,* Murti V. Salapaka, *Fellow, IEEE*

## S.I. Derivation of LDIM of multistage CS and CD amplifiers

In this section we provide the derivation of LDIM for multistage CS and CD amplifiers.

### *A. Structural Properties of Considered Circuits*

Assumptions 1 and 2 in Section II-B2 lead to structural properties of the considered circuits as discussed below.

*Property S1:* An RLC block can be connected to at most one measured node.

If more than one measured node is connected to an RLC block then a *direct RLC path* exists between them and hence between output ports of two different amplifier stages, which is a violation of Assumption 1.

Using Assumptions 1 and 2 and the property above, it can be inferred that the layout of the considered circuits around a measured node $l_0$ can be drawn as shown in Fig. 3. Moreover, the input currents of the amplifier stages are negligible because of high input impedance. As a result, given the voltages at the nodes $l_1, l_2, \ldots, l_m, \ldots, l_p$, the amplifier stages that do not have their output ports connected to $l_0$ have no direct effect on voltage at $l_0$. Such stages can influence $l_0$ through the nodes in $\{l_1, l_2, \ldots, l_m, \ldots, l_p\}$. Therefore, ignoring the amplifier stages whose output ports are not connected to $l_0, l_1, \ldots, l_p$, the circuit layout around $l_0$ can be drawn as shown in Fig. S1. Moreover, since we are concerned with only the small signal behavior of the circuit, we have replaced the power supply nodes with ground in Fig. S1.

With the layout of the circuit described, we derive the LDIM of the circuit in the following. We start with the frequency domain description of a single amplifier stage and then proceed to analyze larger subcircuits in a hierarchical fashion to show that the voltage at $l_0$ can be determined in a closed form expression that constitutes a row of (2) in the main article. Since $l_0$ is an arbitrary measured node in the circuit, we conclude that all measured node voltages can be expressed in the required format. Thus, we obtain the complete LDIM expression for the class of circuits.

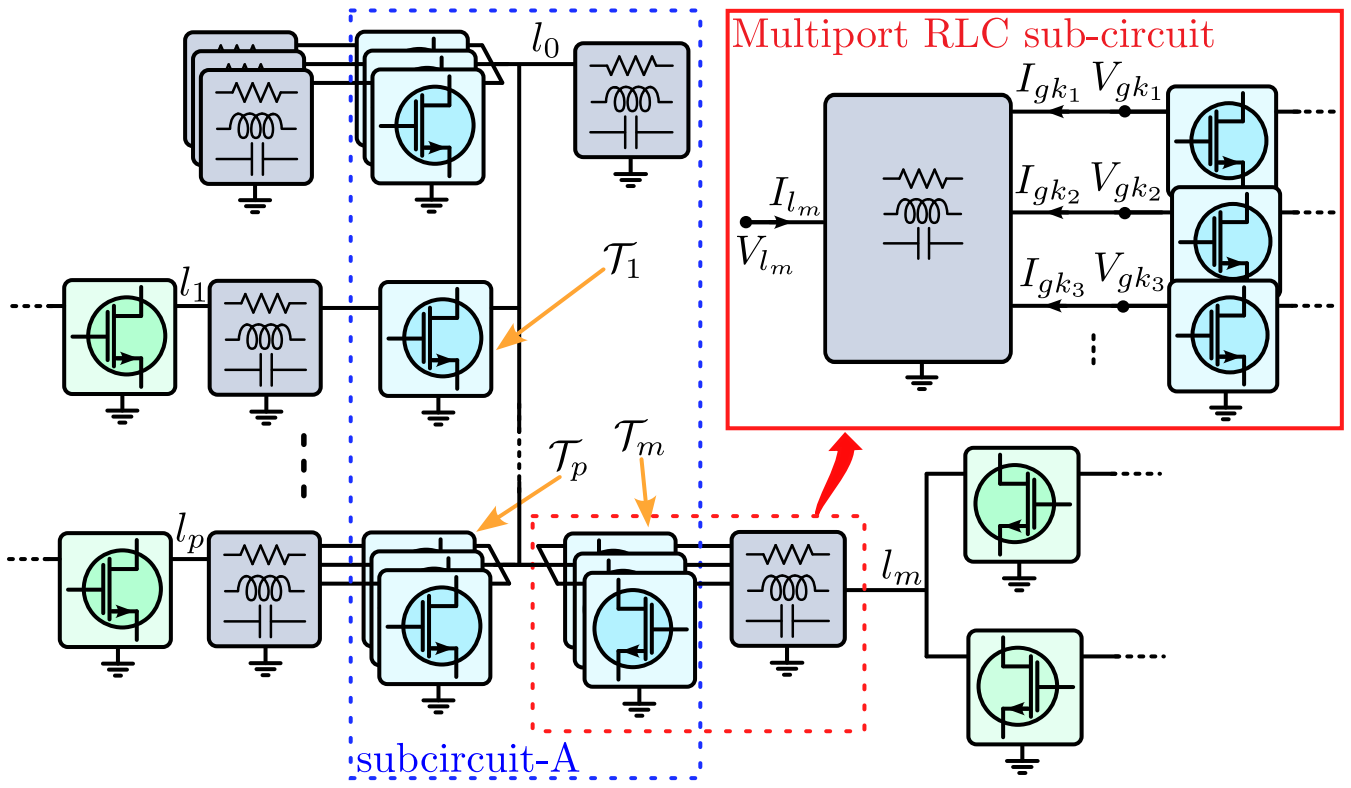


Fig. S1. Circuit layout around a measured node $l_0$ showing the transistors and the measured nodes that influence the voltage at $l_0$ and structure of RLC blocks.

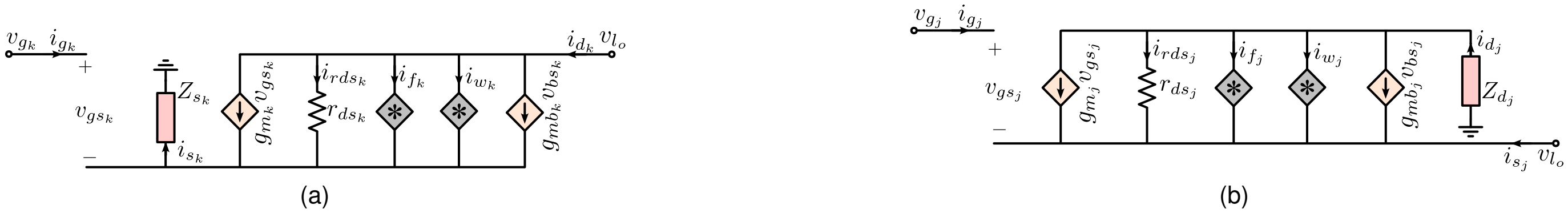


Fig. S2. Small signal noise equivalent circuits of amplifier stages: (a) common-source mode, (b) common-drain mode.

## *B. LDIM Interpretation of Transistor Amplifiers*

The first step in determining the voltage at the electrical node $l_0$ is to analyze the subcircuit inside the blue dashed box in Fig. S1, which is hereafter referred to as subcircuit-A. We start by discussing the individual amplifier stages. As described before, the amplifier stages are either in CS or in CD configuration. Therefore, small signal noise models of the amplifier stages can be drawn as shown in Fig. S2. Here, $i_{w_k}$ represents the thermal noise and $i_{f_k}$ represents the flicker noise of $k^{\text{th}}$ transistor. As mentioned in Section II-B2, we ignore the effects of gate noise and passive component noise as they are negligible compared to flicker noise and thermal noise [1]. Also, we have ignored the parasitic elements, such as gate to source capacitance, to simplify the analysis. Such simplifications imply that the modeling approach is valid in low frequency regimes where the parasitics play negligible roles.

Let the $k^{\text{th}}$ transistor in subcircuit-A be in CS configuration with the small signal equivalent model as shown in Fig. S2(a). $s$-domain (Laplace domain) analysis of the circuit results in the following expression for drain current of the amplifier stage:

$$\begin{aligned} I_{d_k}(s) = & \frac{g_{m_k}}{\mathcal{M}_{\alpha_k}(s)} V_{g_k}(s) + \frac{1}{r_{ds_k}\mathcal{M}_{\alpha_k}(s)} V_{l_0}(s) \\ & - \frac{1}{\mathcal{M}_{\alpha_k}(s)} \{I_{f_k}(s) + I_{w_k}(s)\}. \end{aligned} \tag{S1}$$

$$\text{Here, } \mathcal{M}_{\alpha_k}(s) := 1 + \left( g_{m_k} + g_{mb_k} + \frac{1}{r_{ds_k}} \right) Z_{s_k}(s), \tag{S2}$$

where $Z_{s_k}(s)$ is the $s$-domain representation of the source impedance $Z_{s_k}$ in Fig. S2(a). The parameters $g_{m_k}$, $g_{mb_k}$, and $r_{ds_k}$ denote the transconductance, body-effect transconductance, and drain-source resistance of the $k^{\text{th}}$ transistor.

Similarly, let the $j^{\text{th}}$ transistor in subcircuit-A be in CD configuration with small signal noise equivalent model as shown in Fig. S2(b). Then, the source current can be expressed as

$$\begin{aligned} I_{s_j}(s) = & - \frac{g_{m_j}}{\mathcal{M}_{\beta_j}(s)} V_{g_j}(s) + \frac{g_{m_j} + g_{mb_j} + \frac{1}{r_{ds_j}}}{\mathcal{M}_{\beta_j}(s)} V_{l_0}(s) \\ & - \frac{1}{\mathcal{M}_{\beta_j}(s)} \{I_{f_j}(s) + I_{w_j}(s)\}. \end{aligned} \tag{S3}$$

$$\text{Here, } \mathcal{M}_{\beta_j}(s) := 1 + \frac{Z_{d_j}(s)}{r_{ds_j}}, \tag{S4}$$

where $Z_{d_j}(s)$ is the $s$-domain representation of the drain impedance $Z_{d_j}$ in Fig. S2(b).

Next, we consider the entire subcircuit-A of Fig. S1. Replacing the RLC block with its equivalent impedance ($Z_o$), the small signal noise equivalent model of subcircuit-A is shown in Fig. S3. We partition the amplifier stages into two categories, based on which configuration they are in, by using the following definitions:

$$\begin{aligned} Q_d^{(l_0)} &:= \{k | \text{transistor } k \text{ in subcircuit-A is CS}\}, \\ Q_s^{(l_0)} &:= \{k | \text{transistor } k \text{ in subcircuit-A is CD}\}. \end{aligned}$$

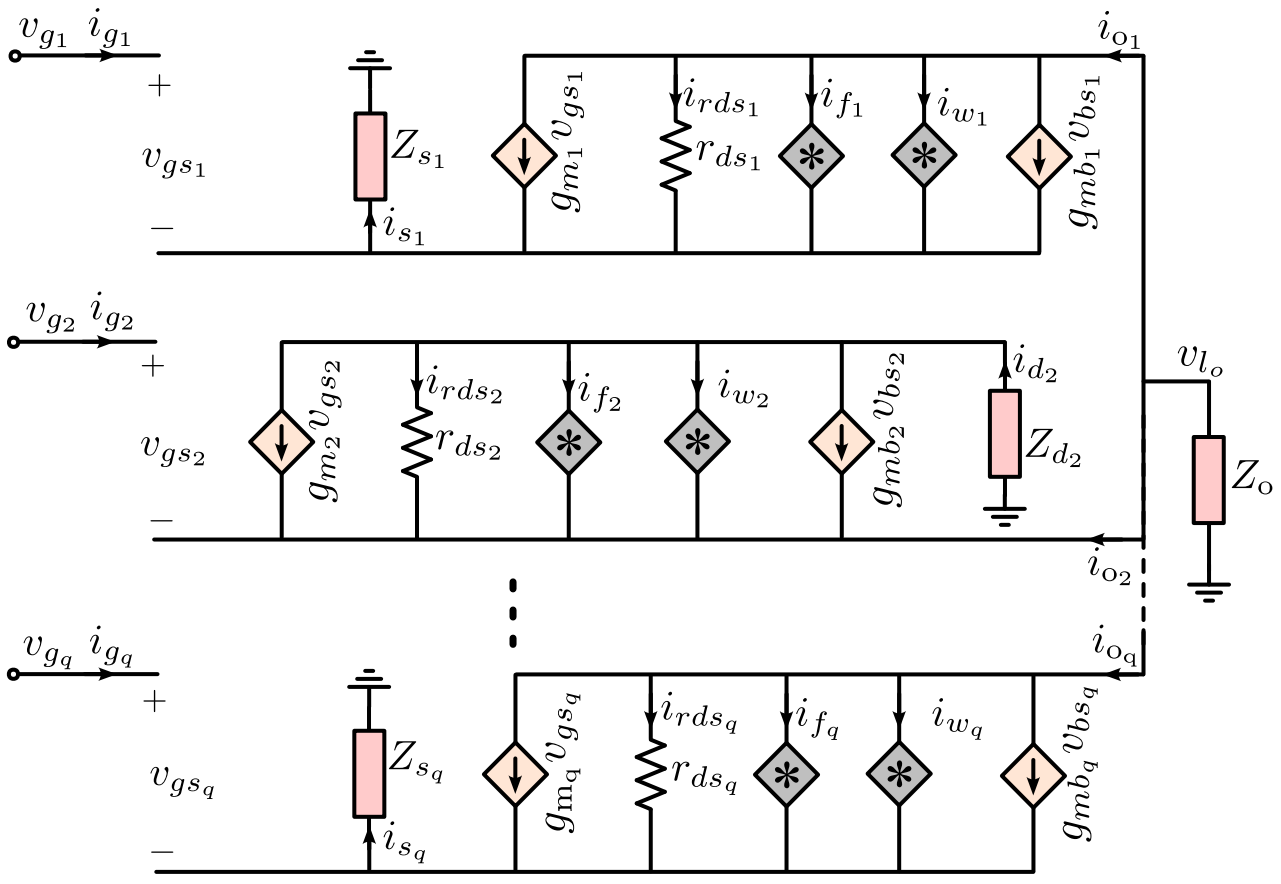


Fig. S3. Small signal noise equivalent of multiple FETs in a common-source and common-drain mode with output connected together.

Thus, the voltage at the measured node $l_0$ can be written as:

$$V_{l_0}(s) = -Z_o(s) \sum_{k \in Q_d^{(l_0)}} I_{d_k}(s) - Z_o(s) \sum_{k \in Q_s^{(l_0)}} I_{s_k}(s). \tag{S5}$$

By substituting the expressions for $I_{d_k}(s)$ and $I_{s_k}(s)$ from (S1) and (S3) into (S5), we get,

$$V_{l_0}(s) = \sum_{k \in Q_d^{(l_0)} \cup Q_s^{(l_0)}} H_k(s) V_{g_k}(s) + \varepsilon_{l_0}(s), \tag{S6}$$

where $V_{g_k}(s)$ is the gate voltage of transistor $k$, and $H_k(s)$ is a transfer function with expression,

$$H_k(s) := \frac{\mathcal{C}_k(s)}{1 + \sum_{j \in Q_d^{(l_0)}} U_j(s) + \sum_{j \in Q_s^{(l_0)}} S_j(s)}, \tag{S7}$$

with

$$\mathcal{C}_k(s) := \begin{cases} -\frac{Z_o(s) g_{m_k}}{\mathcal{M}_{\alpha_k}(s)} & \text{if } k \in Q_d^{(l_0)} \\ \frac{Z_o(s) g_{m_k}}{\mathcal{M}_{\beta_k}(s)} & \text{if } k \in Q_s^{(l_0)}, \end{cases} \tag{S8}$$

$$U_j(s) := \frac{Z_o(s)}{r_{ds_j} \mathcal{M}_{\alpha_j}(s)}, \tag{S9}$$

$$S_j(s) := Z_o(s) \frac{g_{m_j} + g_{mb_j} + \frac{1}{r_{ds_j}}}{\mathcal{M}_{\beta_j}(s)}. \tag{S10}$$

The term $\varepsilon_{l_0}(s)$ in (S6) is a combination of the noise sources of all transistors in subcircuit-A as shown below:

$$\varepsilon_{l_0}(s) := \sum_{k \in Q_d^{(l_0)} \cup Q_s^{(l_0)}} \mathcal{F}_k(s) \left\{ I_{f_k}(s) + I_{w_k}(s) \right\}, \tag{S11}$$

where

$$\mathcal{F}_k(s) := \frac{D_k(s)}{1 + \sum_{j \in Q_d^{(l_0)}} U_j(s) + \sum_{j \in Q_s^{(l_0)}} S_j(s)}, \tag{S12}$$

$$D_k(s) := \begin{cases} \frac{Z_o(s)}{\mathcal{M}_{\alpha_k}(s)} & \text{if } k \in Q_d^{(l_0)} \\ \frac{Z_o(s)}{\mathcal{M}_{\beta_k}(s)} & \text{if } k \in Q_s^{(l_0)}. \end{cases} \tag{S13}$$

In the above derivation we include the body effect to cover circuits in which it is present. When the body effect is absent, the $g_{mb}$ terms can be set to zero to recover the corresponding transfer functions in a straightforward manner. Next, we categorize the amplifier stages in subcircuit-A based on where their input ports are connected by using the definition

$$\begin{aligned} \mathcal{T}_j := \{k \mid k &\text{ is a transistor in subcircuit-A with input port} \\ &\text{connected to RLC block at measured node } l_j\}. \end{aligned} \tag{S14}$$

Observe that $\mathcal{T}_1, \mathcal{T}_2, \ldots, \mathcal{T}_p$ are disjoint sets because the input of an amplifier stage cannot be connected to RLC blocks of two separate measured nodes as that would violate Assumption 1. As a logical next step, we need to find the gate voltages of the transistors in subcircuit-A for Fig. S1 in terms of the measured node voltage of the other amplifier stages. To this end, we need to examine the RLC blocks in the circuit. Observe that an RLC block can be connected to at most one measured node. Thus, an RLC block of the circuit can be drawn as a multi-port RLC subcircuit shown in Fig. S1. Moreover, since the amplifier stages have high input impedance, all the ports on the right hand side of the RLC block can be approximated to be open. Such RLC networks are well studied in the literature [2]. According to results presented in [2], the gate voltages can be derived in terms of the voltage of the measured nodes as

$$V_{g_k}(s) = \begin{cases} \mathcal{Z}_k(s)V_{l_1}(s) & \forall k \in \mathcal{T}_1, \\ \mathcal{Z}_k(s)V_{l_2}(s) & \forall k \in \mathcal{T}_2, \\ \vdots & \vdots \\ \mathcal{Z}_k(s)V_{l_p}(s) & \forall k \in \mathcal{T}_p, \\ 0 & \text{Otherwise.} \end{cases} \tag{S15}$$

Here, $\mathcal{Z}_k(s)$ are the transfer functions of the RLC blocks. Substituting $V_{g_k}(s)$ from (S15) into (S6), we obtain

$$\begin{aligned} V_{l_0}(s) = &\left(\sum_{k \in \mathcal{T}_1} H_k(s)\mathcal{Z}_k(s)\right) V_{l_1}(s) + \ldots \\ + &\left(\sum_{k \in \mathcal{T}_p} H_k(s)\mathcal{Z}_k(s)\right) V_{l_p}(s) + \varepsilon_{l_0}(s) \end{aligned} \tag{S16}$$

$$\begin{aligned} \implies V_{l_0}(s) = &\mathcal{H}_{l_0 l_1}(s)V_{l_1}(s) + \ldots \\ &+ \mathcal{H}_{l_0 l_p}(s)V_{l_p}(s) + \varepsilon_{l_0}(s), \end{aligned} \tag{S17}$$

$$\text{where } \mathcal{H}_{l_0 l_m}(s) := \sum_{k \in \mathcal{T}_m} H_k(s)\mathcal{Z}_k(s). \tag{S18}$$

Thus, we have expressed the voltage of measured node $l_0$ in terms of the voltages of other measured nodes and a combined noise term. Since $l_0$ is an arbitrary measured node, similar analysis can be performed at all the $n$ measured nodes to obtain $n$ such linear equations. Then the $n$ linear equations can be written in matrix form as

$$V(s) = \mathcal{H}(s)V(s) + \varepsilon(s), \tag{S19}$$

where $V(s)$ is a $n \times 1$ vector of voltages of the measured nodes, $\mathcal{H}(s)$ is a $n \times n$ transfer matrix, and $\varepsilon(s)$ is a $n \times 1$ vector of unmeasured noise of the transistors.

Using $s$-domain to $z$-domain transform, such as the bilinear transform, we obtain

$$\hat{V}(z) = \hat{\mathcal{H}}(z)\hat{V}(z) + \hat{\varepsilon}(z). \tag{S20}$$

On the unit circle, $|z| = 1$, (S20) can be written as

$$\hat{V}(\omega) = \hat{\mathcal{H}}(\omega)\hat{V}(\omega) + \hat{\varepsilon}(\omega), \tag{S21}$$

which is precisely the expression in (2).

Next, we examine the cross-power spectral density of $\varepsilon_l(\cdot)$ and $\varepsilon_m(\cdot)$ where $l \neq m$. Using (S11) we can write

$$\hat{\varepsilon}_l(\omega) = \sum_{k \in Q_d^{(l)} \cup Q_s^{(l)}} \hat{\mathcal{F}}_k(\omega) \left\{ \hat{I}_{f_k}(\omega) + \hat{I}_{w_k}(\omega) \right\}, \tag{S22}$$

which implies

$$\hat{\varepsilon}_l(\omega) = \mathfrak{F}_l(\omega)\mathfrak{I}_l(\omega), \tag{S23}$$

where

$$\mathfrak{F}_l(\omega) := \begin{bmatrix} \hat{\mathcal{F}}_{k_1}(\omega) & \hat{\mathcal{F}}_{k_1}(\omega) & \ldots & \hat{\mathcal{F}}_{k_t}(\omega) & \hat{\mathcal{F}}_{k_t}(\omega) \end{bmatrix}, \tag{S24}$$

$$\mathfrak{I}_l(\omega) := \begin{bmatrix} \hat{I}_{f_{k_1}}(\omega) & \hat{I}_{w_{k_1}}(\omega) & \ldots & \hat{I}_{f_{k_t}}(\omega) & \hat{I}_{w_{k_t}}(\omega) \end{bmatrix}^\top, \tag{S25}$$

$$\text{and } \{k_1,\ k_2,\ \ldots,\ k_t\} = Q_d^{(l)} \cup Q_s^{(l)}. \tag{S26}$$

Because the noise processes of individual transistors are independent [1], and because each amplifier stage has its output port connected to exactly one measured node, it follows that $\Phi_{\mathfrak{I}_l \mathfrak{I}_m}(\omega) = 0$ if $l \neq m$. Therefore, $\Phi_{\varepsilon_l \varepsilon_m}(\omega) = \mathfrak{F}_l(\omega)\Phi_{\mathfrak{I}_l \mathfrak{I}_m}(\omega)\mathfrak{F}_m^*(\omega) = 0$. Thus, we have shown that the noise PSD matrix is diagonal. This completes the derivation of (2).

## S.II. LDIM TRANSFER FUNCTIONS OF CUTS

In this section, we provide the transfer functions of the different circuits that were used for various demonstrations in the main article.

### *A. Eight-stage Amplifier*

In the main article the LDIM of the eight-stage amplifier was given as

$$\hat{V}(\omega) = \hat{\mathcal{H}}(\omega)\hat{V}(\omega) + \hat{\varepsilon}(\omega), \tag{S27}$$

where $\hat{V}(\omega) := [\hat{V}_1\ \hat{V}_2\ \hat{V}_3\ \hat{V}_4\ \hat{V}_5\ \hat{V}_6\ \hat{V}_7\ \hat{V}_8]^\top$ is the voltage vector, $\hat{\mathcal{H}}(\omega)$ is the transfer matrix of the form

$$\hat{\mathcal{H}}(\omega) := \begin{bmatrix}
0 & 0 & 0 & 0 & 0 & 0 & 0 & 0 \\
\hat{\mathcal{H}}_{21} & 0 & 0 & 0 & 0 & 0 & 0 & 0 \\
0 & \hat{\mathcal{H}}_{32} & 0 & 0 & 0 & 0 & 0 & 0 \\
0 & 0 & \hat{\mathcal{H}}_{43} & 0 & 0 & 0 & 0 & 0 \\
0 & 0 & 0 & \hat{\mathcal{H}}_{54} & 0 & 0 & 0 & 0 \\
0 & 0 & 0 & 0 & \hat{\mathcal{H}}_{65} & 0 & 0 & 0 \\
0 & 0 & 0 & 0 & 0 & \hat{\mathcal{H}}_{76} & 0 & 0 \\
0 & 0 & 0 & 0 & 0 & 0 & \hat{\mathcal{H}}_{87} & 0
\end{bmatrix},$$

and $\hat{\varepsilon}(\omega) := [\hat{\varepsilon}_1\ \hat{\varepsilon}_2\ \hat{\varepsilon}_3\ \hat{\varepsilon}_4\ \hat{\varepsilon}_5\ \hat{\varepsilon}_6\ \hat{\varepsilon}_7\ \hat{\varepsilon}_8]^\top$ is the vector of unmeasured noise. Using the modeling framework presented in Section S.I-B, the s-domain transfer functions of the eight-stage amplifier can be derived as

$$\mathcal{H}_{ji}(s) = -\left\{ \frac{g_{m_j} r_{ds_j} L_j C_{DC} R_{vg} s^2 + L_j g_{m_j} r_{ds_j} s}{L_j C_{DC}(r_{ds_j} + R_{vg})s^2 + (C_{DC} R_{vg} r_{ds_j} + L_j)s + r_{ds_j}} \right\} \cdot \left\{ \frac{C_{DC} R_{vg} s}{C_{DC} R_{vg} s + 1} \right\}, \tag{S28}$$

for $j \in \{2, 3, \cdots, 8\}$ and $i = j - 1$. The z-domain transfer function can be obtained by using s-domain to z-domain transform. Comparison of the frequency response of each of the transfer functions with the AC simulation results for the eight stage amplifier is shown in Fig. S4(a)–S4(g).

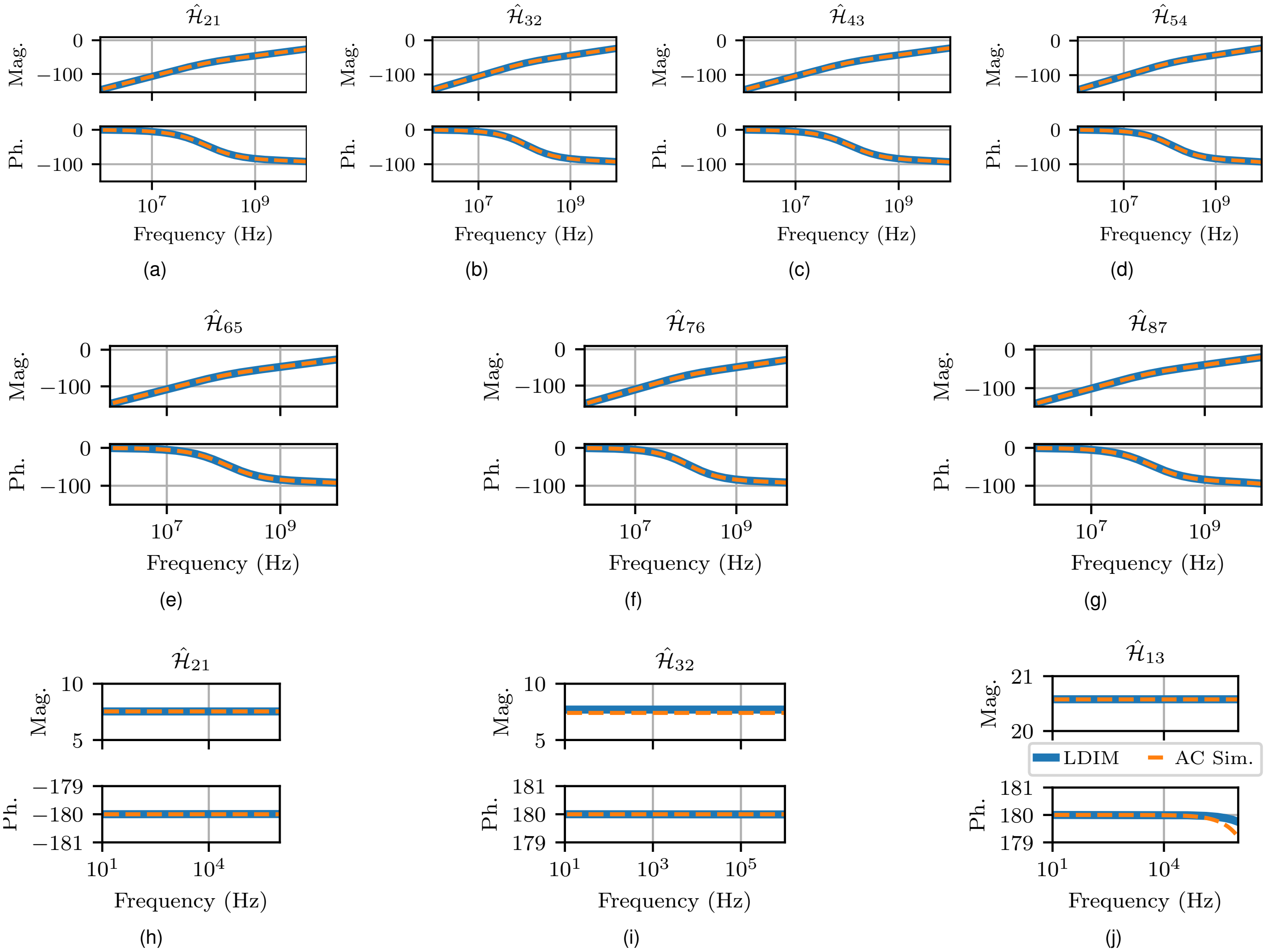



Fig. S4. Comparison of frequency response of LDIM transfer functions with AC simulation results for: (a)–(g) eight-stage amplifier, (h)–(j) MSTA-TIA circuit. Here magnitudes are in dB and phases are in degrees.

## *B. Multi-stage Stagger-tuned Transimpedance Amplifier*

The LDIM equation of the MSTA-TIA circuit can be obtained as

$$\begin{bmatrix} \hat{V}_1 \\ \hat{V}_2 \\ \hat{V}_3 \end{bmatrix} = \begin{bmatrix} 0 & 0 & \hat{\mathcal{H}}_{13} \\ \hat{\mathcal{H}}_{21} & 0 & 0 \\ 0 & \hat{\mathcal{H}}_{32} & 0 \end{bmatrix} \begin{bmatrix} \hat{V}_1 \\ \hat{V}_2 \\ \hat{V}_3 \end{bmatrix} + \begin{bmatrix} \hat{\varepsilon}_1 \\ \hat{\varepsilon}_2 \\ \hat{\varepsilon}_3 \end{bmatrix}. \tag{S29}$$

The s-domain transfer functions can be derived using the modeling framework presented in the main article as

$$\mathcal{H}_{21}(s) = -\frac{sL_{d2}g_{m2}r_{ds_2} + g_{m_2}r_{ds_2}R_{d2}}{sL_{d2} + R_{d2} + r_{ds_2}}, \; \mathcal{H}_{32}(s) = -\frac{g_{m_3}r_{ds_3}Z_{o3}(s)}{r_{ds_3} + Z_{o3}(s)}, \tag{S30}$$

$$\mathcal{H}_{13}(s) = -\frac{R_{M4}g_{m_1}r_{ds_1}}{(r_{ds_1} + R_{M4})(sC_{IN}R_F + 1)}, \tag{S31}$$

$$\text{with } Z_{o3}(s) = \frac{(R_{d3} + sL_{d3})\left(R_F + \frac{1}{sC_{IN}}\right)}{\left(R_F + \frac{1}{sC_{IN}}\right) + (R_{d3} + sL_{d3}) + sC_L(R_{d3} + sL_{d3})\left(R_F + \frac{1}{sC_{IN}}\right)}, \tag{S32}$$

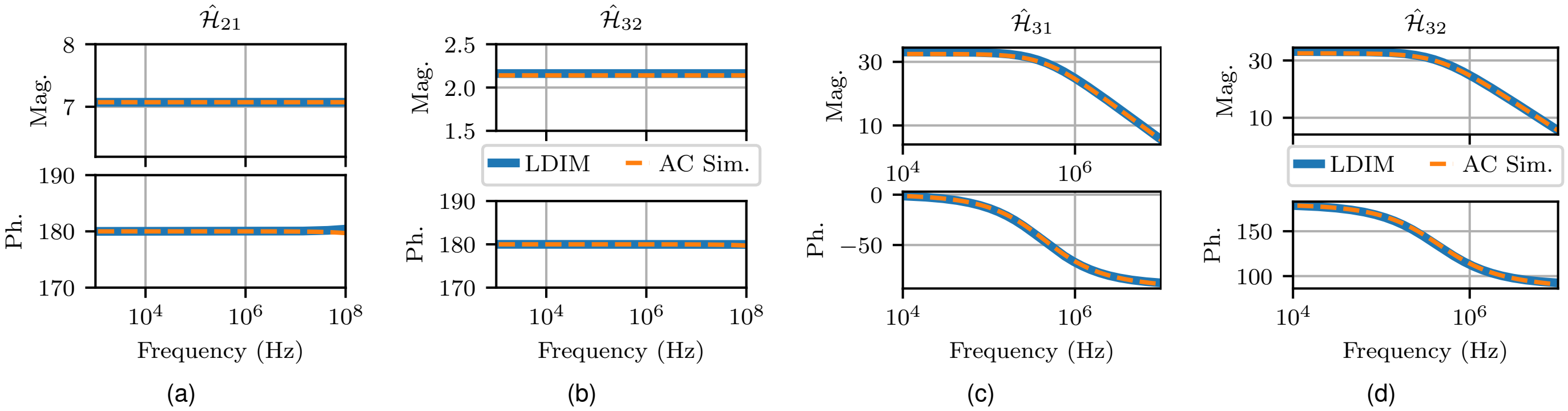


Fig. S5. Comparison of frequency response of LDIM transfer functions with AC simulation results for: (a)-(b) S-TIA, (c)-(d) five-transistor OTA. Here magnitudes are in dB and phases are in degrees.

where $R_{M4}$ denotes the resistance of the MOSFET $M_4$ operating in the linear region. Comparison of the frequency response of each of the transfer functions with the AC simulation results for MSTA-TIA is shown in Fig. S4(h)–S4(j).

## *C. Three-stage Transimpedance Amplifier*

As mentioned in the main article, the S-TIA circuit falls under a special case of the modeling framework presented in the article. Although there is a local feedback at the first stage which violates the structural assumptions, we can still apply the modeling approach of Section S.I-B to extract transfer functions of the circuit. This is possible because the local resistive feedback does not create a direct RLC path between two measured nodes of the circuit. The LDIM equation of the circuit can be obtained as

$$\begin{bmatrix} \hat{V}_1 \\ \hat{V}_2 \\ \hat{V}_3 \end{bmatrix} = \begin{bmatrix} 0 & 0 & 0 \\ \hat{\mathcal{H}}_{21} & 0 & 0 \\ 0 & \hat{\mathcal{H}}_{32} & 0 \end{bmatrix} \begin{bmatrix} \hat{V}_1 \\ \hat{V}_2 \\ \hat{V}_3 \end{bmatrix} + \begin{bmatrix} \hat{\varepsilon}_1 \\ \hat{\varepsilon}_2 \\ \hat{\varepsilon}_3 \end{bmatrix}. \tag{S33}$$

The s-domain transfer functions can be obtained using the modeling framework presented in the main article as

$$\mathcal{H}_{21}(s) = -\frac{sL_{d2}g_{m_2}r_{ds_2} + R_{d2}g_{m_2}r_{ds_2}}{sL_{d2} + R_{d2} + r_{ds_2}}, \tag{S34}$$

$$\mathcal{H}_{32}(s) = -\frac{sL_{d3}g_{m_3}r_{ds_3} + R_{d3}g_{m_3}r_{ds_3}}{s^2L_{d3}C_Lr_{ds_3} + s(C_LR_{d3}r_{ds_3} + L_{d3}) + r_{ds_3} + R_{d3}}. \tag{S35}$$

Comparison of the frequency response of each of the transfer functions with the AC simulation results for S-TIA is shown in Fig. S5(a)–S5(b).

## *D. Five-transistor OTA*

The LDIM of the OTA is given by

$$\begin{bmatrix} \hat{V}_1 \\ \hat{V}_2 \\ \hat{V}_3 \end{bmatrix} = \begin{bmatrix} 0 & 0 & 0 \\ 0 & 0 & 0 \\ \hat{\mathcal{H}}_{31} & \hat{\mathcal{H}}_{32} & 0 \end{bmatrix} \begin{bmatrix} \hat{V}_1 \\ \hat{V}_2 \\ \hat{V}_3 \end{bmatrix} + \begin{bmatrix} \hat{\varepsilon}_1 \\ \hat{\varepsilon}_2 \\ \hat{\varepsilon}_3 \end{bmatrix}. \tag{S36}$$

Even though the OTA circuit does not belong to the class of amplifiers discussed in Section II, it can still be modeled as an LDIM by exploiting the uni-directionality of the signal flow. The small-signal model of the OTA can be obtained as shown in Fig. S6 where we have combined the two noise currents $i_{f_j}$ and $i_{w_j}$ into a single source $i_{fw_j} = i_{f_j} + i_{w_j}$ for each transistor to have a compact diagram. Assuming $\hat{V}_1 = \hat{\varepsilon}_1$

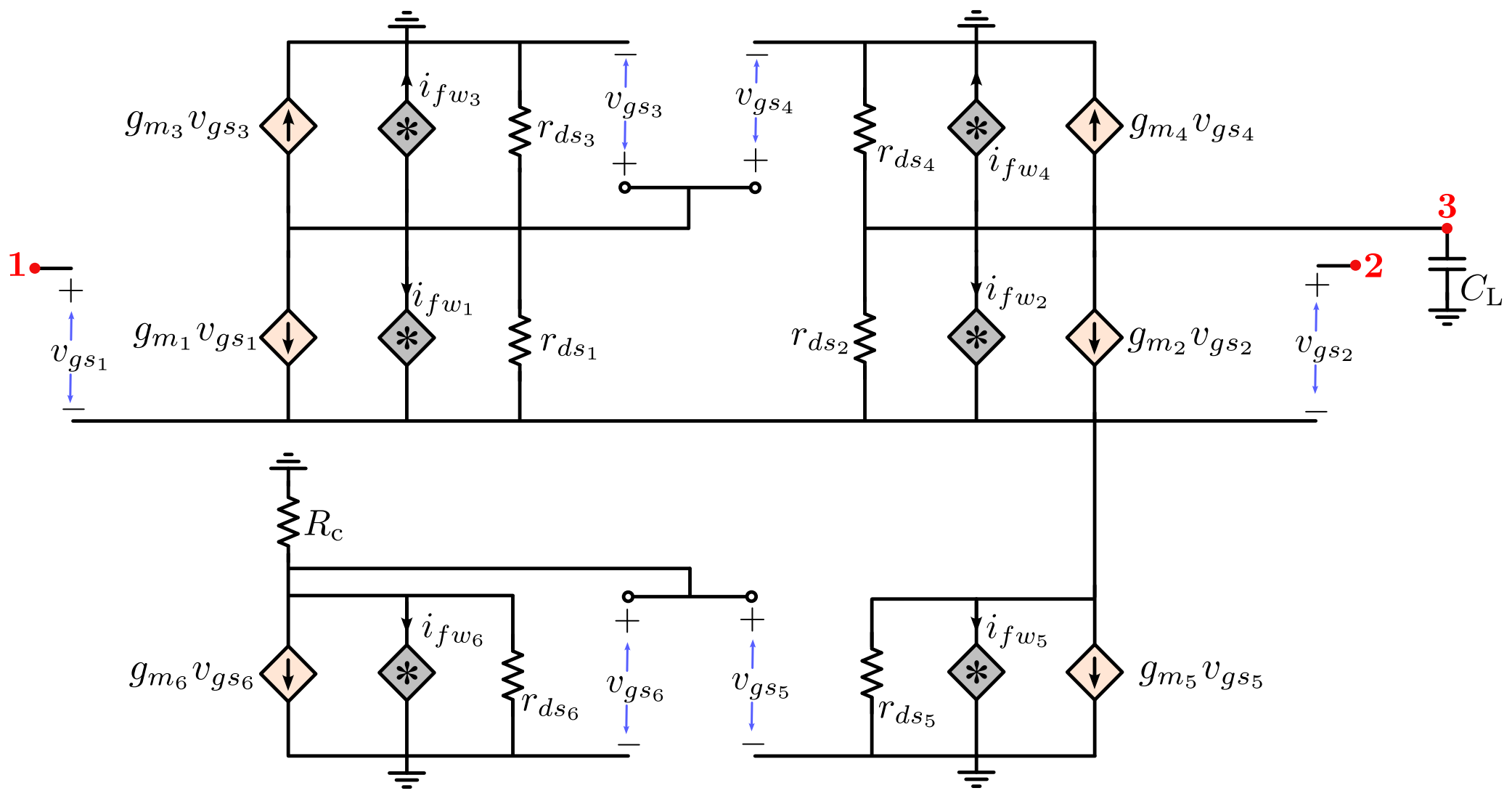


Fig. S6. Small-signal noise equivalent model of the OTA

and $\hat{V}_2 = \hat{\varepsilon}_2$ to be the noise of the input channels, the LDIM of (S36) can be derived by small-signal circuit analysis using the schematic of Fig. S6. The transfer function of the LDIM can be derived in s-domain as

$$\mathcal{H}_{31}(s) = \left[ \frac{g_{m_1}g_{m_4}r_{ds_1}}{sC_L\left(1+\frac{r_{ds_1}}{r_{ds_3}}+g_{m_3}r_{ds_1}\right)a_2} + \left\{1 - \frac{1}{\left(1+\frac{r_{ds_1}}{r_{ds_3}}+g_{m_3}r_{ds_1}\right)}\right\}\frac{g_{m_1}r_{ds_5}b_1}{a_1a_2} \right], \tag{S37}$$

$$\mathcal{H}_{32}(s) = \frac{g_{m_2}r_{ds_5}b_1}{a_1a_2} - \frac{g_{m_2}}{sC_La_2}, \tag{S38}$$

where

$$\begin{aligned} a_1 =& 1 + \frac{r_{ds_5}}{\left(1+\frac{r_{ds_1}}{r_{ds_3}}+g_{m_3}r_{ds_1}\right)r_{ds_3}} - \frac{g_{m_1}r_{ds_5}}{\left(1+\frac{r_{ds_1}}{r_{ds_3}}+g_{m_3}r_{ds_1}\right)} + \frac{g_{m_3}r_{ds_5}}{\left(1+\frac{r_{ds_1}}{r_{ds_3}}+g_{m_3}r_{ds_1}\right)} \\ &+ \frac{r_{ds_5}}{r_{ds_2}} + g_{m_1}r_{ds_5} + g_{m_2}r_{ds_5}, \end{aligned} \tag{S39}$$

$$\begin{aligned} b_1 =& -\frac{g_{m_4}}{sC_L} + \frac{g_{m_4}r_{ds_1}}{sC_L\left(1+\frac{r_{ds_1}}{r_{ds_3}}+g_{m_3}r_{ds_1}\right)r_{ds_3}} - \frac{g_{m1}g_{m_4}r_{ds_1}}{sC_L\left(1+\frac{r_{ds_1}}{r_{ds_3}}+g_{m_3}r_{ds_1}\right)} + \frac{1}{sC_Lr_{ds_2}} \\ &+ \frac{g_{m_3}g_{m_4}r_{ds_1}}{sC_L\left(1+\frac{r_{ds_1}}{r_{ds_3}}+g_{m_3}r_{ds_1}\right)} + \frac{g_{m_2}}{sC_L}, \end{aligned} \tag{S40}$$

$$a_2 = 1 + \frac{1}{sC_Lr_{ds_2}} + \frac{1}{sC_Lr_{ds_4}} - \frac{r_{ds_5}b_1}{r_{ds_2}a_1}. \tag{S41}$$

Comparison of the frequency response of each of the transfer functions with the AC simulation results for OTA is shown in Fig. S5(c)–S5(d).

## *E. Double Differential EMG Measurement Circuit*

As described in the main article, the LDIM model of the DDEMG circuit can be obtained as

$$\hat{V}(\omega) = \hat{\mathcal{H}}(\omega)\hat{V}(\omega) + \hat{\varepsilon}(\omega), \tag{S42}$$

where $\hat{V}(\omega) := [\hat{V}_{\mathrm{a}}\ \hat{V}_{\mathrm{b}}\ \hat{V}_{\mathrm{c}}\ \hat{V}_{\mathrm{d}}\ \hat{V}_{\mathrm{o}}]^\top$, $\hat{\mathcal{H}}(\omega)$ is a transfer matrix of the form

$$
\hat{\mathcal{H}}(\omega) := \begin{bmatrix}
0 & 0 & 0 & 0 & 0 \\
0 & 0 & 0 & 0 & 0 \\
0 & 0 & 0 & 0 & 0 \\
0 & \hat{\mathcal{H}}_{\mathrm{db}} & 0 & 0 & 0 \\
\hat{\mathcal{H}}_{\mathrm{oa}} & 0 & \hat{\mathcal{H}}_{\mathrm{oc}} & \hat{\mathcal{H}}_{\mathrm{od}} & 0
\end{bmatrix},
$$

and $\hat{\varepsilon}(\omega) := [\hat{\varepsilon}_{\mathrm{a}}\ \hat{\varepsilon}_{\mathrm{b}}\ \hat{\varepsilon}_{\mathrm{c}}\ \hat{\varepsilon}_{\mathrm{d}}\ \hat{\varepsilon}_{\mathrm{o}}]^\top$ is the vector of unmeasured noise. Using small signal circuit analysis, the s-domain transfer functions can be derived as

$$
\mathcal{H}_{\mathrm{db}}(s) = \frac{b_{2B}}{a_{3B}} \left( \frac{g_{m_2} r_{ds_5} b_{1B}}{a_{1B} a_{2B}} - \frac{g_{m_2} r_{ds_4}}{a_{2B}} \right), \tag{S43}
$$

$$
\mathcal{H}_{\mathrm{od}}(s) = \frac{g_{m_{25}} r_{ds_{29}} b_{1P} k_1}{a_{1P} a_{2P} q_4} - \frac{g_{m_{25}} r_{ds_{28}} k_1}{a_{2P} q_4}, \tag{S44}
$$

$$
\mathcal{H}_{\mathrm{oa}}(s) = \frac{g_{m_9} r_{ds_{13}} b_{1A} k_2 q_3}{Z_a\, a_{1A} a_{2A} q_1 k_4 q_4} - \frac{g_{m_9} r_{ds_{12}} k_2 q_3}{Z_a\, a_{2A} q_1 k_4 q_4}, \tag{S45}
$$

$$
\mathcal{H}_{\mathrm{oc}}(s) = \frac{g_{m_{17}} r_{ds_{21}} b_{1C} k_3 q_3}{Z_c\, a_{1C} a_{2C} q_2 k_4 q_4} - \frac{g_{m_{17}} r_{ds_{20}} k_3 q_3}{Z_c\, a_{2C} q_2 k_4 q_4}, \tag{S46}
$$

where the impedances are

$$
\begin{aligned}
Z_a &= R_a + \frac{1}{sC_a}, \quad Z_c = R_c + \frac{1}{sC_c}, \quad Z_o = \left( \frac{1}{R_o} + sC_o \right)^{-1}, \\
Z_{1A} &= R_{1A} + \frac{1}{sC_{1A}}, \quad Z_{1B} = R_{1B} + \frac{1}{sC_{1B}}, \\
Z_{1C} &= R_{1C} + \frac{1}{sC_{1C}}, \quad Z_{1P} = R_{1P} + \frac{1}{sC_{1P}}, \\
Z_{2B} &= \left( \tfrac{1}{r_{ds_7}} + \tfrac{1}{r_{ds_8}} + sC_{2B} \right)^{-1}, \ Z_{2A} = \left( \tfrac{1}{r_{ds_{15}}} + \tfrac{1}{r_{ds_{16}}} + sC_{2A} \right)^{-1}, \\
Z_{2C} &= \left( \tfrac{1}{r_{ds_{23}}} + \tfrac{1}{r_{ds_{24}}} + sC_{2C} \right)^{-1}, \ Z_{2P} = \left( \tfrac{1}{r_{ds_{31}}} + \tfrac{1}{r_{ds_{32}}} + sC_{2P} \right)^{-1},
\end{aligned}
$$

and the per–op-amp quantities are

$$
\begin{aligned}
a_{1B} &= 1 + \frac{r_{ds_5}}{D^{(B)} r_{ds_3}} - \frac{g_{m_1} r_{ds_5}}{D^{(B)}} + \frac{g_{m_3} r_{ds_5}}{D^{(B)}} + \frac{r_{ds_5}}{r_{ds_2}} + g_{m_1} r_{ds_5} + g_{m_2} r_{ds_5}, \\
b_{1B} &= \frac{g_{m_3} g_{m_4} r_{ds_1} r_{ds_4}}{D^{(B)}} - \frac{g_{m_1} g_{m_4} r_{ds_1} r_{ds_4}}{D^{(B)}} + \frac{g_{m_4} r_{ds_1} r_{ds_4}}{D^{(B)} r_{ds_3}} + \frac{r_{ds_4}}{r_{ds_2}} + g_{m_2} r_{ds_4} - g_{m_4} r_{ds_4}, \\
a_{2B} &= 1 + \frac{r_{ds_4}}{r_{ds_2}} - \frac{b_{1B} r_{ds_5}}{r_{ds_2} a_{1B}} + \frac{r_{ds_4}}{Z_{1B}}, \\
b_{2B} &= \frac{Z_{2B} \left( \frac{1}{Z_{1B}} - g_{m_8} \right)}{1 + \frac{Z_{2B}}{Z_{1B}} - \frac{r_{ds_4} Z_{2B}}{Z_{1B} a_{2B}} \left( \frac{1}{Z_{1B}} - g_{m_8} \right)}, \\
a_{3B} &= 1 - \left( 1 - \tfrac{1}{D^{(B)}} \right) \frac{g_{m_1} r_{ds_5} b_{1B} b_{2B}}{a_{1B} a_{2B}} - \frac{g_{m_1} g_{m_4} r_{ds_1} r_{ds_4} b_{2B}}{D^{(B)} a_{2B}}, \\
a_{1A} &= 1 + \frac{r_{ds_{13}}}{D^{(A)} r_{ds_{11}}} - \frac{g_{m_{10}} r_{ds_{13}}}{D^{(A)}} + \frac{g_{m_{11}} r_{ds_{13}}}{D^{(A)}} + \frac{r_{ds_{13}}}{r_{ds_9}} + g_{m_{10}} r_{ds_{13}} + g_{m_9} r_{ds_{13}}, \\
b_{1A} &= \frac{g_{m_{11}} g_{m_{12}} r_{ds_{10}} r_{ds_{12}}}{D^{(A)}} - \frac{g_{m_{10}} g_{m_{12}} r_{ds_{10}} r_{ds_{12}}}{D^{(A)}} + \frac{g_{m_{12}} r_{ds_{10}} r_{ds_{12}}}{D^{(A)} r_{ds_{11}}} + \frac{r_{ds_{12}}}{r_{ds_9}} + g_{m_9} r_{ds_{12}} - g_{m_{12}} r_{ds_{12}}, \\
a_{2A} &= 1 + \frac{r_{ds_{12}}}{r_{ds_9}} - \frac{b_{1A} r_{ds_{13}}}{r_{ds_9} a_{1A}} + \frac{r_{ds_{12}}}{Z_{1A}},
\end{aligned}
$$

$$
\begin{aligned}
a_{1C} &= 1 + \frac{r_{ds_{21}}}{D^{(C)} r_{ds_{19}}} - \frac{g_{m_{18}} r_{ds_{21}}}{D^{(C)}} + \frac{g_{m_{19}} r_{ds_{21}}}{D^{(C)}} + \frac{r_{ds_{21}}}{r_{ds_{17}}} + g_{m_{18}} r_{ds_{21}} + g_{m_{17}} r_{ds_{21}}, \\
b_{1C} &= \frac{g_{m_{19}} g_{m_{20}} r_{ds_{18}} r_{ds_{20}}}{D^{(C)}} - \frac{g_{m_{18}} g_{m_{20}} r_{ds_{18}} r_{ds_{20}}}{D^{(C)}} + \frac{g_{m_{20}} r_{ds_{18}} r_{ds_{20}}}{D^{(C)} r_{ds_{19}}} + \frac{r_{ds_{20}}}{r_{ds_{17}}} + g_{m_{17}} r_{ds_{20}} - g_{m_{20}} r_{ds_{20}}, \\
a_{2C} &= 1 + \frac{r_{ds_{20}}}{r_{ds_{17}}} - \frac{b_{1C} r_{ds_{21}}}{r_{ds_{17}} a_{1C}} + \frac{r_{ds_{20}}}{Z_{1C}}, \\
a_{1P} &= 1 + \frac{r_{ds_{29}}}{D^{(P)} r_{ds_{27}}} - \frac{g_{m_{26}} r_{ds_{29}}}{D^{(P)}} + \frac{g_{m_{27}} r_{ds_{29}}}{D^{(P)}} + \frac{r_{ds_{29}}}{r_{ds_{25}}} + g_{m_{26}} r_{ds_{29}} + g_{m_{25}} r_{ds_{29}}, \\
b_{1P} &= \frac{g_{m_{27}} g_{m_{28}} r_{ds_{26}} r_{ds_{28}}}{D^{(P)}} - \frac{g_{m_{26}} g_{m_{28}} r_{ds_{26}} r_{ds_{28}}}{D^{(P)}} + \frac{g_{m_{28}} r_{ds_{26}} r_{ds_{28}}}{D^{(P)} r_{ds_{27}}} + \frac{r_{ds_{28}}}{r_{ds_{25}}} + g_{m_{25}} r_{ds_{28}} - g_{m_{28}} r_{ds_{28}}, \\
a_{2P} &= 1 + \frac{r_{ds_{28}}}{r_{ds_{25}}} - \frac{b_{1P} r_{ds_{29}}}{r_{ds_{25}} a_{1P}} + \frac{r_{ds_{28}}}{Z_{1P}},
\end{aligned}
$$

with

$$
\begin{aligned}
D^{(B)} &= 1 + \tfrac{r_{ds_1}}{r_{ds_3}} + g_{m_3} r_{ds_1}, \quad D^{(A)} = 1 + \tfrac{r_{ds_{10}}}{r_{ds_{11}}} + g_{m_{11}} r_{ds_{10}}, \\
D^{(C)} &= 1 + \tfrac{r_{ds_{18}}}{r_{ds_{19}}} + g_{m_{19}} r_{ds_{18}}, \quad D^{(P)} = 1 + \tfrac{r_{ds_{26}}}{r_{ds_{27}}} + g_{m_{27}} r_{ds_{26}}, \\
k_1 &= \frac{\frac{Z_{2P}}{Z_{1P}} - g_{m_{32}} Z_{2P}}{1 + \frac{Z_{2P}}{Z_{1P}} + \frac{Z_{2P}}{Z_o}}, \quad k_2 = \frac{\frac{Z_{2A}}{Z_{1A}} - g_{m_{16}} Z_{2A}}{1 + \frac{Z_{2A}}{Z_{1A}} + \frac{Z_{2A}}{Z_a}}, \quad k_3 = \frac{\frac{Z_{2C}}{Z_{1C}} - g_{m_{24}} Z_{2C}}{1 + \frac{Z_{2C}}{Z_{1C}} + \frac{Z_{2C}}{Z_c}}, \\
q_1 &= 1 - \left(1 - \tfrac{1}{D^{(A)}}\right) \frac{g_{m_{10}} r_{ds_{13}} b_{1A} k_2}{a_{1A} a_{2A}} - \frac{g_{m_{10}} g_{m_{12}} r_{ds_{10}} r_{ds_{12}} k_2}{D^{(A)} a_{2A}} - \frac{r_{ds_{12}} k_2}{Z_{1A} a_{2A}}, \\
q_2 &= 1 - \left(1 - \tfrac{1}{D^{(C)}}\right) \frac{g_{m_{18}} r_{ds_{21}} b_{1C} k_3}{a_{1C} a_{2C}} - \frac{g_{m_{18}} g_{m_{20}} r_{ds_{18}} r_{ds_{20}} k_3}{D^{(C)} a_{2C}} - \frac{r_{ds_{20}} k_3}{Z_{1C} a_{2C}}, \\
k_4 &= \frac{1}{Z_a} + \frac{1}{Z_c} + \frac{1}{Z_o} - \frac{Z_{2A}}{q_1 Z_a^2 \left(1 + \frac{Z_{2A}}{Z_{1A}} + \frac{Z_{2A}}{Z_a}\right)} - \frac{Z_{2C}}{q_2 Z_c^2 \left(1 + \frac{Z_{2C}}{Z_{1C}} + \frac{Z_{2C}}{Z_c}\right)}, \\
q_3 &= \left(1 - \tfrac{1}{D^{(P)}}\right) \frac{g_{m_{26}} r_{ds_{29}} b_{1P} k_1}{a_{1P} a_{2P}} + \frac{g_{m_{26}} g_{m_{28}} r_{ds_{26}} r_{ds_{28}} k_1}{D^{(P)} a_{2P}} + \frac{Z_{2P}}{\left(1 + \frac{Z_{2P}}{Z_{1P}} + \frac{Z_{2P}}{Z_o}\right) Z_o}, \\
q_4 &= 1 - \frac{q_3}{Z_o \, k_4} - \frac{r_{ds_{28}} k_1}{Z_{1P} a_{2P}}.
\end{aligned}
$$

Comparison of the frequency response of each of the above derived transfer functions with the AC simulation results for the DDEMG is shown in Fig. S7.

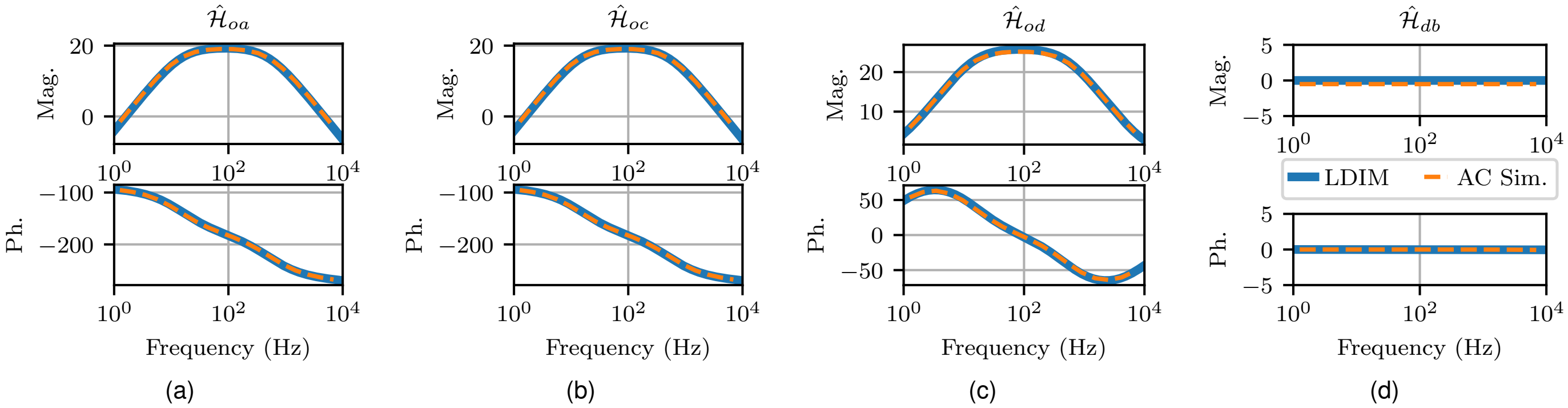


Fig. S7. Comparison of frequency response of LDIM transfer functions with AC simulation results of the DDEMG. Here magnitudes are in dB and phases are in degrees.

Even though the detailed transfer functions of the DDEMG given in (S43)–(S46) are useful for model validation as done in Fig. S7, their detailed nature can be cumbersome to implement and may lead

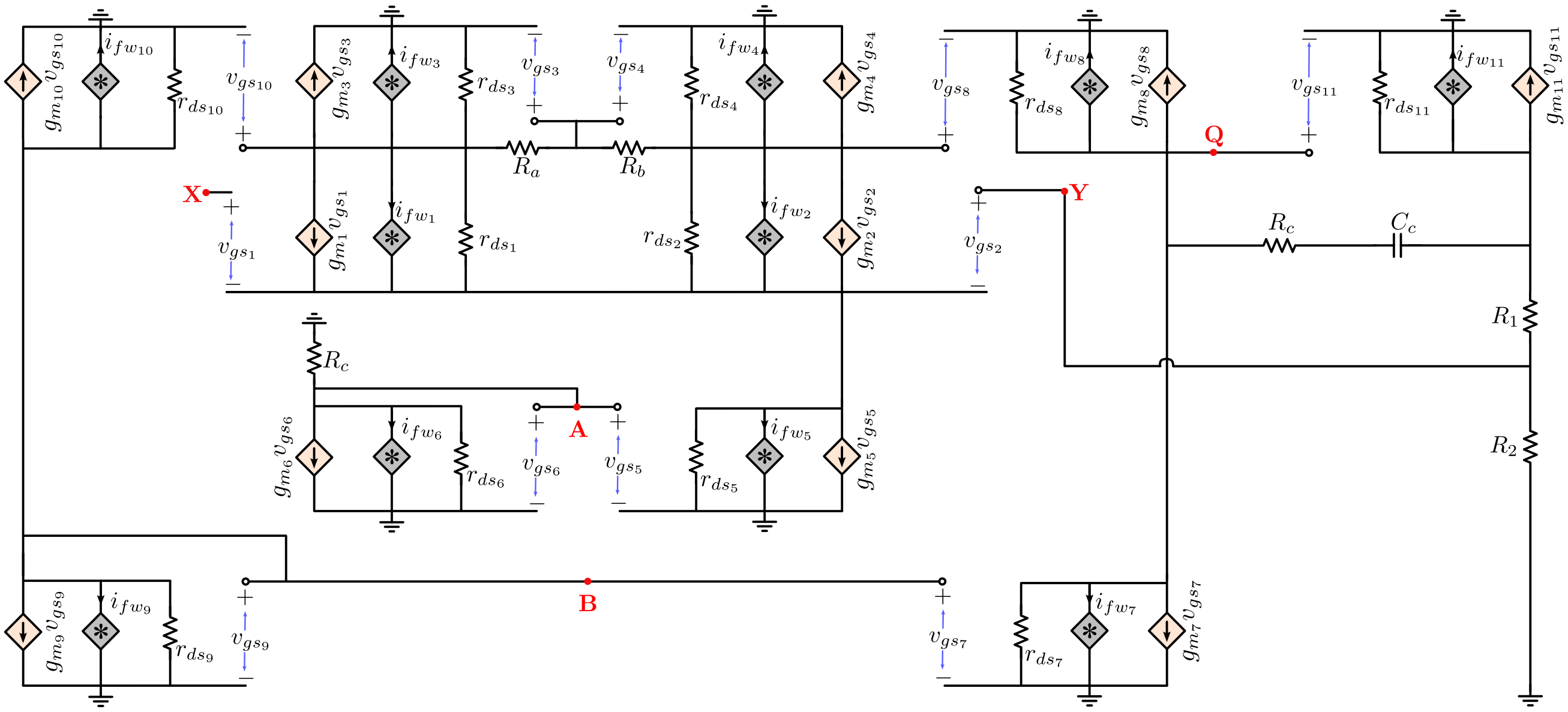


Fig. S8. Small-signal noise equivalent model of the LDO.

to increased complexity in applications. To alleviate such difficulties a simplified model of the transfer functions can be derived where op-amps are modeled as amplifiers with simple gains. Considering $A_a$, $A_b$, $A_c$, and $A_o$ to be the gains of the four op-amps in the DDEMG circuit the simplified version of the LDIM transfer functions can be derived as

$$\mathcal{H}_{\text{db}}^{\text{simple}}(s) = \frac{A_b}{1 + A_b}, \quad \mathcal{H}_{\text{oa}}^{\text{simple}}(s) = -\frac{A_a A_s}{Z_a(1 + A_a)\left(1 + \frac{A_s}{Z_o}\right)}, \tag{S47}$$

$$\mathcal{H}_{\text{oc}}^{\text{simple}}(s) = -\frac{A_c A_s}{Z_c(1 + A_c)\left(1 + \frac{A_s}{Z_o}\right)}, \quad \mathcal{H}_{\text{od}}^{\text{simple}}(s) = -\frac{A_o}{1 + \frac{A_s}{Z_o}} \tag{S48}$$

where

$$A_s := \frac{A_o}{\frac{1}{Z_a} + \frac{1}{Z_c} + \frac{1}{Z_o}}.$$

The simplified model of (S47)–(S48) was used for the fault diagnosis demonstrations in this study.

## *F. LDO Regulator*

The influence flow model of the LDO is given by

$$\hat{V}(\omega) = \hat{\mathcal{H}}(\omega)\hat{V}(\omega) + \hat{\varepsilon}(\omega), \tag{S49}$$

where $\hat{V}(\omega) := [\hat{V}_{\text{X}}\ \hat{V}_{\text{A}}\ \hat{V}_{\text{B}}\ \hat{V}_{\text{Q}}\ \hat{V}_{\text{Y}}\ \hat{U}^\top]^\top$ with $\hat{U} := [\hat{i}_{w_1}\ \hat{i}_{f_1}\ \cdots\ \hat{i}_{w_5}\ \hat{i}_{f_5}]^\top$, $\hat{\mathcal{H}}(\omega)$ is a block transfer matrix of the form

$$\hat{\mathcal{H}}(\omega) := \begin{bmatrix} 0 & 0 & 0 & 0 & 0 & 0 \\ 0 & 0 & 0 & 0 & 0 & 0 \\ \hat{\mathcal{H}}_{\text{BX}} & \hat{\mathcal{H}}_{\text{BA}} & 0 & 0 & \hat{\mathcal{H}}_{\text{BY}} & \hat{\mathcal{H}}_{\text{BU}} \\ \hat{\mathcal{H}}_{\text{QX}} & \hat{\mathcal{H}}_{\text{QA}} & 0 & 0 & \hat{\mathcal{H}}_{\text{QY}} & \hat{\mathcal{H}}_{\text{QU}} \\ 0 & 0 & \hat{\mathcal{H}}_{\text{YB}} & \hat{\mathcal{H}}_{\text{YQ}} & 0 & 0 \\ 0 & 0 & 0 & 0 & 0 & 0 \end{bmatrix},$$

and $\hat{\varepsilon}(\omega) := [\hat{\varepsilon}_{\mathrm{X}}\ \hat{\varepsilon}_{\mathrm{A}}\ \hat{\varepsilon}_{\mathrm{B}}\ 0\ \hat{\varepsilon}_{\mathrm{Y}}\ \hat{\varepsilon}_{\mathrm{U}}^{\top}]^{\top}$ is the vector of unmeasured noise, partitioned conformally with $\hat{V}(\omega)$.

Similar to the OTA and DDEMG, the LDO also does not belong to the class of amplifiers considered in Section II. The small-signal noise equivalent circuit of the LDO is shown in Fig. S8. Using frequency domain circuit analysis on the small-signal noise equivalent circuit, the s-domain transfer functions can be derived as

$$\mathcal{H}_{QX}(s) = \frac{g_{m_1} r_{ds_5} b_1}{a_3 a_4 a_8} - \frac{g_{m_1} r_{ds_3} b_4}{a_1 a_5 a_6 a_7 a_8} + \frac{g_{m_1} r_{ds_5} b_2 b_4}{a_3 a_5 a_6 a_7 a_8} + \frac{g_{m_1} r_{ds_5} b_1 b_3 b_4}{a_3 a_4 a_6 a_7 a_8}, \tag{S50}$$

$$\mathcal{H}_{QA}(s) = -\frac{g_{m_5} r_{ds_5} b_1}{a_3 a_4 a_8} - \frac{g_{m_5} r_{ds_5} b_2 b_4}{a_3 a_5 a_6 a_7 a_8} - \frac{g_{m_5} r_{ds_5} b_1 b_3 b_4}{a_3 a_4 a_6 a_7 a_8}, \tag{S51}$$

$$\mathcal{H}_{QY}(s) = \frac{g_{m_2} r_{ds_5} b_1}{a_3 a_4 a_8} - \frac{g_{m_2} r_{ds_4}}{a_2 a_4 a_8} + \frac{g_{m_2} r_{ds_5} b_2 b_4}{a_3 a_5 a_6 a_7 a_8} - \frac{g_{m_2} r_{ds_4} b_3 b_4}{a_2 a_4 a_6 a_7 a_8} + \frac{g_{m_2} r_{ds_5} b_1 b_3 b_4}{a_3 a_4 a_6 a_7 a_8}, \tag{S52}$$

$$\mathcal{H}_{BX}(s) = -\frac{g_{m_1} r_{ds_3} a_{10}}{a_1 a_5 a_6 a_7} + \frac{g_{m_1} r_{ds_5} b_2 a_{10}}{a_3 a_5 a_6 a_7} + \frac{g_{m_1} r_{ds_5} b_1 b_3 a_{10}}{a_3 a_4 a_6 a_7} + a_{13} \mathcal{H}_{QX}, \tag{S53}$$

$$\mathcal{H}_{BA}(s) = -\frac{g_{m_5} r_{ds_5} b_2 a_{10}}{a_3 a_5 a_6 a_7} - \frac{g_{m_5} r_{ds_5} b_1 b_3 a_{10}}{a_3 a_4 a_6 a_7} + a_{13} \mathcal{H}_{QA}, \tag{S54}$$

$$\mathcal{H}_{BY}(s) = -\frac{g_{m_2} r_{ds_4} b_3 a_{10}}{a_2 a_4 a_6 a_7} + \frac{g_{m_2} r_{ds_5} b_1 b_3 a_{10}}{a_3 a_4 a_6 a_7} + \frac{g_{m_2} r_{ds_5} b_2 a_{10}}{a_3 a_5 a_6 a_7} + a_{13} \mathcal{H}_{QY}, \tag{S55}$$

$$\mathcal{H}_{YB}(s) = \frac{g_{m_7} R_2}{a_{11} a_{12}} \left( g_{m_{11}} Z_c(s) - 1 \right), \ \mathcal{H}_{YQ}(s) = \frac{g_{m_8} R_2}{a_{11} a_{12}} \left( g_{m_{11}} Z_c(s) - 1 \right), \tag{S56}$$

where $Z_c(s) := R_c + \dfrac{1}{sC_c}$ and

$$\begin{aligned}
a_1 =& 1 + \frac{r_{ds_3}}{r_{ds_1}} + \frac{r_{ds_3}}{R_a}, \qquad a_2 = 1 + \frac{r_{ds_4}}{r_{ds_2}} + \frac{r_{ds_4}}{R_b}, \qquad a_3 = 1 + g_{m_1} r_{ds_5} + g_{m_2} r_{ds_5} + \frac{r_{ds_5}}{r_{ds_1}} + \frac{r_{ds_5}}{r_{ds_2}}, \\
b_1 =& \frac{g_{m_2} r_{ds_4}}{a_2} + \frac{r_{ds_4}}{a_2 r_{ds_2}}, \qquad a_4 = 1 - \frac{b_1 r_{ds_5}}{a_3 r_{ds_2}}, \qquad b_2 = \frac{r_{ds_3}}{a_1 r_{ds_1}} + \frac{g_{m_1} r_{ds_3}}{a_1}, \qquad a_5 = 1 - \frac{r_{ds_5} b_2}{a_3 r_{ds_1}}, \\
b_3 =& \frac{r_{ds_5} b_2}{a_3 r_{ds_2} a_5}, \qquad a_6 = 1 - \frac{r_{ds_5} b_1 b_3}{a_3 r_{ds_1} a_4}, \qquad b_5 = \frac{R_b}{R_a + R_b}, \qquad b_6 = \frac{R_a}{R_a + R_b}, \\
a_7 =& 1 + \frac{g_{m_3} r_{ds_3} b_5}{a_1 a_5 a_6} - \frac{r_{ds_3} b_5}{a_1 a_5 a_6 R_a} + \frac{g_{m_4} r_{ds_4} b_3 b_5}{a_2 a_4 a_6} - \frac{b_3 r_{ds_4} b_5}{a_2 a_4 a_6 R_b}, \\
b_4 =& - \frac{g_{m_4} r_{ds_4} b_5}{a_2 a_4} + \frac{r_{ds_4} b_5}{a_2 a_4 R_b} + \frac{r_{ds_5} b_1}{a_3 r_{ds_1} a_4}, \\
a_8 =& 1 + \frac{g_{m_4} r_{ds_4} b_6}{a_2 a_4} - \frac{r_{ds_4} b_6}{a_2 a_4 R_b} + \frac{b_6}{a_7} \left( \frac{g_{m_3} r_{ds_3} b_4}{a_1 a_5 a_6} - \frac{r_{ds_3} b_4}{a_1 a_5 a_6 R_a} + \frac{g_{m_4} r_{ds_4} b_3 b_4}{a_2 a_4 a_6} - \frac{b_3 r_{ds_4} b_4}{a_2 a_4 a_6 R_b} \right), \\
a_9 =& 1 + g_{m_9} r_{ds_9} + \frac{r_{ds_9}}{r_{ds_{10}}}, \qquad a_{10} = -\frac{g_{m_{10}} r_{ds_9}}{a_9}, \qquad a_{11} = 1 + Z_c(s) \left( \frac{1}{r_{ds_7}} + \frac{1}{r_{ds_8}} \right), \\
a_{12} =& 1 - (R_1 + R_2) \left[ \frac{1}{a_{11}} \left( \frac{1}{Z_c(s)} - g_{m_{11}} \right) - \frac{1}{r_{ds_{11}}} - \frac{1}{Z_c(s)} \right], \\
a_{13} =& \frac{a_{10} b_6}{a_7} \left( -\frac{g_{m_3} r_{ds_3}}{a_1 a_5 a_6} + \frac{r_{ds_3}}{a_1 a_5 a_6 R_a} - \frac{g_{m_4} r_{ds_4} b_3}{a_2 a_4 a_6} + \frac{b_3 r_{ds_4}}{a_2 a_4 a_6 R_b} \right).
\end{aligned}$$

Moreover, the transfer matrix blocks $\hat{\mathcal{H}}_{\mathrm{QU}}$ and $\hat{\mathcal{H}}_{\mathrm{BU}}$ can be obtained as shown below

$$\hat{\mathcal{H}}_{\mathrm{QU}} = \begin{bmatrix} \hat{\mathcal{H}}_{\mathrm{Qi}_{\mathrm{w}_1}} & \hat{\mathcal{H}}_{\mathrm{Qi}_{\mathrm{f}_1}} & \hat{\mathcal{H}}_{\mathrm{Qi}_{\mathrm{w}_2}} & \hat{\mathcal{H}}_{\mathrm{Qi}_{\mathrm{f}_2}} & \cdots & \hat{\mathcal{H}}_{\mathrm{Qi}_{\mathrm{w}_5}} & \hat{\mathcal{H}}_{\mathrm{Qi}_{\mathrm{f}_5}} \end{bmatrix}, \tag{S57}$$

$$\hat{\mathcal{H}}_{\mathrm{BU}} = \begin{bmatrix} \hat{\mathcal{H}}_{\mathrm{Bi}_{\mathrm{w}_1}} & \hat{\mathcal{H}}_{\mathrm{Bi}_{\mathrm{f}_1}} & \hat{\mathcal{H}}_{\mathrm{Bi}_{\mathrm{w}_2}} & \hat{\mathcal{H}}_{\mathrm{Bi}_{\mathrm{f}_2}} & \cdots & \hat{\mathcal{H}}_{\mathrm{Bi}_{\mathrm{w}_5}} & \hat{\mathcal{H}}_{\mathrm{Bi}_{\mathrm{f}_5}} \end{bmatrix}, \tag{S58}$$

where

$$\hat{\mathcal{H}}_{\mathrm{Qi_{w_1}}} = \hat{\mathcal{H}}_{\mathrm{Qi_{f_1}}} = \frac{r_{ds5}b_1}{a_3a_4a_8} + \frac{r_{ds5}b_1b_3b_4}{a_3a_4a_6a_7a_8} + \frac{r_{ds5}b_2b_4}{a_3a_5a_6a_7a_8} - \frac{r_{ds3}b_4}{a_1a_5a_6a_7a_8}, \tag{S59}$$

$$\hat{\mathcal{H}}_{\mathrm{Qi_{w_2}}} = \hat{\mathcal{H}}_{\mathrm{Qi_{f_2}}} = \frac{r_{ds5}b_1}{a_3a_4a_8} - \frac{r_{ds4}}{a_2a_4a_8} + \frac{r_{ds5}b_1b_3b_4}{a_3a_4a_6a_7a_8} - \frac{r_{ds4}b_3b_4}{a_2a_4a_6a_7a_8} + \frac{r_{ds5}b_2b_4}{a_3a_5a_6a_7a_8}, \tag{S60}$$

$$\hat{\mathcal{H}}_{\mathrm{Qi_{w_3}}} = \hat{\mathcal{H}}_{\mathrm{Qi_{f_3}}} = -\frac{r_{ds3}b_4}{a_1a_5a_6a_7a_8}, \tag{S61}$$

$$\hat{\mathcal{H}}_{\mathrm{Qi_{w_4}}} = \hat{\mathcal{H}}_{\mathrm{Qi_{f_4}}} = -\frac{r_{ds4}}{a_2a_4a_8} - \frac{r_{ds4}b_3b_4}{a_2a_4a_6a_7a_8}, \tag{S62}$$

$$\hat{\mathcal{H}}_{\mathrm{Qi_{w_5}}} = \hat{\mathcal{H}}_{\mathrm{Qi_{f_5}}} = -\frac{r_{ds5}b_1}{a_3a_4a_8} - \frac{r_{ds5}b_1b_3b_4}{a_3a_4a_6a_7a_8} - \frac{r_{ds5}b_2b_4}{a_3a_5a_6a_7a_8}, \tag{S63}$$

$$\hat{\mathcal{H}}_{\mathrm{Bi_{w_1}}} = \hat{\mathcal{H}}_{\mathrm{Bi_{f_1}}} = \frac{r_{ds5}b_1b_3a_{10}}{a_3a_4a_6a_7} + \frac{r_{ds5}b_2a_{10}}{a_3a_5a_6a_7} - \frac{r_{ds3}a_{10}}{a_1a_5a_6a_7} + \frac{r_{ds5}b_1a_{13}}{a_3a_4a_8} + \frac{r_{ds5}b_1b_3b_4a_{13}}{a_3a_4a_6a_7a_8} + \frac{r_{ds5}b_2b_4a_{13}}{a_3a_5a_6a_7a_8}, \tag{S64}$$

$$\begin{aligned}\hat{\mathcal{H}}_{\mathrm{Bi_{w_2}}} = \hat{\mathcal{H}}_{\mathrm{Bi_{f_2}}} =& \frac{r_{ds5}b_1b_3a_{10}}{a_3a_4a_6a_7} - \frac{r_{ds4}b_3a_{10}}{a_2a_4a_6a_7} + \frac{r_{ds5}b_2a_{10}}{a_3a_5a_6a_7} + \frac{r_{ds5}b_1a_{13}}{a_3a_4a_8} - \frac{r_{ds4}a_{13}}{a_2a_4a_8} + \frac{r_{ds5}b_1b_3b_4a_{13}}{a_3a_4a_6a_7a_8} \\ &- \frac{r_{ds4}b_3b_4a_{13}}{a_2a_4a_6a_7a_8} + \frac{r_{ds5}b_2b_4a_{13}}{a_3a_5a_6a_7a_8},\end{aligned} \tag{S65}$$

$$\hat{\mathcal{H}}_{\mathrm{Bi_{w_3}}} = \hat{\mathcal{H}}_{\mathrm{Bi_{f_3}}} = -\frac{r_{ds3}a_{10}}{a_1a_5a_6a_7} - \frac{r_{ds3}b_4a_{13}}{a_1a_5a_6a_7a_8} - \frac{r_{ds3}b_4a_{13}}{a_1a_5a_6a_7a_8}, \tag{S66}$$

$$\hat{\mathcal{H}}_{\mathrm{Bi_{w_4}}} = \hat{\mathcal{H}}_{\mathrm{Bi_{f_4}}} = -\frac{r_{ds4}b_3a_{10}}{a_2a_4a_6a_7} - \frac{r_{ds4}a_{13}}{a_2a_4a_8} - \frac{r_{ds4}b_3b_4a_{13}}{a_2a_4a_6a_7a_8}, \tag{S67}$$

$$\hat{\mathcal{H}}_{\mathrm{Bi_{w_5}}} = \hat{\mathcal{H}}_{\mathrm{Bi_{f_5}}} = -\frac{r_{ds5}b_1b_3a_{10}}{a_3a_4a_6a_7} - \frac{r_{ds5}b_2a_{10}}{a_3a_5a_6a_7} - \frac{r_{ds5}b_1a_{13}}{a_3a_4a_8} - \frac{r_{ds5}b_1b_3b_4a_{13}}{a_3a_4a_6a_7a_8} - \frac{r_{ds5}b_2b_4a_{13}}{a_3a_5a_6a_7a_8}. \tag{S68}$$

Comparison of the frequency response of each of the transfer functions with the AC simulation results for the LDO is shown in Fig. S9.

## *G. Hardware Circuit*

As described in the main article, the LDIM of the hardware circuit can be derived as

$$\begin{bmatrix} \hat{V}_1 \\ \hat{V}_2 \\ \hat{V}_3 \\ \hat{V}_4 \end{bmatrix} = \begin{bmatrix} 0 & 0 & 0 & 0 \\ 0 & 0 & 0 & 0 \\ \hat{\mathcal{H}}_{31} & \hat{\mathcal{H}}_{32} & 0 & 0 \\ 0 & 0 & \hat{\mathcal{H}}_{43} & 0 \end{bmatrix} \begin{bmatrix} \hat{V}_1 \\ \hat{V}_2 \\ \hat{V}_3 \\ \hat{V}_4 \end{bmatrix} + \begin{bmatrix} \hat{\varepsilon}_1 \\ \hat{\varepsilon}_2 \\ \hat{\varepsilon}_3 \\ \hat{\varepsilon}_4 \end{bmatrix}. \tag{S69}$$

Using the modeling approach presented in main article, the s-domain transfer functions can be obtained as

$$\mathcal{H}_{31}(s) = H_2(s)\mathcal{Z}_2(s),\ \mathcal{H}_{32}(s) = H_4(s)\mathcal{Z}_4(s),\ \text{and } \mathcal{H}_{43}(s) = H_5(s)\mathcal{Z}_5(s),$$

where

$$\begin{aligned}
H_2(s) =& \frac{\mathcal{C}_2(s)}{1 + T_2(s) + T_4(s)},\ H_4(s) = \frac{\mathcal{C}_4(s)}{1 + T_2(s) + T_4(s)},\ \mathcal{C}_2(s) = -\frac{Z_{o3}(s)g_{m_2}}{M_{\alpha_2}(s)},\ \mathcal{C}_4(s) = -\frac{Z_{o3}(s)g_{m_4}}{M_{\alpha_4}(s)}, \\
H_5(s) =& \frac{\mathcal{C}_5(s)}{1 + T_5(s)},\ \mathcal{C}_5(s) = -\frac{Z_{o5}(s)g_{m_5}}{M_{\alpha_5}(s)},\ T_5(s) = \frac{Z_{o5}(s)}{r_{ds_5}M_{\alpha_5}(s)},\ M_{\alpha_5}(s) = 1 + g_{m_5}Z_{s_5}(s) + \frac{Z_{s_5}(s)}{r_{ds_5}}, \\
T_2(s) =& \frac{Z_{o3}(s)}{r_{ds_2}M_{\alpha_2}(s)},\ M_{\alpha_2}(s) = 1 + g_{m_2}Z_{s_2}(s) + \frac{Z_{s_2}(s)}{r_{ds_2}},\ Z_{s_2}(s) = \frac{R_8}{sC_3R_8 + 1},\ Z_{o_5}(s) = R_3 \\
T_4(s) =& \frac{Z_{o3}(s)}{r_{ds_4}M_{\alpha_4}(s)},\ M_{\alpha_4}(s) = 1 + g_{m_4}Z_{s_4}(s) + \frac{Z_{s_4}(s)}{r_{ds_4}},\ Z_{s_4}(s) = \frac{R_{18}}{sC_6R_{18} + 1},\ Z_{s_5}(s) = \frac{R_4}{sC_1R_4 + 1},
\end{aligned}$$

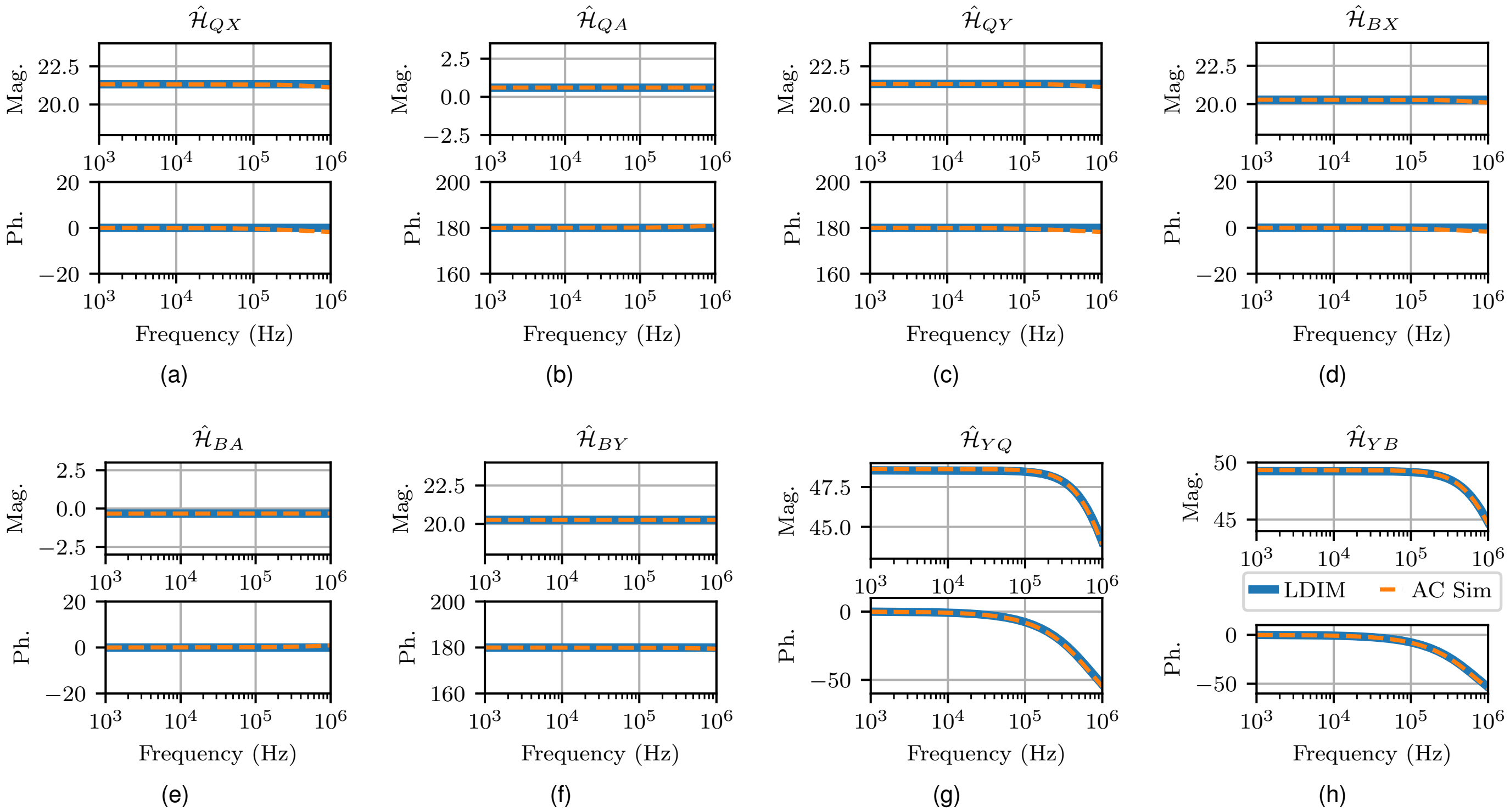


Fig. S9. Comparison of frequency response of LDIM transfer functions with AC simulation results of the LDO. Here magnitudes are in dB and phases are in degrees.

$$
\begin{aligned}
Z_{o3}(s) =& R_7 \parallel \left[ R_5 + \frac{sC_2R_1R_2R_6 + R_1R_6 + R_2R_6}{sC_2R_6(R_1 + R_2) + sC_2R_1R_2 + R_1 + R_2} \right], \\
\mathcal{Z}_2(s) =& \frac{sC_4R_9R_{10}R_{12}}{\left[ \begin{array}{c} sC_4(R_9R_{10}R_{11} + R_9R_{10}R_{12} + R_{10}R_{11}R_{12} + R_9R_{11}R_{12}) \\ + R_9R_{11} + R_9R_{12} + R_{10}R_{11} + R_{10}R_{12} \end{array} \right]}, \\
\mathcal{Z}_4(s) =& \frac{sC_7R_{17}R_{19}R_{21}}{\left[ \begin{array}{c} sC_7(R_{17}R_{19}R_{20} + R_{17}R_{19}R_{21} + R_{19}R_{20}R_{21} + R_{17}R_{20}R_{21}) \\ + R_{17}R_{20} + R_{17}R_{21} + R_{19}R_{20} + R_{19}R_{21} \end{array} \right]}, \\
\mathcal{Z}_5(s) =& \frac{sC_2R_1R_2R_6}{\left[ \begin{array}{c} sC_2(R_1R_2R_5 + R_1R_2R_6 + R_2R_5R_6 + R_1R_5R_6) \\ + R_1R_5 + R_1R_6 + R_2R_5 + R_2R_6 \end{array} \right]}.
\end{aligned}
$$

## S.III. Simulation Details

In this section, we provide additional details of the simulations performed for the results in the main article. All the simulations were performed in Cadence Spectre using a 45-nm process design kit from NCSU [3].

### *A. AC Simulation Details*

To establish a baseline for verifying the derived LDIMs, we performed AC simulations on the circuits under test (CUTs). The frequency response of individual stages was extracted by injecting AC test signals at intermediate nodes and recording the resulting magnitude and phase. For interconnected stages featuring

TABLE SI
EIGHT-STAGE AMPLIFIER CIRCUIT PARAMETERS

| **Param.** | **Value** | **Param.** | **Value** | **Param.** | **Value** |
|---|---|---|---|---|---|
| $L_0$ | 760 pH | $L_5$ | 980 pH | $W/L$ | 1/0.045 $\mu$m |
| $L_1$ | 925 pH | $L_6$ | 535 pH | $C_{DC}$ | 950 fF |
| $L_2$ | 590 pH | $L_7$ | 400 pH | $R_{vg} = R_{out}$ | 1.5 k$\Omega$ |
| $L_3$ | 750 pH | $L_8$ | 1.2 nH | $V_{DD}$ | 1.5 V |
| $L_4$ | 900 pH | $C_0$ | 690 fF | $V_{SS}$ | 0.85 V |

parallel signal paths or feedback loops, the relevant paths were opened to isolate the target stage while maintaining the circuit's quiescent operating point.

## *B. Transient Noise Simulation Details*

Transient noise simulations were conducted to generate the time-series data required for data-driven network reconstruction, system identification, and fault diagnosis. Although the noise contributions from passive components were omitted during the theoretical LDIM derivations for mathematical simplicity, all circuit elements, including both transistors and passives, were modeled with full noise profiles in Cadence. This comprehensive approach ensures that the generated dataset accurately captures the physical non-idealities inherent in real-world systems. Below are the transient noise simulation settings used for different CUTs.

*1) Eight-stage Amplifier:* The eight-stage amplifier circuit was simulated twice to generate two different datasets that cover different ranges of frequencies. The first simulation was performed for a duration of $0.25$ $\mu$s with a maximum transient noise frequency of $1$ THz to cover frequency range from $4$ MHz to $1$ THz. The second simulation was performed for a duration of $0.05$ $\mu$s with a maximum transient noise frequency of $10$ THz to cover frequency range from $20$ MHz to $10$ THz. The two datasets were obtained to cover the combined frequency range from $4$ MHz to $10$ THz. Note that the same coverage could have been achieved by performing a single simulation with duration of $0.25$ $\mu$s with a maximum transient noise frequency of $10$ THz. However, performing a long duration simulation with such high frequency leads to excessive memory requirements. Therefore, we relied on separate simulations with sensible duration and maximum frequencies.

The schematic of the simulation model for the eight stage amplifier is given in Fig. 5(a) of the main article. The device sizes and component values of the eight stage amplifier are given in Table SI.

*2) MSTA-TIA:* For the MSTA-TIA circuit we performed a simulation for a duration of $0.1$ s with a maximum transient noise frequency of $10$ MHz to cover frequency range from $10$ Hz to $10$ MHz.

*3) S-TIA:* We performed three separate simulations for the S-TIA circuit to cover a total frequency range from $100$ Hz to $100$ THz. The first simulation was performed for a duration of $0.01$ s with maximum transient noise frequency of $100$ MHz, second simulation was performed for a duration of $1$ $\mu$s with maximum transient noise frequency of $1$ THz, and third simulation was performed with a duration of $0.01$ $\mu$s with maximum transient noise frequency of $100$ THz.

*4) OTA:* The five-transistor OTA was simulated for a duration of $0.01$ s with maximum transient noise frequency of $100$ MHz.

*5) Double Differential EMG Measurement Circuit:* To achieve frequency coverage across the entire band of interest, we performed two transient-noise simulations for each instantiation of the DDEMG circuit. The first, of $100$ s duration with a maximum transient-noise frequency of $5$ kHz, resolves the low-frequency behavior, while the second, of $10$ s duration with a maximum transient-noise frequency of $50$ kHz, extends coverage to higher frequencies. The two datasets together span the frequency band considered in the analysis. The schematic of the simulation model for the DDEMG measurement circuit is shown in Fig. 14 of the main article. The device sizes and component values used in the simulation model are listed in Table SII.

TABLE SII
DOUBLE DIFFERENTIAL EMG MEASUREMENT CIRCUIT PARAMETERS

| Param. | Value | Param. | Value | Param. | Value | Param. | Value | Param. | Value |
|---|---|---|---|---|---|---|---|---|---|
| $W_1/L_1$ | 28/1.2 $\mu$m | $W_2/L_2$ | 28/1.2 $\mu$m | $W_3/L_3$ | 17/1.2 $\mu$m | $W_4/L_4$ | 17/1.2 $\mu$m | $W_5/L_5$ | 14/1.2 $\mu$m |
| $W_6/L_6$ | 7/1.2 $\mu$m | $W_7/L_7$ | 33/1.2 $\mu$m | $W_8/L_8$ | 75/1.2 $\mu$m | $W_9/L_9$ | 28/1.2 $\mu$m | $W_{10}/L_{10}$ | 28/1.2 $\mu$m |
| $W_{11}/L_{11}$ | 17/1.2 $\mu$m | $W_{12}/L_{12}$ | 17/1.2 $\mu$m | $W_{13}/L_{13}$ | 14/1.2 $\mu$m | $W_{14}/L_{14}$ | 7/1.2 $\mu$m | $W_{15}/L_{15}$ | 35/1.2 $\mu$m |
| $W_{16}/L_{16}$ | 20/1.2 $\mu$m | $W_{17}/L_{17}$ | 28/1.2 $\mu$m | $W_{18}/L_{18}$ | 28/1.2 $\mu$m | $W_{19}/L_{19}$ | 17/1.2 $\mu$m | $W_{20}/L_{20}$ | 17/1.2 $\mu$m |
| $W_{21}/L_{21}$ | 14/1.2 $\mu$m | $W_{22}/L_{22}$ | 7/1.2 $\mu$m | $W_{23}/L_{23}$ | 35/1.2 $\mu$m | $W_{24}/L_{24}$ | 20/1.2 $\mu$m | $W_{25}/L_{25}$ | 28/1.2 $\mu$m |
| $W_{26}/L_{26}$ | 28/1.2 $\mu$m | $W_{27}/L_{27}$ | 17/1.2 $\mu$m | $W_{28}/L_{28}$ | 17/1.2 $\mu$m | $W_{29}/L_{29}$ | 38/1.2 $\mu$m | $W_{30}/L_{30}$ | 7/1.2 $\mu$m |
| $W_{31}/L_{31}$ | 33/1.2 $\mu$m | $W_{32}/L_{32}$ | 17.5/1.45 $\mu$m | $W_{33}/L_{33}$ | 15/1.2 $\mu$m | $W_{34}/L_{34}$ | 15/1.2 $\mu$m | $W_{35}/L_{35}$ | 15/1.2 $\mu$m |
| $R_{1A}$ | 2.3 k$\Omega$ | $C_{1A}$ | 3.5 pF | $R_{2A}$ | 190 k$\Omega$ | $C_{2A}$ | 4 pF | $R_{34}$ | 100 $\Omega$ |
| $R_{1B}$ | 2.3 k$\Omega$ | $C_{1B}$ | 3.5 pF | $R_{2B}$ | 190 k$\Omega$ | $C_{2B}$ | 4 pF | $R_{35}$ | 100 $\Omega$ |
| $R_{1C}$ | 2.3 k$\Omega$ | $C_{1C}$ | 3.5 pF | $R_{2C}$ | 190 k$\Omega$ | $C_{2C}$ | 4 pF | $R_{36}$ | 100 $\Omega$ |
| $R_{1P}$ | 2.3 k$\Omega$ | $C_{1P}$ | 3.5 pF | $R_{2P}$ | 190 k$\Omega$ | $C_{2P}$ | 4 pF | $V_{DD} = -V_{SS}$ | 2.5 V |
| $R_a$ | 1 k$\Omega$ | $C_a$ | 10 $\mu$F | $R_c$ | 1 k$\Omega$ | $C_c$ | 10 $\mu$F | $R_o$ | 10 k$\Omega$ |
| $C_o$ | 32 nF | $R_{g_1}$ | 1 k$\Omega$ | $R_{g_2}$ | 1 k$\Omega$ | $R_{g_3}$ | 1 k$\Omega$ | $V_{GG}$ | $-1$ V |

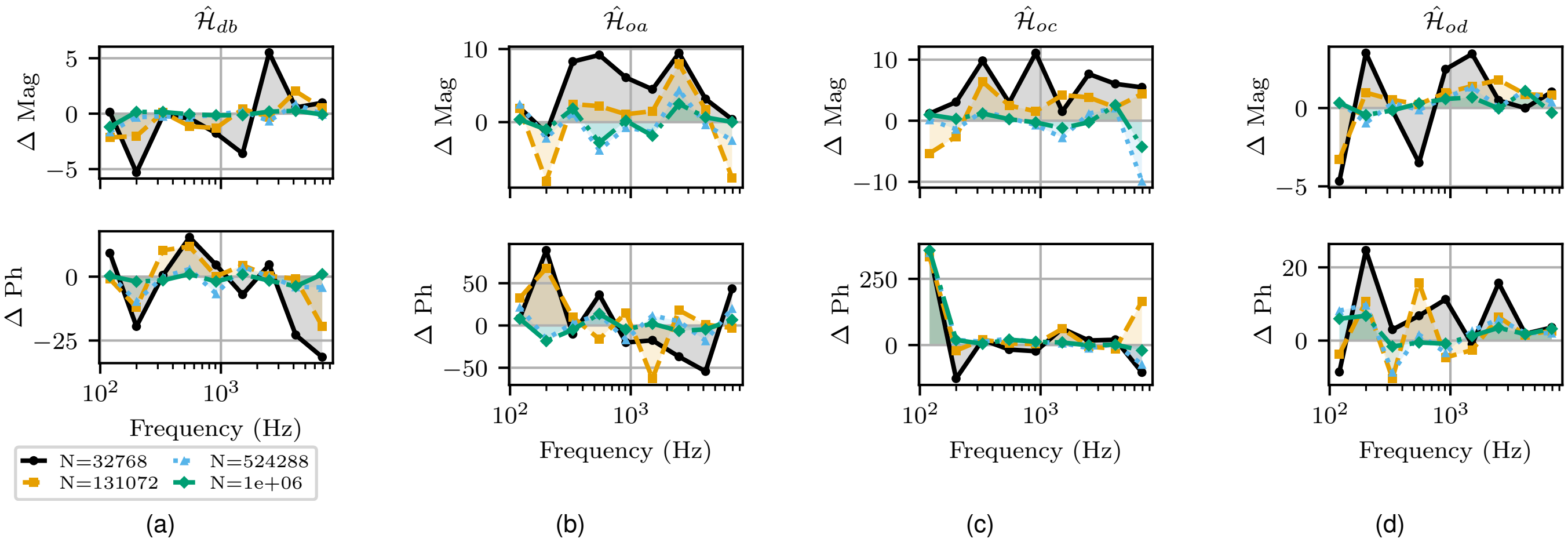


Fig. S10. Estimation error at different sample sizes for the DDEMG network showing reducing error variance with increasing sample size.

*6) LDO Regulator:* The LDO was simulated for a duration of $0.01$ s with maximum transient noise frequency of $10$ MHz.

## S.IV. ROBUSTNESS OF ESTIMATION AND RECONSTRUCTION

### *A. Estimation Robustness*

Measurement imperfections and dataset size affect the quality of the estimated frequency response. To quantify these effects, we conducted experiments sweeping the sample count and the SNR of the time-series voltages. Fig. S10 shows the magnitude and phase error between the estimated frequency response and the AC simulation results for different dataset lengths. As expected, the variance of the error across frequency decreases with increasing sample count. Fig. S11 shows the corresponding error curves for different SNR levels, with independent measurement noise added per channel at a fixed sample size. The error variance is nearly constant at high SNR ($15$–$30$ dB), whereas both the variance and the bias of the error grow as the SNR decreases to lower values ($0$ and $-15$ dB).

In the above discussion, the effects of sample size and SNR were analyzed for the frequency range of 100 Hz to 10 kHz. Next, we present results for the 1 Hz to 100 Hz frequency band. Note that these analyses were conducted separately because the transient noise simulation data were generated for two distinct frequency ranges. The results are shown in Fig. S12 and Fig. S13. It can be observed that both plots exhibit trends consistent with those reported above. The error variance is nearly invariant at high SNRs (15–30 dB), whereas both the variance and the bias of the error grow as the SNR decreases to

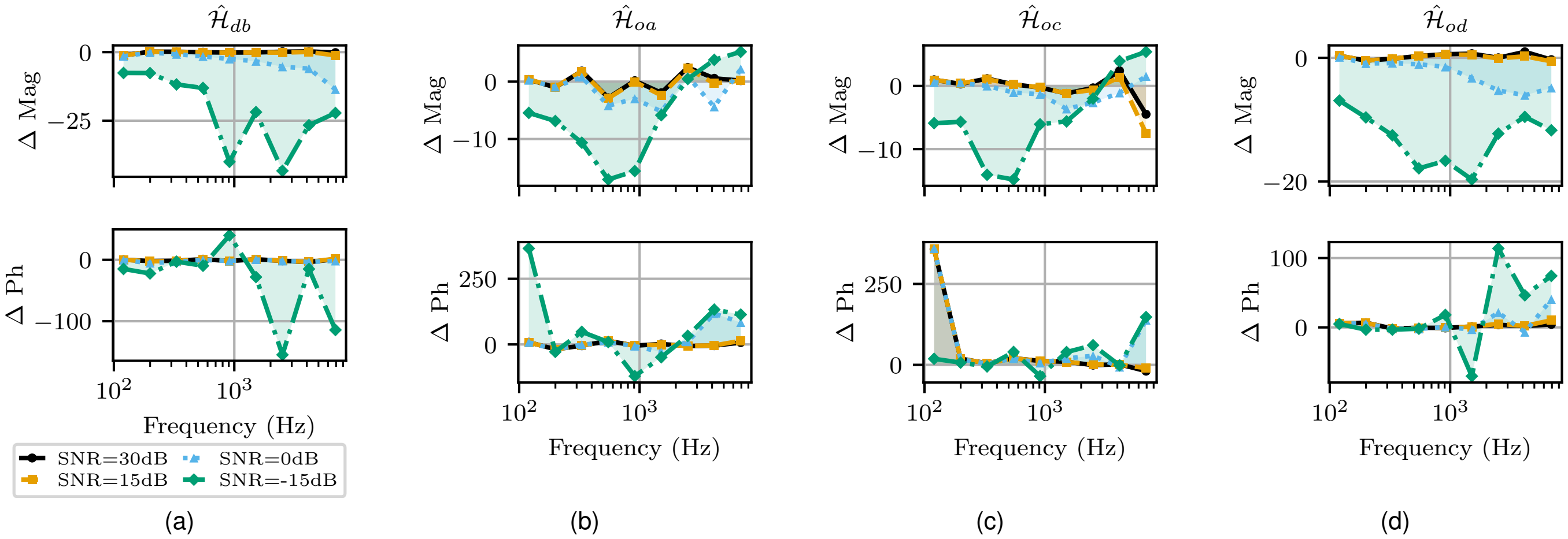


Fig. S11. Estimation error at different SNR levels for the DDEMG network showing similar error variance for large enough SNR (30 dB and 15 dB) and increasing error variance with decreasing SNR at lower SNRs.

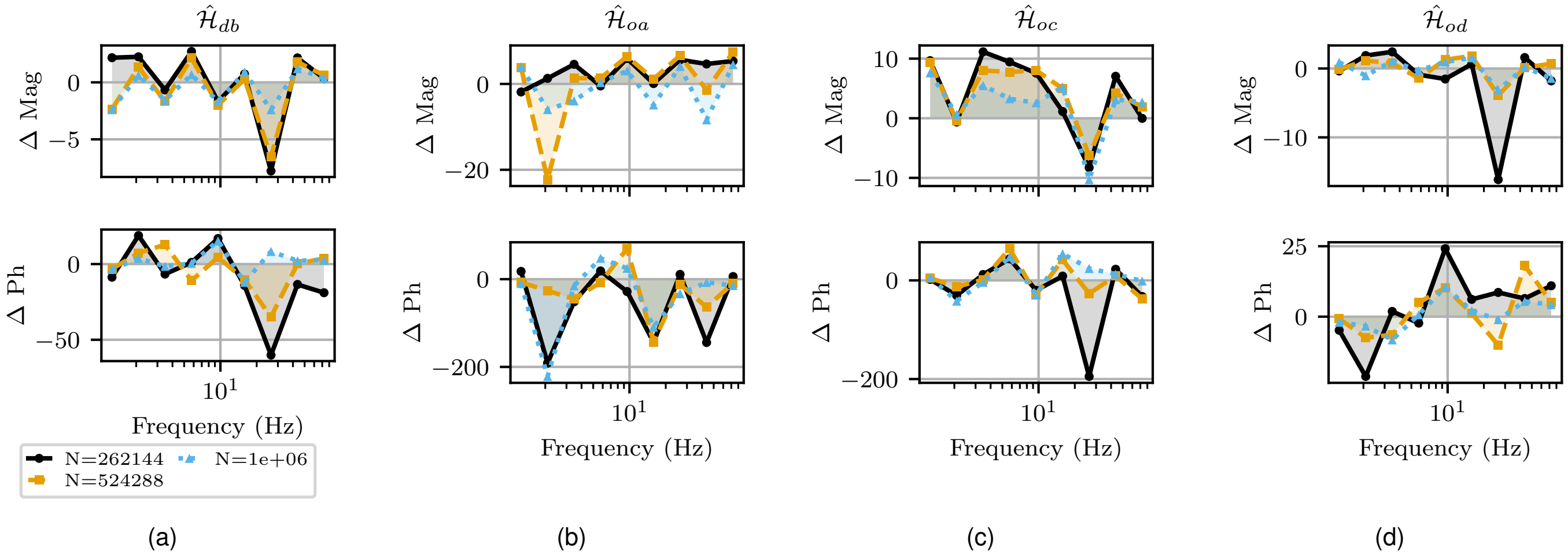


Fig. S12. Estimation error at different sample sizes for the DDEMG network at lower frequencies (1 Hz – 100 Hz).

lower values (0 and -15 dB). Moreover, the error variance across frequencies consistently decreases with an increasing sample count.

## *B. Robustness and Threshold Sensitivity of Reconstruction*

In the following, we assess the robustness of the Wiener-filter-based PC algorithm to measurement noise, using the DDEMG circuit (see Fig. 14) as the test case. To emulate measurement noise, we added independent white Gaussian noise to each of the time-series voltage data obtained from the DDEMG transient-noise simulation, sweeping the noise power to control the signal-to-noise ratio (SNR). Here, SNR is defined as the ratio of the signal power to the added measurement-noise power, evaluated per node. Fig. S14(a) shows the reconstruction accuracy versus SNR at a fixed sample size of $10^6$. The algorithm attains accurate reconstruction for SNR down to $25$ dB, below which the accuracy degrades as the measurement noise begins to dominate. The degradation is expected and provides a practical guideline for the minimum measurement SNR required in a deployment of the method. Another measurement-related imperfection is correlation between the measurement noises. To test the robustness of the reconstruction to correlated measurement noise, we added equicorrelated noise to the node time-series voltage data, sweeping both the correlation coefficient and the noise power. The reconstruction metrics for different

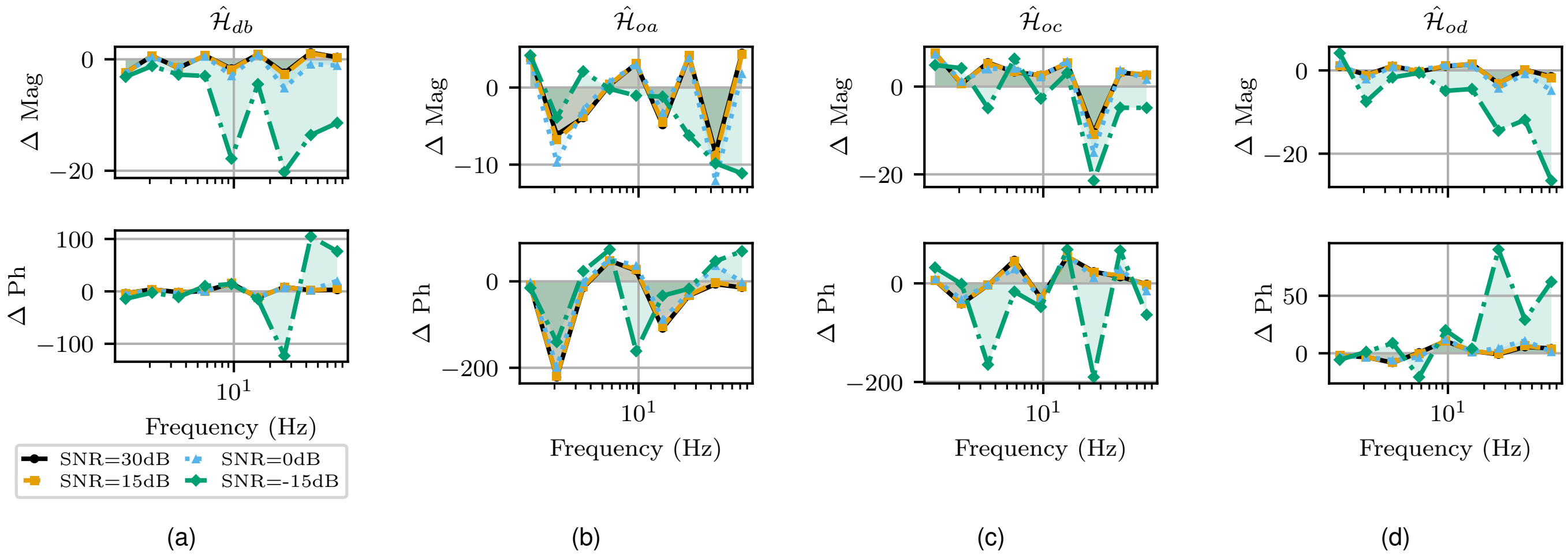



Fig. S13. Estimation error at different SNR levels for the DDEMG network at lower frequencies (1 Hz – 100 Hz).

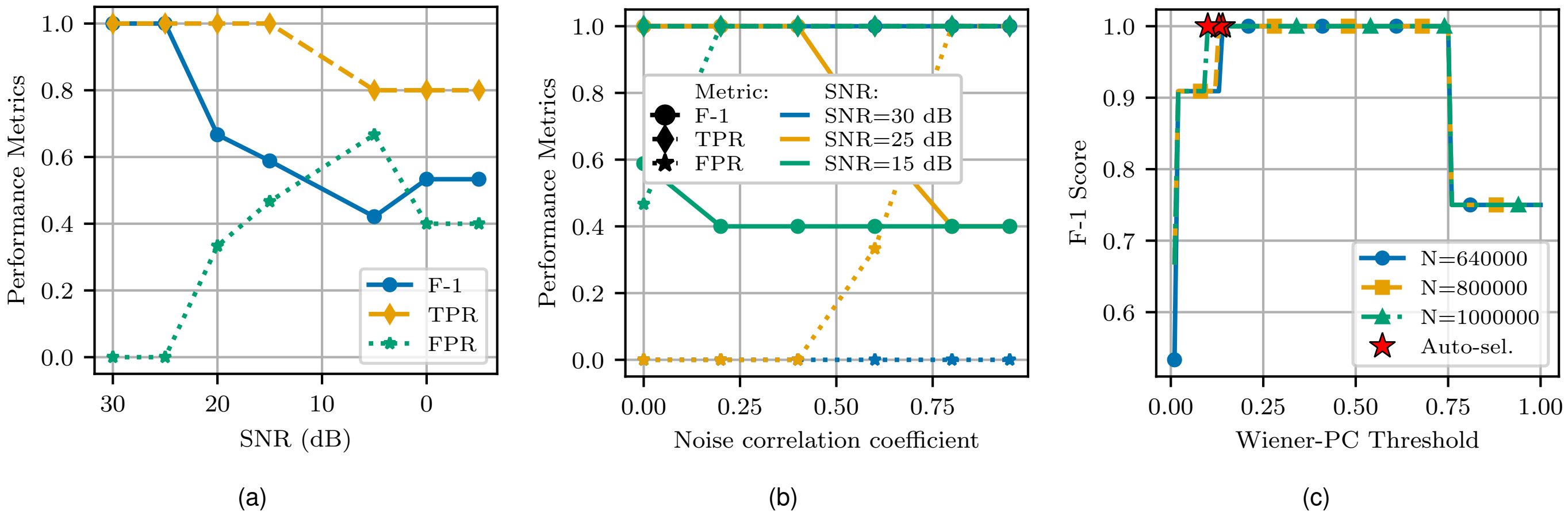



Fig. S14. Performance metrics for network reconstruction of DDEMG network with (a) different SNR levels of the time series data and (b) different correlation level of measurement noise. (c) Threshold sensitivity of Wiener-PC reconstruction algorithm with auto-selected thresholds marked.

correlation values at three SNR levels are shown in Fig. S14(b). At high SNR ($30$ dB) the correlation has negligible effect on reconstruction accuracy, whereas as the SNR decreases the degradation due to correlation becomes more pronounced. This is expected, since the spurious dependence induced by correlated noise is more readily masked by the signal at high SNR.

The threshold chosen for the conditional-independence test on the estimated Wiener filters is an important parameter that governs the performance of the reconstruction algorithm. To characterize the threshold sensitivity, we sweep the threshold of the Wiener-PC algorithm and plot the reconstruction accuracy for several sample sizes on the DDEMG circuit. Fig. S14(c) shows the reconstruction quality in terms of F-1 score as a function of the threshold at each sample size. A wide plateau of threshold values yields accurate reconstruction. The sparsity-based auto-selected threshold [4], marked in the figure, lands within the plateau near its lower edge.

## S.V. Hardware Setup Description

The experimental setup is shown in Fig. S15. The setup consists of the following subsystems that were used for power supply, signal amplification, and data acquisition purpose:

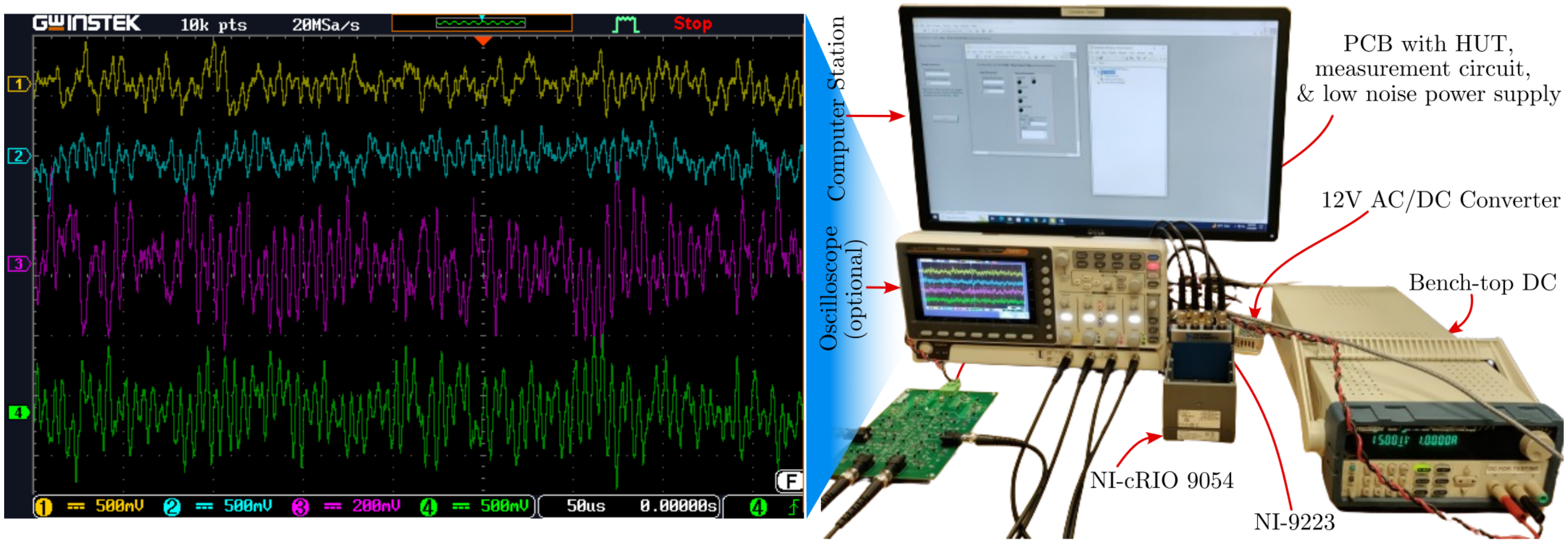


Fig. S15. Experimental setup with HUT, measurement and display equipment, and data acquisition system showing a sample waveform of the recorded time series voltage samples on an oscilloscope

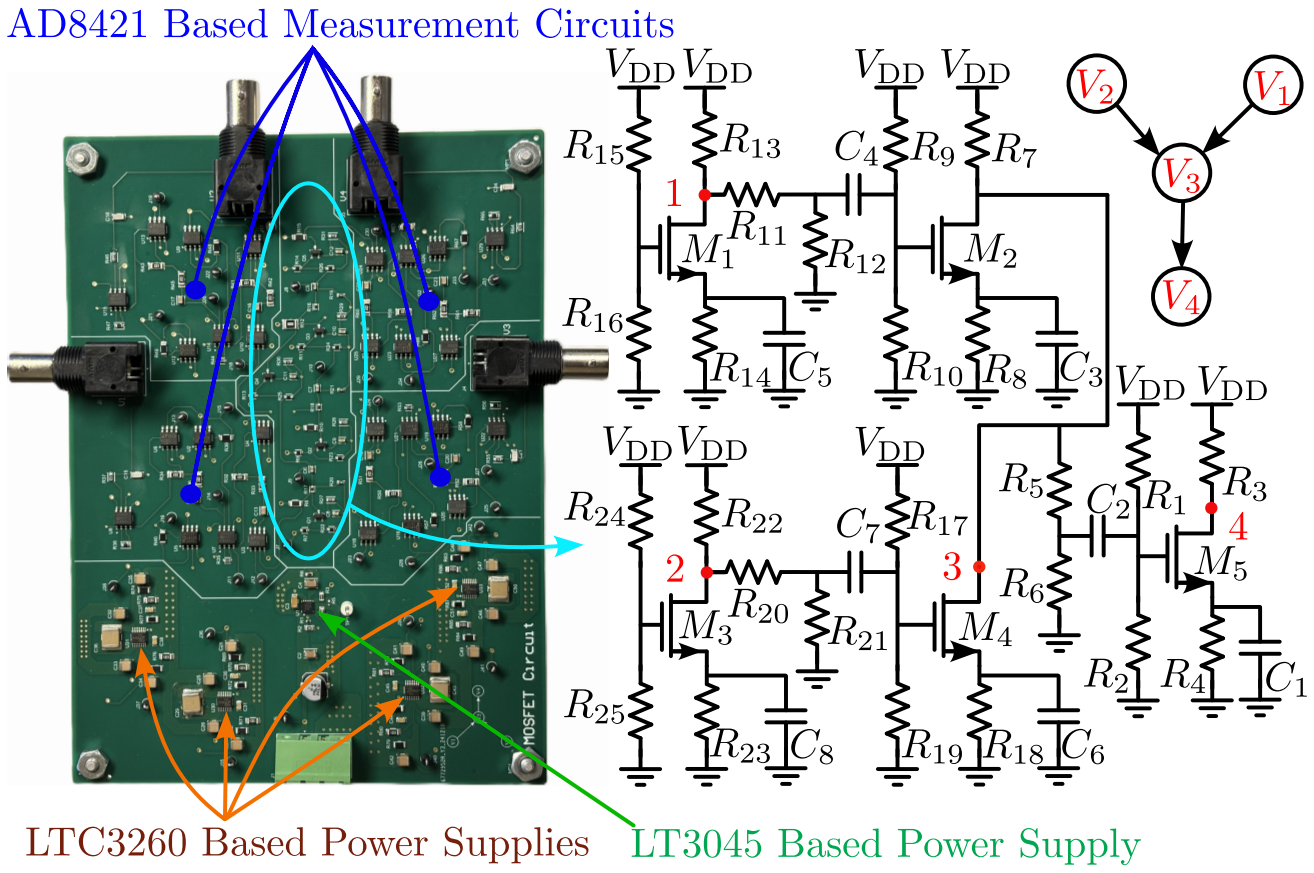


Fig. S16. PCB implementation with HUT, low-noise power supply, and measurement circuit. The schematic of the implemented circuit under study and its underlying graphical structure are shown.

- a computer station with LabVIEW 2021,
- an NI-cRIO 9054 equipped with dual Intel Atom E3805 1.33 GHz cores, and Xilinx Artix-7 A100T FPGA,
- an NI-9223 module with following specifications: Four $\pm 10$ V isolated analog input channels, 16-bit simultaneous sampling of all channels at maximum 1 MS/s rate,
- a 600 W Multi-Range 150 V/10 A bench-top DC Power Supply (Model 9206) from BK Precision,
- a 12 V 50 W AC/DC Converter (LRS-50-12) from Mean Well USA Inc,
- low-noise instrumentation amplifier (AD8421)-based custom-made measurement circuits,
- hardware under test (HUT) which was a MOSFET amplifier.

The node voltages of the HUT were measured using the AD8421-based measurement circuit. The measured signals were acquired in the form of time-series measurements at 1 MS/s using the NI-9223 module, NI-cRIO, and LabVIEW. The LRS-50-12 power supply was used to provide power to the NI-cRIO. The power for the AD8421-based measurement circuit was provided using a LTC3260-based 12 V low-noise charge pump circuit. To avoid complications due to power supply noise, a LT3045-based 12 V low-noise power supply was designed for the HUT. The LT3045 and LTC3260-based power supplies were energized using the DC power supply from BK Precision. The PCB implementation of the HUT and measurement circuits is shown in Fig. S16 with parameter values given in Table SIII.

TABLE SIII
MOSFET HUT PARAMETERS

| Param. | Value | Param. | Value | Param. | Value |
|---|---|---|---|---|---|
| $R_1$ | 32 kΩ | $R_{12}$ | 3 kΩ | $R_{23}$ | 0.1 kΩ |
| $R_2$ | 8 kΩ | $R_{13}$ | 0.597 kΩ | $R_{24}$ | 32 kΩ |
| $R_3$ | 0.597 kΩ | $R_{14}$ | 0.1 kΩ | $R_{25}$ | 8 kΩ |
| $R_4$ | 0.1 kΩ | $R_{15}$ | 32 kΩ | $C_1$ | 1 $\mu$F |
| $R_5$ | 41.7 kΩ | $R_{16}$ | 8 kΩ | $C_2$ | 1 $\mu$F |
| $R_6$ | 3 kΩ | $R_{17}$ | 32 kΩ | $C_3$ | 1 $\mu$F |
| $R_7$ | 0.3 kΩ | $R_{18}$ | 0.1 kΩ | $C_4$ | 1 $\mu$F |
| $R_8$ | 0.1 kΩ | $R_{19}$ | 8 kΩ | $C_5$ | 1 $\mu$F |
| $R_9$ | 32 kΩ | $R_{20}$ | 41.7 kΩ | $C_6$ | 1 $\mu$F |
| $R_{10}$ | 8 kΩ | $R_{21}$ | 3 kΩ | $C_7$ | 1 $\mu$F |
| $R_{11}$ | 41.7 kΩ | $R_{22}$ | 0.597 kΩ | $C_8$ | 1 $\mu$F |

## S.VI. Case-by-case Diagnosis Results for the Soft Fault Analysis using DDEMG Circuit

In this section we present the case-by-case diagnosis results of the DDEMG circuit. Table SIV shows the results for each different fault scenario. For each scenario the true faulty component and value are shown alongside the identified component and estimated value. The column “True” lists the actual faulty component with its value listed in the “Value” column; “Id.” and “Est.” lists the identified faulty component and its estimated value; “Loc.” marks correct (✓) or incorrect (×) localization; “Err.” is the relative estimation error for correctly localized cases. Nominal values: $R_a = R_c = 1\ \text{k}\Omega$, $R_o = 10\ \text{k}\Omega$, $C_a = C_c = 10\ \mu\text{F}$, $C_o = 32\ \text{nF}$.

## S.VII. Preliminaries on Network Reconstruction and System Identification

In this section we recall preliminary material on graph theory, and causal discovery that were used in the main article.

### *A. Notions of Graph Theory and Causal Inference*

A few notions of graph theory and causal inference are recalled from [5], [6] and [7] in this section.

*Definition S1: (Directed, Undirected, and Partially Directed Graph):* A graph $\vec{\mathcal{G}} := (\mathcal{V}, \vec{\mathcal{E}})$, where $\mathcal{V}$ is a set of vertices and $\vec{\mathcal{E}}$ is the set of edges, is called a directed graph if each element of $\vec{\mathcal{E}}$ is an ordered pair $(x, y) \in \mathcal{V} \times \mathcal{V}$. Similarly for a graph $\mathcal{G} := (\mathcal{V}, \mathcal{E})$, if all the elements of $\mathcal{E}$ are unordered pair of elements from $\mathcal{V}$ then $\mathcal{G}$ is called an undirected graph. Note that, we denote the directed edge $x \to y$ by $(x, y)$, and the undirected edge $x - y$ by $\{x, y\}$. If some of the edges of a graph are oriented and others are not oriented then the graph is called a partially directed graph.

*Definition S2 (Skeleton):* The skeleton of a directed graph $\vec{\mathcal{G}} = (\mathcal{V}, \vec{\mathcal{E}})$, is obtained by removing the orientation of the edges in $\vec{\mathcal{E}}$; the skeleton is denoted by $\mathcal{G}_S = (\mathcal{V}, \mathcal{E}_S)$.

*Definition S3 (Chain):* Given a directed graph $\vec{\mathcal{G}} = (\mathcal{V}, \vec{\mathcal{E}})$, a chain from vertex $x$ to $y$ is a sequence of vertices $\{\pi_k\}_{k=1}^{n}$, such that, $(\pi_l, \pi_{l+1}) \in \vec{\mathcal{E}}\ \forall 1 \leq l \leq n - 1$, where, $\pi_1 = x$ and $\pi_n = y$.

*Definition S4 (Cycle):* In a directed graph $\vec{\mathcal{G}}$, a cycle is a chain from a vertex $x$ to $x$ itself.

*Definition S5 (Path):* Given a directed graph $\vec{\mathcal{G}} = (\mathcal{V}, \vec{\mathcal{E}})$, a path from vertex $x$ to $y$ is a sequence of vertices $\{\pi_k\}_{k=1}^{n}$, such that, either $(\pi_l, \pi_{l+1}) \in \vec{\mathcal{E}}$ or $(\pi_{l+1}, \pi_l) \in \vec{\mathcal{E}}$ holds for all $1 \leq l \leq n - 1$, where, $\pi_1 = x$ and $\pi_n = y$.

*Definition S6 (Directed Acyclic Graph):* A directed graph $\vec{\mathcal{G}}$ with a finite number of vertices and no cycles is called a directed acyclic graph (DAG).

*Definition S7 (Parent and Child):* Given a directed graph $\vec{\mathcal{G}} = (\mathcal{V}, \vec{\mathcal{E}})$, vertex $x$ is called a parent of $y$ if $(x, y) \in \vec{\mathcal{E}}$, and in that case $y$ is called a child of $x$.

TABLE SIV
CASE-BY-CASE SOFT-FAULT DIAGNOSIS RESULTS FOR THE DDEMG CIRCUIT

| # | True | Value | Id. | Est. | Loc. | Err. | # | True | Value | Id. | Est. | Loc. | Err. |
|---|---|---|---|---|---|---|---|---|---|---|---|---|---|
| 1 | $R_a$ | 700 Ω | $R_a$ | 716.1 Ω | ✓ | 2.3% | 31 | $C_a$ | 7.00 μF | $C_a$ | 7.96 μF | ✓ | 13.7% |
| 2 | $R_a$ | 600 Ω | $R_a$ | 615.5 Ω | ✓ | 2.6% | 32 | $C_a$ | 6.00 μF | $C_a$ | 6.87 μF | ✓ | 14.5% |
| 3 | $R_a$ | 500 Ω | $R_a$ | 528.0 Ω | ✓ | 5.6% | 33 | $C_a$ | 5.00 μF | $C_a$ | 5.73 μF | ✓ | 14.6% |
| 4 | $R_a$ | 400 Ω | $R_a$ | 433.4 Ω | ✓ | 8.3% | 34 | $C_a$ | 4.00 μF | $C_a$ | 4.53 μF | ✓ | 13.2% |
| 5 | $R_a$ | 300 Ω | $R_a$ | 338.1 Ω | ✓ | 12.7% | 35 | $C_a$ | 3.00 μF | $C_a$ | 3.24 μF | ✓ | 8.0% |
| 6 | $R_a$ | 1300 Ω | $R_a$ | 1271.2 Ω | ✓ | −2.2% | 36 | $C_a$ | 13.0 μF | $C_a$ | 14.0 μF | ✓ | 7.7% |
| 7 | $R_a$ | 1400 Ω | $R_a$ | 1360.5 Ω | ✓ | −2.8% | 37 | $C_a$ | 14.0 μF | $C_a$ | 15.0 μF | ✓ | 6.8% |
| 8 | $R_a$ | 1500 Ω | $R_a$ | 1449.4 Ω | ✓ | −3.4% | 38 | $C_a$ | 15.0 μF | $C_a$ | 15.9 μF | ✓ | 5.9% |
| 9 | $R_a$ | 1600 Ω | $R_a$ | 1537.7 Ω | ✓ | −3.9% | 39 | $C_a$ | 16.0 μF | $C_a$ | 16.8 μF | ✓ | 5.0% |
| 10 | $R_a$ | 1700 Ω | $R_a$ | 1626.0 Ω | ✓ | −4.4% | 40 | $C_a$ | 17.0 μF | $C_a$ | 17.7 μF | ✓ | 4.1% |
| 11 | $R_c$ | 700 Ω | $R_c$ | 718.9 Ω | ✓ | 2.7% | 41 | $C_c$ | 7.00 μF | $C_c$ | 8.06 μF | ✓ | 15.2% |
| 12 | $R_c$ | 600 Ω | $R_c$ | 627.0 Ω | ✓ | 4.5% | 42 | $C_c$ | 6.00 μF | $C_c$ | 7.03 μF | ✓ | 17.1% |
| 13 | $R_c$ | 500 Ω | $R_c$ | 533.8 Ω | ✓ | 6.8% | 43 | $C_c$ | 5.00 μF | $C_c$ | 5.97 μF | ✓ | 19.4% |
| 14 | $R_c$ | 400 Ω | $R_c$ | 439.7 Ω | ✓ | 9.9% | 44 | $C_c$ | 4.00 μF | $C_c$ | 4.84 μF | ✓ | 21.1% |
| 15 | $R_c$ | 300 Ω | $R_c$ | 344.7 Ω | ✓ | 14.9% | 45 | $C_c$ | 3.00 μF | $C_c$ | 3.52 μF | ✓ | 17.4% |
| 16 | $R_c$ | 1300 Ω | $R_c$ | 1255.5 Ω | ✓ | −3.4% | 46 | $C_c$ | 13.0 μF | $C_c$ | 14.6 μF | ✓ | 12.3% |
| 17 | $R_c$ | 1400 Ω | $R_c$ | 1344.3 Ω | ✓ | −4.0% | 47 | $C_c$ | 14.0 μF | $C_c$ | 15.8 μF | ✓ | 12.7% |
| 18 | $R_c$ | 1500 Ω | $R_c$ | 1432.8 Ω | ✓ | −4.5% | 48 | $C_c$ | 15.0 μF | $C_c$ | 17.0 μF | ✓ | 13.1% |
| 19 | $R_c$ | 1600 Ω | $R_c$ | 1521.3 Ω | ✓ | −4.9% | 49 | $C_c$ | 16.0 μF | $C_c$ | 18.2 μF | ✓ | 13.7% |
| 20 | $R_c$ | 1700 Ω | $R_c$ | 1610.2 Ω | ✓ | −5.3% | 50 | $C_c$ | 17.0 μF | $C_c$ | 19.4 μF | ✓ | 14.3% |
| 21 | $R_o$ | 7000 Ω | $R_o$ | 6670.3 Ω | ✓ | −4.7% | 51 | $C_o$ | 22.4 nF | $C_o$ | 23.8 nF | ✓ | 6.3% |
| 22 | $R_o$ | 6000 Ω | $R_o$ | 5725.7 Ω | ✓ | −4.6% | 52 | $C_o$ | 19.2 nF | $C_o$ | 20.4 nF | ✓ | 6.1% |
| 23 | $R_o$ | 5000 Ω | $R_o$ | 4783.2 Ω | ✓ | −4.3% | 53 | $C_o$ | 16.0 nF | $C_o$ | 16.9 nF | ✓ | 5.9% |
| 24 | $R_o$ | 4000 Ω | $R_o$ | 3838.6 Ω | ✓ | −4.0% | 54 | $C_o$ | 12.8 nF | $C_o$ | 13.7 nF | ✓ | 7.2% |
| 25 | $R_o$ | 3000 Ω | $R_o$ | 2890.1 Ω | ✓ | −3.7% | 55 | $C_o$ | 9.60 nF | $C_o$ | 10.2 nF | ✓ | 6.4% |
| 26 | $R_o$ | 13000 Ω | $R_o$ | 12278.2 Ω | ✓ | −5.6% | 56 | $C_o$ | 41.6 nF | $C_o$ | 44.2 nF | ✓ | 6.2% |
| 27 | $R_o$ | 14000 Ω | $R_o$ | 13195.0 Ω | ✓ | −5.7% | 57 | $C_o$ | 44.8 nF | $C_o$ | 47.5 nF | ✓ | 6.1% |
| 28 | $R_o$ | 15000 Ω | $R_o$ | 14104.0 Ω | ✓ | −6.0% | 58 | $C_o$ | 48.0 nF | $C_o$ | 50.9 nF | ✓ | 6.1% |
| 29 | $R_o$ | 16000 Ω | $R_o$ | 15006.9 Ω | ✓ | −6.2% | 59 | $C_o$ | 51.2 nF | $C_o$ | 54.3 nF | ✓ | 6.0% |
| 30 | $R_o$ | 17000 Ω | $R_o$ | 15904.0 Ω | ✓ | −6.4% | 60 | $C_o$ | 54.4 nF | $C_o$ | 57.7 nF | ✓ | 6.0% |

*Definition S8 (Ancestor and Descendant):* In a directed graph $\vec{\mathcal{G}}$, vertex $x$ is called an ancestor of $y$ if there is a directed chain from $x$ to $y$ or $x = y$, and in that case $y$ is a descendant of $x$.

*Definition S9 (Adjacent vertices):* In a graph $\mathcal{G} = (\mathcal{V}, \mathcal{E})$, two vertices $x$ and $y$ are said to be adjacent, if one of the following conditions satisfy, 1) $(x, y) \in \mathcal{E}$, 2) $(y, x) \in \mathcal{E}$, 3) $\{x, y\} \in \mathcal{E}$. The notation $adj(x, y)$ denotes $x$ and $y$ are adjacent, and $\sim adj(x, y)$ denotes $x$ and $y$ are not adjacent.

*Definition S10 (Adjacency):* *Adjacency*$(\mathcal{G}, x)$ is defined as the set of vertices in the graph $\mathcal{G}$ adjacent to $x$.

*Definition S11 (Collider and Fork):* Consider a directed graph $\vec{\mathcal{G}} = (\mathcal{V}, \vec{\mathcal{E}})$, a path involving vertices $(\pi_1 ... \pi_m)$ has a collider at $\pi_l$ if $(\pi_{l-1}, \pi_l) \in \vec{\mathcal{E}}$ and $(\pi_{l+1}, \pi_l) \in \vec{\mathcal{E}}$ holds (i.e. $\pi_{l-1} \rightarrow \pi_l \leftarrow \pi_{l+1}$ is in the path). And a path has a fork at $\pi_l$ if $(\pi_l, \pi_{l-1}) \in \vec{\mathcal{E}}$ and $(\pi_l, \pi_{l+1}) \in \vec{\mathcal{E}}$ holds (i.e. $\pi_{l-1} \leftarrow \pi_l \rightarrow \pi_{l+1}$ is in the path).

*Definition S12 (v-structure):* A collider whose parents do not have an edge between them is called a *v-structure*.

*Definition S13 (d-separation):* Given a directed graph $\vec{\mathcal{G}} := (\mathcal{V}, \vec{\mathcal{E}})$, two vertices $x$ and $y$ are said to be d-separated by a set $Z \subset \mathcal{V}$ if at least one of the following holds for all paths between $x$ and $y$.

1) The path contains a vertex $p \in Z$ which is not a collider.
2) If the path contains a collider at a vertex $q$, then neither $q$ nor any of its descendants belong to the set $Z$.

The notation $dsep(x, Z, y)$ indicates that $x$ and $y$ are d-separated by $Z$. The sets $X \subset \mathcal{V}, Y \subset \mathcal{V}, Z \subset \mathcal{V}$ are said to be d-separated if $dsep(x, Z, y)$ holds for every $x \in X$ and $y \in Y$. If $dsep(x, Z, y)$ does not hold then we say $x$ and $y$ are d-connected given $Z$.

*Definition S14 (Markov Equivalence):* Two DAGs belong to the same Markov equivalence class if they have the same skeleton and the same v-structures.

*Definition S15 (Essential Graph):* The essential graph of a DAG $\vec{\mathcal{G}}$ shares the same skeleton as $\vec{\mathcal{G}}$, with an edge being directed if and only if its orientation is invariant across all graphs in the Markov equivalence class of $\vec{\mathcal{G}}$. Consequently, the essential graph of a DAG can be fully directed, partially directed, or fully undirected.

*Definition S16 (Equivalence Class):* Two directed graphs $\vec{\mathcal{G}}_1 = (\mathcal{V}, \vec{\mathcal{E}}_1)$ and $\vec{\mathcal{G}}_2 = (\mathcal{V}, \vec{\mathcal{E}}_2)$ with same set of vertices are said to be in the same equivalence class if for any three disjoint set of vertices $X$, $Y$, and $Z$, $dsep(X, Z, Y)$ holds in $\vec{\mathcal{G}}_1$ if and only if $dsep(X, Z, Y)$ holds in $\vec{\mathcal{G}}_2$. The set of all graphs that belong to the same equivalence class as a graph $\vec{\mathcal{G}}$ is denoted by $Equiv(\vec{\mathcal{G}})$.

Next, we discuss the notion of partial ancestral graphs (PAG) from [8]. A PAG is characterized by a set of vertices $\mathcal{V}$, a set of edges $\tilde{E}$ with both ends of the edges marked with one of the following symbols $\{\circ, \text{-}, \rangle\}$. In addition pairs of edge endpoints may be connected by solid or dotted underlining as mentioned in the following definition. The symbol ‘$*$’ is used as a meta-symbol to indicate the presence of any one of $\{\circ, \text{-}, \rangle\}$.

*Definition S17 (Partial Ancestral Graph (PAG)):* $\Psi$ is a PAG for a directed graph $\vec{\mathcal{G}} = (\mathcal{V}, \vec{\mathcal{E}})$ with cycles, if and only if

1) There is an edge between vertex $a$ and $b$ in $\Psi$ if and only if $a$ and $b$ are d-connected in $\vec{\mathcal{G}}$ given any subset $W \subseteq V \setminus \{a, b\}$.
2) If there is an edge in $\Psi$, $a \text{—} * b$, marked with a ‘-’ at $a$, then in every graph in Equiv($\vec{\mathcal{G}}$), $a$ is an ancestor of $b$.
3) If there is an edge in $\Psi$, $a* \rightarrow b$, marked with a ‘$\rangle$’ at $b$, then in every graph in Equiv($\vec{\mathcal{G}}$), $b$ is not an ancestor of $a$.
4) If there is a solid underline $a * - \underline{*b*} - * c$ in $\Psi$, then in every graph in Equiv($\vec{\mathcal{G}}$), $b$ is an ancestor of at least one of $a$ or $c$.
5) A dotted underline of the form $a \underset{\cdots\cdot}{\rightarrow b \leftarrow} c$ exists in $\Psi$, only if $b$ is not a descendant of a common child of $a$ and $c$ in every graph in Equiv($\vec{\mathcal{G}}$).
6) Any edge endpoint not marked in one of the above ways is left with a small circle thus: $\circ\text{–}*$.

Observe that condition $1)$ in the above definition is necessary and sufficient, however, other conditions in the definition are merely necessary. As a result, PAG of a graph $\vec{\mathcal{G}}$ is not unique.

*Definition S18 (Adjacent in a PAG):* Two vertices $x$ and $y$ in a PAG are adjacent if there is an edge of any kind between them. The set of nodes adjacent to $x$ in a PAG is denoted by $Adjacent(\Psi, x)$.

Next we discuss graphical models of networked systems and its reconstruction from observational data. To that end one requires a *d-separation oracle* that can answer questions on *d-separation* from data. In linear dynamic networks, such a *d-separation oracle* can be constructed using properties of *Wiener Filters* [9]. Below is a brief description on Wiener filters and its use in network reconstruction.

## *B. Network of Dynamic Systems and Wiener Filter:*

Here we recall notions of network of dynamic systems from [5] and [9].

*Definition S19: (Wide-sense Stationary (WSS) and Jointly WSS Process):* Consider a vector of time-discrete stochastic process $x(\cdot)$. $x(\cdot)$ is a (WSS) process if for all $t_1, t_2 \in \mathbb{Z}$ such that $t_2 = t_1 + \delta$, $\mathbf{E}[x(t_1)] = \mathbf{E}[x(t_2)]$ and $\mathbf{E}[x(t_1)x^T(t_2)] = \mathbf{E}[x(0)x^T(\delta)]$ where, $\mathbf{E}[\cdot]$ is the expectation operator. Two WSS vector processes $x(\cdot)$ and $y(\cdot)$ are jointly WSS if $\mathbf{E}[x(t_1)y^T(t_2)] = \mathbf{E}[x(0)y^T(\delta)]$ for all $t_1, t_2$.

*Definition S20 (Power Spectral Density):* The power spectral density (PSD) of a WSS vector process $x(\cdot)$ is defined as

$$\Phi_{xx}(\omega) := \sum_{\delta=-\infty}^{\infty} \mathbf{E}[x(0)x^T(\delta)]e^{-\hat{j}\omega\delta}. \tag{S70}$$

We often denote the PSD by $\Phi_x(\omega)$. The cross power spectral density (CPSD) of time-discrete jointly WSS vector processes $x(\cdot)$ and $y(\cdot)$ is defined as

$$\Phi_{xy}(\omega) := \sum_{\delta=-\infty}^{\infty} \mathbf{E}[x(0)y^T(\delta)]e^{-\hat{j}\omega\delta}. \tag{S71}$$

Next we recall a result from [5] and [9] on Wiener filtering for jointly WSS process.

*Theorem S1:* Let the $x(\cdot)$ and $y(\cdot) = [y_1(\cdot)\ y_2(\cdot)...\ y_n(\cdot)]^T$ be scalar and $n$ dimensional vector processes respectively that are jointly WSS. Let $\chi := \sum_{k=1}^{n} \sum_{t=-\infty}^{\infty} c_t y_k(t)$, where $c_t \in \mathbb{R}$ for all $t$. Consider the problem of estimating $x(\cdot)$ from $y(\cdot)$:

$$x_y(t) = \arg\inf_{q \in \chi} \mathbf{E}\left[(x(t) - q)^2\right], \quad t \in \mathbb{Z}.$$

If the PSD matrix $\Phi_{yy}(\omega)$ is positive definite for $\omega \in [-\pi, \pi]$, then the solution to the problem exist, is unique and is given in frequency domain by $\hat{X}_y(\omega) = W_{x|y}(\omega)\hat{Y}(\omega)$, where $\hat{X}(\omega)$ denotes the Fourier transform of the signal $x(\cdot)$. $W_{x|y}(\omega)$ (the Wiener filter) is given by:

$$W_{x|y}(\omega) = \Phi_{xy}(\omega)\Phi_{yy}^{-1}(\omega).$$

*Definition S21:* Let $x(\cdot)$ and $y(\cdot) = [y_1(\cdot)\ y_2(\cdot)...\ y_n(\cdot)]^T$ be scalar and $n$ dimensional processes respectively, that are jointly WSS. Let $W_{x|y}(\omega)$ be the Wiener filter for estimating $x(\cdot)$ from $y(\cdot)$ with $\hat{X}_y(\omega) = W_{x|y}(\omega)\hat{Y}(\omega) = \left[W_{x,[y_1]|y}(\omega)\ ...\ W_{x,[y_n]|y}(\omega)\right][\hat{Y}_1(\omega)\ ...\ \hat{Y}_n(\omega)]^T$.

*Definition S22 (Wiener Separation [9]):* Let $x(\cdot)$, $y(\cdot)$ be two scalar random process and $Z$ be a set of random process that are jointly WSS such that $x, y \notin Z$. We say that $x(\cdot)$ is Wiener-separated from $y(\cdot)$ by $Z$ if $W_{y,[x]|(x,Z)}(\omega) = 0$ for all $\omega \in [-\pi, \pi]$, and in that case we say $wsep(x, Z, y)$ holds. Note that $W_{y,[x]|(x,Z)}(\omega)$ denotes the component of the Wiener filter operating on $x(\cdot)$ when estimating $y(\cdot)$ from the processes in $\{x(\cdot)\} \cup Z$. It was shown in [10] that Wiener-separation is symmetric i.e. $wsep(x, Z, y) \iff wsep(y, Z, x)$.

*Definition S23: (Linear Dynamic Influence Model (LDIM)) [9]:* Consider a network of dynamic system that can be expressed as

$$\hat{Y}(\omega) = \hat{\mathcal{H}}(\omega)\hat{Y}(\omega) + \hat{\varepsilon}(\omega), \tag{S72}$$

where $\hat{Y}(\omega)$ is the Fourier transform of a $n \times 1$ vector of time-series measurements, $\hat{\mathcal{H}}(\omega)$ is a $n \times n$ stable transfer matrix, and $\hat{\varepsilon}(\omega)$ is Fourier transform of a $n \times 1$ vector of wide-sense stationary inputs with diagonal $\Phi_{\varepsilon\varepsilon}(\omega)$. Such a network is called an LDIM and is denoted by $(\hat{\mathcal{H}}, \hat{\varepsilon})$.

*Definition S24 (Generative Graph associated with LDIM):* Consider an LDIM $(\hat{\mathcal{H}}, \hat{\varepsilon})$ with output process $y(t) = [y_1(t)\ y_2(t)\ ...\ y_n(t)]^T$ and a directed graph $\vec{\mathcal{G}} = (\mathcal{V}, \vec{\mathcal{E}})$ with $n$ vertices. With slight abuse of notation we denote the vertices of $\vec{\mathcal{G}}$ as $\mathcal{V} = \{y_1,\ y_2,\ ...\ y_n\}$. $\vec{\mathcal{G}}$ is called generative graph associated with the LDIM $(\hat{\mathcal{H}}, \hat{\varepsilon})$ if $\vec{\mathcal{E}} = \{(y_i, y_j)|\hat{\mathcal{H}}_{ji}(\omega) \neq 0\}$. We often refer to the generative graph as the generative structure.

The following result from [9] establishes a connection between *d-separation* in generative graphs and Wiener separation associated with LDIM.

*Theorem S2:* Consider an LDIM with graphical representation $\vec{\mathcal{G}} = (\mathcal{V}, \vec{\mathcal{E}})$. Let $x, y \in \mathcal{V}$ and $Z \subseteq \mathcal{V} \setminus \{x, y\}$, then $dsep(x, Z, y) \implies wsep(x, Z, y)$.

In addition to the above result the assumption of faithfulness ensures the converse relationship is also true.

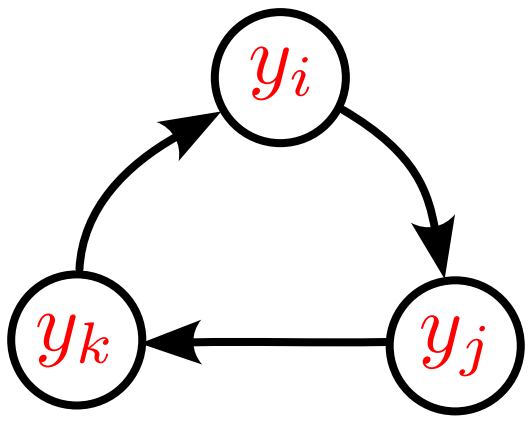


Fig. S17. Graph for the revolving-door criterion with nodes $y_i,\ y_j$ and $y_k$. The graphical structure is same as the generative graph of the MSTA-TIA circuit in the main article.

*Assumption S1:* Consider an LDIM with graphical representation $\vec{\mathcal{G}} = (\mathcal{V}, \vec{\mathcal{E}})$. Let $x, y \in \mathcal{V}$ and $Z \subseteq \mathcal{V} \setminus \{x, y\}$, then $dsep(x, Z, y) \impliedby wsep(x, Z, y)$.

As described in [11] the faithfulness assumption is mild and holds in most practical applications. Note that the Wiener filters can be obtained from measurement data using the estimated power spectral densities. They can also be directly estimated by using projection-based approach as shown in [4]. Thus under the faithfulness assumption the Wiener separation test can be used as a *d-separation oracle* for causal discovery algorithms in LDIMs.

## *C. Reconstruction Algorithms*

Next we discuss the Peter–Clark (PC) algorithm from [12]. The PC algorithm is used in this article to reconstruct the underlying graph of electronic circuits from measurement data. A pseudo code of the PC algorithm is shown in Algorithm S1. The PC algorithm takes time-series data as input and uses a *d-separation oracle* to reconstruct the skeleton, *v-structures*, and additional edge directions in three distinct steps as follows:

1) reconstruct the skeleton of underlying DAG by using pairwise separation test,
2) identify all the *v-structures*,
3) if possible orient other edges by checking if a particular orientation of an edge creates a new *v-structure*.

In this article we augment the PC algorithm with Wiener separation test as the *d-separation* oracle as shown in [4]. We estimate the Wiener filters using methods shown in [4]. To deal with finite samples error in the Wiener filter estimates we average the Wiener filters over a frequency range $\breve{\Omega} = \{\omega_r, ..., \omega_s\}$. The average magnitudes were then compared with a chosen threshold $\tau$ to determine the results of the Wiener separation test i.e. $\frac{1}{|\breve{\Omega}|} \sum_{\omega \in \breve{\Omega}} \left| W_{x,[y]|(y,Z)}(\omega) \right| < \tau \implies wsep(x, Z, y)$.

Another algorithm used in the article is called the cyclic causal discovery (CCD) algorithm [8]. The pseudocode for the Wiener separation-based CCD algorithm is given in Algorithm S2

## *D. Revolving-Door and Single Door*

Apart from the above described reconstruction algorithms, results on system identification in LDIM has been used in the main article. The result used are described below.

*Theorem S3 (Revolving-Door Criterion [9]):* Consider an LDIM with generative graph $\vec{\mathcal{G}} = (\mathcal{V}, \vec{\mathcal{E}})$ as shown in Fig. S17. Then the following implicit relation involving the transfer function $\hat{\mathcal{H}}_{ji}$ holds

$$
\begin{aligned}
\hat{\mathcal{H}}_{ji} = & \Bigg\{ I - W_{y_j,[y_k]|(y_i,y_k)} W_{y_k,[y_j]|(y_j,y_i)} - W_{y_j,[y_k]|(y_i,y_k)} W_{y_k,[y_i]|(y_j,y_i)} \bigg( I - W_{y_i,[y_j]|(y_k,y_j)} \hat{\mathcal{H}}_{ji} \\
& - W_{y_i,[y_k]|(y_k,y_j)} W_{y_k,[y_i]|(y_j,y_i)} \bigg)^{-1} \cdot W_{y_i,[y_k]|(y_k,y_j)} W_{y_k,[y_j]|(y_j,y_i)} \Bigg\}^{-1} W_{y_j,[y_i]|(y_i,y_k)}.
\end{aligned}
\tag{S73}
$$

**Algorithm S1** Wiener-PC algorithm

**Input:** Data $\mathcal{D}$, Frequency set $\breve{\Omega}$, Size of largest conditioning set $\eta_{\max}$, threshold $\tau$
**Output:** $\breve{\mathcal{G}}$

1) Initialize the sets, $\mathcal{S} \leftarrow$ fully connected undirected edge set, $Col \leftarrow \{\}$, $DS \leftarrow \{\}$, $\mathcal{E}_{est} \leftarrow \{\}$, $n \leftarrow |\mathcal{V}|$
2) For $i = 1, \ldots, n$
    a) For $j = 1, \ldots, n$, and $j < i$
        i) Initialize $D \leftarrow \mathcal{V} \setminus \{i, j\}$
        ii) For $k = 0, \ldots, \eta_{\max}$
            - For $z$ in $combinations(D, k)$
                - If $\frac{1}{|\breve{\Omega}|} \sum_{\omega \in \breve{\Omega}} \left| W_{i,[j]|(j,z)}(\omega) \right| < \tau$
                    * $DS(i, j) \leftarrow z$
                    * delete $\{i, j\}$ from $\mathcal{S}$
                    * **break** out of both loops; continue with the next pair $(i, j)$
                - If $|z| = \eta_{\max}$
                    * $DS(i, j) \leftarrow -1$
                    * **break** out of both loops; continue with the next pair $(i, j)$
3) For $(i, j) \in \mathcal{V} \times \mathcal{V}$ and $i < j$:
    - If $\{i, j\} \in \mathcal{S}$
        - Add $(i, j)$ and $(j, i)$ to $\mathcal{E}_{est}$
4) For $(j, k) \in \mathcal{V} \times \mathcal{V}$ and $j < k$
    a) For $i = 1, \ldots, n$ and $i \notin \{j, k\}$
        i) If $\{i, j\} \in \mathcal{S}$ & $\{i, k\} \in \mathcal{S}$ & $\{j, k\} \notin \mathcal{S}$
            - If $DS(k, j) > -1$ & $i \notin DS(k, j)$
                - $Col \leftarrow Col \cup \{i\}$
                - Remove $(i, j)$ from $\mathcal{E}_{est}$
                - Remove $(i, k)$ from $\mathcal{E}_{est}$
5) For every undirected edge, i.e., if $(i, j) \in \mathcal{E}_{est}$ and $(j, i) \in \mathcal{E}_{est}$, fix the orientation of as many as possible such that 1) there are no directed cycles 2) there are no new collider.
6) Return $\breve{\mathcal{G}} = (\mathcal{V}, \mathcal{E}_{est})$

It can be observed that the revolving-door criterion provides an efficient way to obtain transfer function solely from observational data in presence of cycles in the LDIM structure. We utilize this method to estimate frequency response of transfer function of the MSTA-TIA circuit in the main article.

Another result known as the Single-door criterion [9] provides an efficient way to estimate transfer functions in LDIMs from observational data when there are parallel paths or confounding factors.

*Theorem S4 (Single-Door Criterion [9]):* Consider an LDIM with generative graph $\vec{\mathcal{G}} = (\mathcal{V}, \vec{\mathcal{E}})$, such that there is no self-loop in the vertex $y_j \in \mathcal{V}$. Let $\overline{\mathcal{G}}$ be the graph obtained by removing the link $y_i \rightarrow y_j$ from $\vec{\mathcal{G}}$ and let $Z \subset \mathcal{V}$. If $\Phi_{(y_i, y_j, Z)}(\omega) > 0$ for all $\omega \in [-\pi, \pi]$, $dsep(y_i, Z, y_j)$ holds in $\overline{\mathcal{G}}$, and vertices in $Z$ have no descendant in $y_j$, then the transfer function associated with the edge $y_i \rightarrow y_j$ is given by $\hat{\mathcal{H}}_{ji} = W_{y_j,[y_i]|(y_i,Z)}(\omega)$.

**Algorithm S2** CCD Algorithm

**¶A**. Form a PAG $\Psi$ with an edge $x \circ\!-\!\circ\, y$ between each pair of nodes in the vertex set $V$.
Set $n = 0$.
**repeat**
  **repeat**
    Select an ordered pair of nodes $x, y \in V$ that are adjacent in $\Psi$ s.t. $|Adjacent(\Psi, x) \setminus \{y\}| \geq n$.
    **repeat**
      Select a set $S \subseteq Adjacent(\Psi, x) \setminus \{y\}$ s.t. $|S| = n$.
      **if** $wsep(x, S, y)$ holds **then**
        Remove the edge $x \circ\!-\!\circ\, y$ from $\Psi$.
        Save $Sepset(x, y) = S$ and $Sepset(y, x) = S$.
      **end if**
    **until** every subset $S \subseteq Adjacent(\Psi, x) \setminus \{y\}$ s.t. $|S| = n$ has been selected or some subset $S$ has been found for which $wsep(x, S, y)$ holds.
  **until** all ordered pair of nodes $x, y \in V$ that are adjacent in $\Psi$ s.t. $|Adjacent(\Psi, x) \setminus \{y\}| \geq n$ have been selected.
  $n = n + 1$.
**until** for each ordered pairs of adjacent vertices $x,\ y$, $|Adjacent(\Psi, x) \setminus \{y\}| < n$

**¶B**. For each triple vertices $a,\ b,\ c$ such that the pair $a,\ b$ and the pair $b,\ c$ are adjacent in $\Psi$ but the pair $a,\ c$ is not adjacent in $\Psi$, orient $a *\!-\!* b *\!-\!* c$ as $a \rightarrow b \leftarrow c$ if and only if $b \notin Sepset(a, c)$; orient $a *\!-\!* b *\!-\!* c$ as $a *-\underline{*b*}-* c$ if and only if $b \in Sepset(a, c)$.

**¶C**. For each triple of vertices $a,\ x,\ y$ such that (a) $a$ is not adjacent to $x$ or $y$ in $\Psi$, (b) $x$ and $y$ are adjacent in $\Psi$, (c) $x \notin Sepset(a, y)$, then: (i) orient $x \circ\!-\!* y$ as $x \leftarrow y$ if $Sepset(a, y) \subset Sepset(a, x)$, (ii) else if $Sepset(a, x)$ is not a subset of $Sepset(a, y)$ then orient $x \circ\!-\!* y$ as $x \leftarrow y$ if $wsep(a, Sepset(a, y), x)$ does not hold.

**¶D**. For each vertex $w$ in $\Psi$ form the set: $Local(\Psi, w) = \{x | x$ is adjacent to $w$ or there is a vertex $y$ s.t. $w \rightarrow y \leftarrow x$ is in $\Psi\}$
$m = 1$
**repeat**
  **repeat**
    Select an ordered triple $a,\ b,\ c$ s.t. $a \rightarrow b \leftarrow c$ but $a$ and $c$ are not adjacent in $\Psi$, and $|Local(\Psi, a) \setminus (Sepset(a, c) \cup \{b, c\})| \geq m$.
    **repeat**
      Select a set $T \subseteq Local(\Psi, a) \setminus (Sepset(a, c) \cup \{b, c\})$, with $|T| = m$.
      **if** $wsep(a, T \cup Sepset(a, c) \cup \{b\}, c)$ holds **then**
        Orient $a \rightarrow b \leftarrow c$ as $a \rightarrow \underset{\cdots}{b} \leftarrow c$.
        Save $SupSepset(a, b, c) = T \cup Sepset(a, c) \cup \{b\}$.
      **end if**
    **until** every subset $T \subseteq Local(\Psi, a) \setminus (Sepset(a, c) \cup \{b, c\})$, with $|T| = m$ has been selected or a $T$ has been found such that $wsep(a, T \cup Sepset(a, c) \cup \{b\}, c)$ holds.
  **until** all ordered triple $a, b, c$ s.t. $a \rightarrow b \leftarrow c$ but $a$ and $c$ are not adjacent in $\Psi$, and $|Local(\Psi, a) \setminus (Sepset(a, c) \cup \{b, c\})| \geq m$ has been selected.
  $m = m + 1$.
**until** each ordered triple $a, b, c$ s.t. $a \rightarrow b \leftarrow c$ but $a$ and $c$ are not adjacent in $\Psi$, is s.t. $|Local(\Psi, a) \setminus (Sepset(a, c) \cup \{b, c\})| < m$.

**¶E**. If there is a quadruple of vertices $a, b, c, d$ s.t. (a) $a \rightarrow \underset{\cdots}{b} \leftarrow c$ is in $\Psi$, (b) $a \rightarrow d \leftarrow c$ or $a \rightarrow \underset{\cdots}{d} \leftarrow c$ is in $\Psi$, (c) $b$ and $d$ are adjacent in $\Psi$, then orient $b *\!-\!\circ\, d$ as $b \rightarrow d$ if $d \notin SupSepset(a, b, c)$, else orient $b *\!-\!\circ\, d$ as $b * \text{—} d$ if $d \in SupSepset(a, b, c)$.

**¶F**. For each quadruple $a, b, c, d$ of distinct vertices s.t. (a) $a \rightarrow \underset{\cdots}{b} \leftarrow c$ is in $\Psi$, (b) $d$ is not adjacent to both $a$ and $c$ in $\Psi$, (c) $b$ and $d$ are adjacent in $\Psi$, then orient $b *\!-\!\circ\, d$ as $b \rightarrow d$ if $wsep(a, SupSepset(a, b, c) \cup \{d\}, c)$ does not hold.


\end{document}